\documentclass[11pt]{article}

\usepackage{authblk}
\usepackage{amsmath}
\usepackage{amssymb}
\usepackage{amsthm}
\usepackage[svgnames]{xcolor}
\usepackage{tikz}
\usetikzlibrary{arrows.meta, calc, decorations.pathreplacing, positioning}
\usepackage{physics}
\usepackage{mathtools}
\usepackage{tcolorbox}
\usepackage{colortbl}
\usepackage{float}

\makeatletter
\DeclareRobustCommand{\shuffle}{\mathbin{\mathpalette\shuffle@{}}}
\newcommand{\shuffle@}[2]{{%
  \ifx#1\scriptscriptstyle\dimen@=\fontdimen6\scriptscriptfont2
  \else\ifx#1\scriptstyle\dimen@=\fontdimen6\scriptfont2
  \else\dimen@=\fontdimen6\textfont2\fi\fi
  \dimen2=.04\dimen@ \dimen4=.528\dimen@ \dimen6=.0611\dimen@
  \dimen8=\dimexpr(.8889\dimen@-2\dimen6-3\dimen2)/2\relax
  \setbox0\hbox{\kern\dimen6
    \rlap{\vrule width\dimexpr.8889\dimen@-2\dimen6\relax height\dimen2 depth0pt}%
    \vrule width\dimen2 height\dimen4 depth0pt\kern\dimen8
    \vrule width\dimen2 height\dimen4 depth0pt\kern\dimen8
    \vrule width\dimen2 height\dimen4 depth0pt\kern\dimen6}%
  \ht0=.48611\dimen@ \box0}}
\makeatother
\usepackage{cite}
\usepackage{hyperref}

\numberwithin{equation}{section}

\hypersetup{
  colorlinks,
  linkcolor={RoyalBlue},
  citecolor={RoyalBlue},
  urlcolor={RoyalBlue}
}

\tcbset{
  coltitle=white!20!,
  arc=1pt,
  outer arc=2pt,
  strategybox/.style={colframe=purple!40!red!60!black, colback=purple!50!red!5},
  algebrabox/.style={colframe=green!50!blue!80!black, colback=green!50!blue!5},
  lagrangianbox/.style={colframe=blue!60!green!80!black, colback=blue!90!green!3!white},
}

\newcommand{\R}{\mathbb R}
\newcommand{\mc}{\mathcal}

\makeatletter
\newcommand{\cev}[2][4mu]{\mathpalette\cev@{{#1}{#2}}}
\newcommand{\cev@}[2]{\cev@@#1#2}
\newcommand{\cev@@}[3]{\reflectbox{$\m@th#1\vec{\reflectbox{$\m@th#1#3\mkern#2$}}$}\mkern-#2}
\makeatother

\definecolor{arrowcolor}{RGB}{0,0,0}

\tikzset{
  rrtree/.style={x=11pt, y=11pt, line width=0.75pt, line cap=round,
                 baseline={([yshift=-0.5ex]0,0.3)}},
  rrlbl/.style={inner sep=1.5pt},
  sttree/.style={x=0.81cm, y=0.81cm, line width=0.6pt, baseline={(0,-0.1)}},
  stv/.style={circle, fill, inner sep=0pt, minimum size=3.6pt},
  starr/.style={-{Stealth[length=5pt, width=4.5pt]}, line width=1.0pt, arrowcolor},
  stlab/.style={font=\scriptsize, inner sep=1.2pt},
  stsub/.style={draw, rectangle, minimum width=0.6cm, minimum height=0.48cm, inner sep=2pt, font=\small},
  rtree/.style={x=0.8cm, y=0.8cm, line width=0.6pt, baseline={(0,-0.1)}},
  rtvert/.style={circle, fill, inner sep=0pt, minimum size=4pt},
  rtarr/.style={-{Stealth[length=5pt, width=4.5pt]}, line width=1.0pt, arrowcolor},
  vtx/.style={circle, fill, inner sep=0pt, minimum size=3.4pt},
  edg/.style={line width=0.5pt},
  rarr/.style={-{Stealth[length=2.15mm,width=1.9mm]}, line width=0.75pt, arrowcolor},
  lab/.style={font=\footnotesize},
  bline/.style={line width=0.75pt},
  hline/.style={double, double distance=1.3pt, line width=0.6pt},
}

\newcommand{\stV}[4][below]{\node[stv] (#2) at (#3) {}; \node[stlab,#1=2.5pt] at (#2) {$#4$};}
\newcommand{\stE}[2]{\draw (#1) -- (#2);}
\newcommand{\stH}[3]{\coordinate (#1) at (#3); \draw (#2) -- (#1);}
\newcommand{\stHL}[5][right]{\stH{#2}{#3}{#4}\node[stlab,#1=1pt] at (#2) {$#5$};}
\newcommand{\stA}[2]{\draw[starr] (#1) -- ($(#1)!0.34cm!(#2)$);}
\newcommand{\stT}[1]{\begin{tikzpicture}[sttree]#1\end{tikzpicture}}
\newcommand{\stRoot}{\stH{h0}{v1}{-0.6,0}}
\newcommand{\stFour}{\stV{v4}{-1,0}{4}\stE{v4}{v1}\stA{v4}{v1}}
\newcommand{\stChain}{\stV{v1}{0,0}{1}\stV{v2}{1,0}{2}\stV{v3}{2,0}{3}\stE{v1}{v2}\stE{v2}{v3}}
\newcommand{\stBranch}{\stV{v1}{0,0}{1}\stV[above]{v2}{0.82,0.57}{2}\stV{v3}{0.82,-0.57}{3}\stE{v1}{v2}\stE{v1}{v3}}
\newcommand{\stFan}{\stV[below=4pt]{v1}{0,0}{v}\stRoot
  \node[stsub] (t1) at (1.3,0.95) {$T_1$}; \node[stsub] (t2) at (1.3,0.3) {$T_2$};
  \node[font=\small] at (1.3,-0.27) {$\vdots$}; \node[stsub] (tm) at (1.3,-0.9) {$T_m$};
  \stE{v1}{t1.west}\stE{v1}{t2.west}\stE{v1}{tm.west}}

\newcommand{\rtArrow}[2]{\draw[rtarr] (#1) -- ($(#1)!0.42!(#2)$);}
\newcommand{\rtChain}[2]{%
\begin{tikzpicture}[rtree]
  \coordinate (v4) at (0,0); \coordinate (v1) at (1,0);
  \coordinate (v2) at (2,0); \coordinate (v3) at (3,0);
  \draw (v4) -- (v1) -- (v2) -- (v3);
  \foreach \v in {4,1,2,3} {\node[rtvert] at (v\v) {}; \node[below=2pt] at (v\v) {$\v$};}
  \rtArrow{v4}{v1} \rtArrow{v1}{#1} \rtArrow{v2}{#2} \rtArrow{v3}{v2}
\end{tikzpicture}}
\newcommand{\rtBranch}[1]{%
\begin{tikzpicture}[rtree]
  \coordinate (v4) at (0,0); \coordinate (v1) at (1,0);
  \coordinate (v2) at (1.8,0.4); \coordinate (v3) at (1.8,-0.4);
  \draw (v4) -- (v1) -- (v2); \draw (v1) -- (v3);
  \foreach \v in {4,1} {\node[rtvert] at (v\v) {}; \node[below=2pt] at (v\v) {$\v$};}
  \foreach \v in {2,3} {\node[rtvert] at (v\v) {}; \node[right=2pt] at (v\v) {$\v$};}
  \rtArrow{v4}{v1} \rtArrow{v1}{#1} \rtArrow{v2}{v1} \rtArrow{v3}{v1}
\end{tikzpicture}}

\newcommand{\routeat}[2]{\draw[rarr] (#1) -- ($(#1)!3.2mm!(#2)$);}

\newcommand{\cubicvertex}[6]{%
\vcenter{\hbox{\begin{tikzpicture}[x=1cm,y=1cm,every node/.style={font=\small}]
  \coordinate (v) at (0,0);
  \draw[#4] (-0.7,0.55) -- (v);
  \draw[#5] (-0.7,-0.55) -- (v);
  \draw[#6] (v) -- (0.75,0);
  \fill (v) circle (1.8pt);
  \node[left]  at (-0.7,0.55)  {$#1$};
  \node[left]  at (-0.7,-0.55) {$#2$};
  \node[right] at (0.75,0)     {$#3$};
\end{tikzpicture}}}}

\newcommand{\qsV}[6]{\begin{tikzpicture}[sttree, x=0.62cm, y=0.62cm, baseline={(0,0.45)}]
  \stV{v7}{0,0}{7}\stV{v1}{1,0}{1}\stV{v2}{2,0}{2}\stV{v5}{3,0}{5}
  \stV[above left]{v3}{#2}{3}\stV[right]{v6}{#3}{6}
  \stV[#6]{v4}{#5}{4}
  \stE{v7}{v1}\stE{v1}{v2}\stE{v2}{v5}\stE{#1}{v3}\stE{v3}{v6}\stE{#4}{v4}
\end{tikzpicture}}

\title{Yang-Mills Lagrangians Manifesting\\ Color-Kinematics Duality}
\author[1]{Gareth Mansfield}
\affil[1]{Mani L. Bhaumik Institute for Theoretical Physics,
Department of Physics and Astronomy, University of California, Los Angeles, CA 90095, USA}
\date{}

\begin{document}
\hypersetup{pageanchor=false}

\maketitle

\thispagestyle{empty}

\vspace{10pt}

\begin{abstract}
    We write down two closed-form cubic Lagrangians whose Feynman rules automatically generate BCJ numerators for on-shell tree-level Yang-Mills theory. We construct one theory that computes $n$-point BCJ numerators for arbitrary $n$, and a second theory that describes scattering in the N$^k$MHV sector using a finite number of tensor fields with rank at most $k+1$. To construct the second action, we derive a novel set of BCJ numerators that are generated by an algebra related to the volume-preserving diffeomorphisms on an enlarged spacetime. By ``squaring'' our Yang-Mills actions, we recover corresponding gravity counterparts.
\end{abstract}

\newpage
\hypersetup{pageanchor=true}

{
  \hypersetup{linkcolor=black}
  \tableofcontents
}

\setcounter{page}{1}
\section{Introduction}
\label{sec:introduction}

Scattering amplitudes can shed light on structures of quantum field theory that are not manifest from a Lagrangian formulation. One example is the Bern-Carrasco-Johansson (BCJ) duality between color and kinematics~\cite{Bern:2008qj,Bern:2010ue}. This duality states that tree-level Yang-Mills amplitudes can be written as a sum over cubic diagrams in such a way that the kinematic numerator of each diagram obeys the same Jacobi relations as its color factor. A direct consequence is a large set of linear relations among color-ordered amplitudes, which have been proven using string-theory monodromy~\cite{Bjerrum-Bohr:2009ulz,Stieberger:2009hq} and on-shell recursion~\cite{Feng:2010my}. The color factors are well-understood to be associated to the gauge Lie algebra. At tree level, kinematic numerators satisfying the duality are known explicitly at all multiplicities, and there are many independent ways to construct them~\cite{Mafra:2011kj,Mafra:2015vca,Lee:2015upy,Bridges:2019siz,Garozzo:2018uzj,Teng:2017tbo,Fu:2017uzt,Du:2017kpo,Edison:2020ehu,Du:2017gnh,Bjerrum-Bohr:2016axv,Brandhuber:2021bsf,Brandhuber:2022enp,Chen:2022nei,Chen:2024gkj,Cao:2022vou,Chen:2023ekh}. Through analogy with the color factors, the kinematic numerators are believed to originate from the analogous notion of a ``kinematic Lie algebra''; however, this construction is not as well-understood and remains an active area of research.

The BCJ duality is particularly interesting because of what it implies for gravity. Before the duality was discovered, Kawai, Lewellen and Tye (KLT) showed that tree-level closed-string amplitudes can be written in terms of products of open-string amplitudes~\cite{Kawai:1985xq}. In the field-theory limit, this expresses gravity amplitudes as ``squares'' of gauge-theory amplitudes~\cite{Bern:1998ug}. Color-kinematics duality turns this into a simple rule known as the double copy: if we are given a set of numerators that satisfy the Jacobi relations, then we can replace each color factor with a second copy of the numerator, and the result is a valid gravity amplitude~\cite{Bern:2010yg,Bjerrum-Bohr:2010pnr}. The same rule can be applied to loop integrands~\cite{Bern:2010ue}, where it has been used to test the ultraviolet behavior of $\mc{N}=8$ supergravity at high loop orders~\cite{Bern:2012uf,Bern:2018jmv}. The double copy also relates many other pairs of theories~\cite{Cachazo:2014xea,Chiodaroli:2014xia}, and it has been extended to classical gravity~\cite{Monteiro:2014cda,Luna:2015paa}, where it is used to study the radiation and two-body dynamics relevant to gravitational-wave physics~\cite{Goldberger:2016iau,Kosower:2018adc,Bern:2019nnu}. We refer the reader to~\cite{Bern:2019prr,Bern:2022wqg,Adamo:2022dcm} for comprehensive reviews.

Despite these successes, the double copy remains opaque from a Lagrangian perspective. The standard actions
\begin{equation}
  \mc{L}_{\rm YM} = -\frac{1}{2}\,\mathrm{Tr}\big(F^2\big)\,,
  \qquad
  \mc{L}_{\rm grav} = \frac{2}{\kappa^2}\sqrt{-g}\,R\,,
  \label{eq:standard-actions}
\end{equation}
where $F^a_{\mu\nu} = \partial_\mu A^a_\nu - \partial_\nu A^a_\mu + g f^{abc} A^b_\mu A^c_\nu $, look completely different: the action on the left is a polynomial in the gauge field $A^a_\mu$, while the action on the right expands to an infinite power series in the graviton field $h_{\mu\nu}$, defined through $g_{\mu\nu}=\eta_{\mu\nu}+\kappa h_{\mu\nu}$. This motivates us to ask whether there is some way to rewrite these two Lagrangians that reveals a relation schematically of the form
\begin{equation}
  \mathcal{L}_{\rm grav} \sim \mathcal{L}_{\rm YM}^2\,.
  \label{eq:L-squared}
\end{equation}
An initial hint at such a relation is that, after making a particular set of field redefinitions and gauge choices, the gravitational action can be written so that its Lorentz indices factorize into independent ``left'' and ``right'' sets, mirroring the factorization of the KLT relations~\cite{Siegel:1993xq,Bern:1999ji,Hohm:2011dz,Cheung:2016say,Cheung:2017kzx}. Later, it was shown that if one has a Yang-Mills Lagrangian whose Feynman rules manifest color-kinematics duality, a corresponding gravity Lagrangian can be obtained by ``squaring'' it~\cite{Bern:2010yg}. Related constructions of gravity and other Lagrangians from the double copy appear in~\cite{Anastasiou:2018rdx,Borsten:2020xbt,Ferrero:2020vww,Beneke:2021ilf,Godazgar:2022gfw,Diaz-Jaramillo:2021wtl,Bonezzi:2022yuh,Bonezzi:2022bse}. In all of these approaches, the main unresolved step is to obtain such a ``manifestly BCJ'' Lagrangian for Yang-Mills theory in closed form.

In a pure Yang-Mills theory with Lie algebra $\mathfrak{g}$, the $n$-gluon tree-level amplitude admits a decomposition of the form
\begin{equation}
  \mathcal{A}_n = g^{n-2} \sum_{\Gamma\in \mathcal G_n}
  \frac{c_\Gamma\, n_\Gamma}{d_\Gamma}\,,
  \label{eq:bcj-decomp-intro}
\end{equation}
where $\Gamma$ runs over the set $\mathcal G_n$ of all cubic trees with $n$ external legs. This formula is written in terms of the gauge coupling $g$, a ``color factor'' $c_\Gamma$ built from the structure constants of $\mathfrak{g}$, a denominator $d_\Gamma=\prod_I p_I^2$ given by the product of the squared momenta $p_I^2$ of the internal edges of $\Gamma$, and a ``kinematic numerator'' $n_\Gamma$ which is a function of the polarizations $\varepsilon_i$ and momenta $p_i$ of the external gluons.

The decomposition~(\ref{eq:bcj-decomp-intro}) is not unique: the numerators may be altered by ``generalized gauge transformations'' that leave the amplitude unchanged~\cite{Bern:2008qj,Bern:2010ue,Vaman:2010ez}. Furthermore, due to the Jacobi identity, there exist triplets $(\Gamma,\Gamma',\Gamma'')$ of graphs for which $c_\Gamma\pm c_{\Gamma'}\pm c_{\Gamma''}=0$. The BCJ duality~\cite{Bern:2008qj} states that one can choose the numerators $n_\Gamma$ independently of the gauge algebra such that for all $\Gamma,\Gamma',\Gamma''\in \mathcal G_n$,
\begin{equation}
  c_\Gamma\pm c_{\Gamma'}\pm c_{\Gamma''}=0
  \quad\Longrightarrow\quad
  n_\Gamma\pm n_{\Gamma'}\pm n_{\Gamma''}=0
  \label{eq:bcj-duality}
\end{equation}
with the same signs on each side. In general, the numerators computed from the standard Feynman rules of the Lagrangian~(\ref{eq:standard-actions}) do not satisfy Eq.~(\ref{eq:bcj-duality}). Instead, terms must be reshuffled between Feynman diagrams in order for the duality to hold. The primary objective of this article is to obtain an action that performs this reshuffling automatically, so that its Feynman rules directly generate BCJ numerators at tree level.

The existence of Jacobi relations among numerators suggests that they arise from an underlying ``kinematic Lie algebra''. A secondary objective of ours is therefore to construct an explicit Lie algebra that generates BCJ numerators to all orders. The two problems are closely related, and we will address them simultaneously. Currently, kinematic algebras are best understood in restricted sectors. In self-dual Yang-Mills theory, the kinematic algebra was identified by Monteiro and O'Connell as the algebra of area-preserving diffeomorphisms~\cite{Monteiro:2011pc}, and related structures were explored in~\cite{Bjerrum-Bohr:2012kaa,Boels:2013bi,Monteiro:2022lwm,Campiglia:2021srh,Bonezzi:2023pox}. In the MHV sector of the full theory, the kinematic algebra is closely related to the Lie algebra of volume-preserving diffeomorphisms on spacetime~\cite{Monteiro:2011pc,Bjerrum-Bohr:2012kaa,Fu:2016plh}, and an extension of this algebra to the NMHV sector was constructed in~\cite{Chen:2019ywi,Chen:2021chy}. Kinematic algebras have also been constructed for the nonlinear sigma model~\cite{Cheung:2016prv,Cheung:2021zvb} and for Chern-Simons theory~\cite{Ben-Shahar:2021zww}. Further algebraic perspectives on color-kinematics duality appear in~\cite{Frost:2020eoa,Mizera:2019blq,Mizera:2017cqs,Fu:2018hpu,Lam:2021vly,Bonezzi:2026qxf}. More recently, a quasi-shuffle Hopf algebra constructed in~\cite{Chen:2022nei,Brandhuber:2022enp,Brandhuber:2021bsf} has been proven to generate BCJ numerators to all orders. However, it is a nontrivial task to pass from this rather abstract algebraic construction to a complete Lagrangian description, or to understand how this algebra relates to the algebra of diffeomorphisms.

Explicit manifestly BCJ Lagrangians also exist in the literature, but only in special cases. One approach is to begin with the standard Yang-Mills action and introduce a series of nonlocal interactions that sum to zero~\cite{Bern:2010yg,Tolotti:2013caa}. For example, given the Feynman-gauge Yang-Mills Lagrangian $\mathcal{L}$, the authors of~\cite{Bern:2010yg} consider
\begin{align}
    \mc L'=\mc L-\frac12g^3(f^{abi}f^{icj}+f^{cai}f^{ibj}+f^{bci}f^{iaj})f^{jde}\times\partial_{[\mu}A^a_{\nu]} A^b_\rho A^{c\mu} \frac{1}{\Box}(A^{d\nu} A^{e\rho}),\label{eq:BDHK-nonlocal}
\end{align}
where $1/\square$ denotes any Green's function of the d'Alembertian. The Lagrangians $\mathcal{L}$ and $\mathcal{L}'$ are equivalent, since they differ by a term that vanishes by the Jacobi identity. However, the additional contact term in $\mathcal{L}'$ generates an interaction vertex that shuffles terms between Feynman diagrams, altering the numerators without altering the overall amplitude. It was shown in~\cite{Bern:2010yg} that Eq.~(\ref{eq:BDHK-nonlocal}) automatically generates BCJ numerators for tree-level five-point scattering. In order to obtain a Yang-Mills Lagrangian that can be double copied, a nonlocal Lagrangian of this type must be written in a local, cubic form. The authors of~\cite{Bern:2010yg} accomplish this by introducing seven auxiliary fields, $B^{\mu\nu\rho}$, $Y^{\mu\nu}$, $X_{\mu\nu}$, $C^{\mu\nu\rho}_{(3)}$, $D^{\mu\nu\rho}_{(3)}$, $C^{\mu\nu\rho\sigma}_{(4)}$ and $D^{\mu\nu\rho\sigma}_{(4)}$, and obtain
\begin{align}\begin{split}
    \mathcal{L}'=&\,\frac{1}{2} A^{a \mu} \square A_\mu^a-B^{a \mu \nu \rho} \square B_{\mu \nu \rho}^a-g f^{a b c}\left(\partial_\mu A_\nu^a+\partial^\rho B_{\rho \mu \nu}^a\right) A^{b \mu} A^{c \nu}\\
    &+Y^{a \mu \nu} \square X_{\mu \nu}^a+D_{(3)}^{a \mu \nu \rho} \square C_{(3) \mu \nu \rho}^a+D_{(4)}^{a \mu \nu \rho \sigma} \square C_{(4) \mu \nu \rho \sigma}^a \\
& +g f^{a b c}\left(Y^{a \mu \nu} A_\mu^b A_\nu^c+\partial_\mu D_{(3)}^{a \mu \nu \rho} A_\nu^b A_\rho^c-\frac{1}{2} \partial_\mu D_{(4)}^{a \mu \nu \rho \sigma} \partial_{[\nu} A_{\rho]}^b A_\sigma^c\right) \\
& +g f^{a b c} X^{a \mu \nu}\left(\frac{1}{2} \partial_\rho C_{(3)}^{b \rho \sigma}{}_{\mu} \partial_{[\sigma} A_{\nu]}^c+\partial_\rho C_{(4)}^{b \rho \sigma}{ }_{\nu[\mu} A_{\sigma]}^c\right) .\end{split}\label{eq:BDHK-local}
\end{align}
Although not obvious from its form, Eq.~(\ref{eq:BDHK-local}) is equivalent to Eq.~(\ref{eq:BDHK-nonlocal}) once the auxiliary fields are eliminated using their equations of motion. But here the main obstacle to constructing a complete manifestly BCJ Lagrangian becomes clear. Eq.~(\ref{eq:BDHK-local}) only gives rise to duality-satisfying numerators through five points, and it is already quite complex. To extend this result to arbitrary multiplicity, an infinite series of higher-order terms is expected to be required~\cite{Bern:2010yg,Tolotti:2013caa}, and the complexity of the correction grows rapidly at each order: the authors of~\cite{Bern:2010yg} found a family of solutions at six points that required 108 additional terms. These terms were determined by enumerating all cubic graphs and solving the BCJ relations algebraically, and no closed formula generating them is known. The problem is further complicated by the non-uniqueness of the solution. Because there is a large space of valid BCJ numerators, there is also a large space of valid Lagrangians, and even if a simple closed-form Lagrangian exists, it may be difficult to pick out from this space.

Families of Lagrangians manifesting the duality through six points have been constructed in~\cite{Bern:2010yg,Tolotti:2013caa}, systematic algorithms for computing the higher-order contact terms are presented in~\cite{Tolotti:2013caa}, and a related amplitude-to-operator construction is given in~\cite{Carrasco:2025ymt}. A closed-form Lagrangian manifesting the duality for self-dual Yang-Mills theory was found in~\cite{Monteiro:2011pc}, and a family of closed-form Lagrangians expected to satisfy the duality in the NMHV sector was constructed in~\cite{Ben-Shahar:2022ixa}. An equation of motion manifesting a modified, ``covariant'' version of color-kinematics duality was found in~\cite{Cheung:2021zvb}. Lastly, a full action has in principle been obtained in the ten-dimensional pure spinor formalism~\cite{Ben-Shahar:2021doh}, but the resulting Feynman rules involve nested $b$-ghost operators acting on pure spinor superfields, rather than explicit functions of the gluon polarizations and momenta. It was later proven that pure spinor actions manifest tree-level color-kinematics duality, with explicit kinematic Lie algebras given by diffeomorphisms of pure spinor space~\cite{Borsten:2023reb}. More generally, it was shown in~\cite{Borsten:2021gyl} that tree-level color-kinematics duality can always be made manifest in an action by a combination of gauge fixing, field redefinitions and the introduction of auxiliary fields, and that this extends to loop level up to counterterms. These results do not, however, give the resulting action in closed form in terms of ordinary fields. It therefore remains an open problem to find a closed-form Yang-Mills Lagrangian, written in terms of ordinary fields and simple tensor operations, that manifests color-kinematics duality at all multiplicities.

In this article, we address this problem directly. We first give a general prescription for mapping non-crossing symmetric numerators onto a cubic Lagrangian, by means of a cotangent construction that restores crossing symmetry. This extends an approach of \cite{Fu:2016plh} which makes crossing symmetry of the numerators manifest and allows a Lagrangian to be read off directly from the algebra. Using this prescription, we write down a closed-form, cubic Lagrangian whose Feynman rules generate BCJ numerators for tree-level Yang-Mills theory, built from a particular shuffle algebra acting on a finite set of tensor fields at each multiplicity. We then construct a second Lagrangian, organized by helicity sector rather than the number of external particles, which in an appropriate gauge choice describes scattering in the N$^k$MHV sector in $d=4$ using a finite number of tensor fields of rank at most $k+1$. Its kinematic algebra is an extension of the Lie algebra of spacetime diffeomorphisms, and it generates a new set of BCJ numerators. Enacting a ``squaring'' procedure on either of these actions yields a corresponding gravity action, realizing the relation~(\ref{eq:L-squared}) explicitly. We present complete proofs, at physics rigor, that both of our Lagrangians generate tree-level Yang-Mills BCJ numerators. We note that, as is typical for most BCJ Lagrangian constructions thus far, the Lagrangians we write down have negative kinetic terms and are therefore non-unitary on the space of auxiliary fields. We also note that our Lagrangians will disagree with Yang-Mills off-shell and at loop level; in particular, all theories we write down are one-loop exact, while Yang-Mills is not. So significant work still remains to manifest the BCJ duality in the fully general case; for the status of color-kinematics duality at loop level, see e.g.~\cite{Bern:2013yya,Boels:2013bi}. The tree-level Lagrangians we construct enable us to develop a better understanding of the algebraic structure and the symmetry group underlying the duality, as well as to construct double-copied tree-level gravity actions.

The remainder of this article is organized as follows. In Section~\ref{sec:kinematic-algebras} we develop the relationship between kinematic algebras and Lagrangians and present our prescription for restoring crossing symmetry. Section~\ref{sec:lagrangian-construction} constructs the shuffle-algebra Lagrangian, and Section~\ref{sec:nkmhv} constructs the N$^k$MHV-sector Lagrangian as well as the corresponding double copy gravity Lagrangian. In Section~\ref{sec:diff} we provide a geometric interpretation of the MHV and N$^k$MHV Lagrangians in terms of various groups related to spacetime diffeomorphisms. We conclude and comment on future directions in Section~\ref{sec:discussion}. We also present explicit low-multiplicity checks in Appendix~\ref{app:examples}, and comment on a connection to a known Hopf algebra interpretation \cite{Chen:2022nei,Brandhuber:2022enp,Brandhuber:2021bsf} of BCJ numerators in Appendix~\ref{app:quasi-shuffle}.

\section{Kinematic Algebras and Lagrangians}
\label{sec:kinematic-algebras}

\subsection{Conventions and BCJ Numerators}
\label{sec:bcj-numerators}

Here we lay out our conventions and notations for manipulating BCJ numerators throughout the remainder of the article. Where appropriate, the conventions are chosen to align with \cite{Chen:2021chy} and \cite{Ben-Shahar:2022ixa}. We consider pure Yang-Mills theory with color Lie algebra $\mathfrak g$, and work in mostly-plus Minkowski signature throughout. The $n$-gluon tree-level Yang-Mills amplitude admits a decomposition of the form of Eq.~(\ref{eq:bcj-decomp-intro}), where $\Gamma$ runs over the set $\mc G_n$ consisting of the $(2n-5)!!$ cubic trees connecting $n$ external legs. We say that the $n_\Gamma$ are \textit{BCJ numerators} if they satisfy the Jacobi identity (\ref{eq:bcj-duality}). Given a decomposition of the amplitude into BCJ numerators $n_\Gamma$, we define the \textit{half-ladder numerator} $N(\sigma)$ as the numerator $n_\Gamma$ associated to the tree
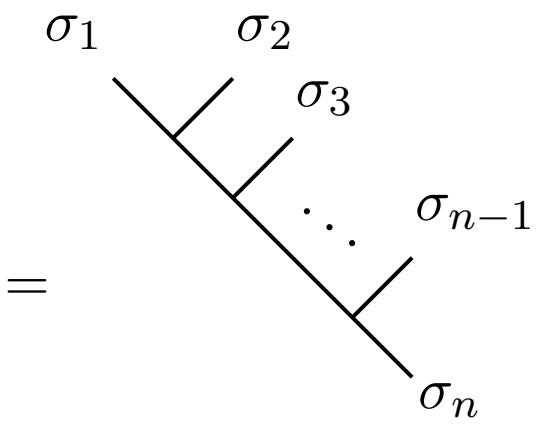
\begin{figure}[H]
    \centering

\tikzset{every picture/.style={line width=0.75pt}}

\begin{tikzpicture}[x=0.75pt,y=0.75pt,yscale=-0.75,xscale=0.75]

\draw    (100,120) -- (200,220) ;
\draw    (120,140) -- (140,120) ;
\draw    (180,200) -- (200,180) ;
\draw    (140,160) -- (160,140) ;

% Text Node
\draw (75,97) node [anchor=north west][inner sep=0.75pt]    {$\sigma _{1}$};
% Text Node
\draw (199,157) node [anchor=north west][inner sep=0.75pt]    {$\sigma _{n-1}$};
% Text Node
\draw (200,220) node [anchor=north west][inner sep=0.75pt]    {$\sigma _{n}$};
% Text Node
\draw (139,97) node [anchor=north west][inner sep=0.75pt]    {$\sigma _{2}$};
% Text Node
\draw (159,149) node [anchor=north west][inner sep=0.75pt]    {$\ddots $};
% Text Node
\draw (159,119) node [anchor=north west][inner sep=0.75pt]    {$\sigma _{3}$};
% Text Node
\draw (44,179) node [anchor=north west][inner sep=0.75pt]    {$\Gamma =$};

\end{tikzpicture}
\end{figure}
\noindent where $\sigma\in S_{n}$ is a permutation of the set $\{1,\ldots, n\}$. Given the values of a set of half-ladder numerators $N(1\omega n)$ for all permutations $\omega$ of $2\ldots n-1$, then the BCJ numerator corresponding to any arbitrary topology can be uniquely reconstructed by imposing antisymmetry and the Jacobi identity~\cite{DelDuca:1999rs}. Therefore to define a full set of BCJ numerators, it suffices to define only the half-ladder numerators.

We formally treat an $n$-point numerator $N(\omega)$ as an assignment to $\omega\in S_n$ of an element of the space of functions of the formal variables $(\varepsilon_i\cdot \varepsilon_j)$, $(p_i\cdot \varepsilon_j)$, $(p_i\cdot p_j)$ for $i,j\leq n$ that are linear in each $\varepsilon_i$, rational in the $p_i\cdot p_j$, and in which every term contains at least one factor $(\varepsilon_i\cdot\varepsilon_j)$, modulo transversality ($\varepsilon_i\cdot p_i=0$), momentum conservation ($\sum_i p_i=0$), and on-shellness ($p_i^2=0$). In this article we will exclusively consider local numerators, meaning that $N(\omega)$ will always have strictly polynomial dependence on $p_i\cdot p_j$, $\varepsilon_i\cdot p_j$, and $\varepsilon_i\cdot \varepsilon_j$.

We can now define a multilinear \textit{Lie monomial} as a way of combining a set of labels using nested commutators with each label used exactly once, e.g.\ $[[1,2],3]$ or $[2,[3,4]]$. A useful observation is that the elements of the set $\mc G_n$ are in one-to-one correspondence with the set of all such Lie monomials on a set of $n-1$ elements, up to an overall sign. In particular, for any tree $\Gamma\in \mc G_n$ we will let $\Gamma_i$ represent the Lie monomial associated to the tree $\Gamma$, with gluon $i$ identified as the root. For example, there are four distinct Lie monomials associated to the four-point $s$-channel Feynman diagram $\Gamma^s\in\mc G_4$:

\begin{figure}[H]
    \centering

\tikzset{every picture/.style={line width=0.75pt}}

\begin{tikzpicture}[x=0.75pt,y=0.75pt,yscale=-1,xscale=1]

\draw    (70,80) -- (90,100) ;
\draw    (70,120) -- (110,80) ;
\draw    (90,140) -- (50,100) ;
\draw    (170,80) -- (230,140) ;
\draw    (190,100) -- (210,80) ;
\draw    (210,120) -- (230,100) ;
\draw    (430,80) -- (490,140) ;
\draw    (450,100) -- (470,80) ;
\draw    (470,120) -- (490,100) ;
\draw    (320,81) -- (340,101) ;
\draw    (320,121) -- (360,81) ;
\draw    (340,141) -- (300,101) ;

% Text Node
\draw (59,59) node [anchor=north west][inner sep=0.75pt]    {$3$};
% Text Node
\draw (109,59) node [anchor=north west][inner sep=0.75pt]    {$4$};
% Text Node
\draw (39,79) node [anchor=north west][inner sep=0.75pt]    {$2$};
% Text Node
\draw (92,140) node [anchor=north west][inner sep=0.75pt]    {$1$};
% Text Node
\draw (159,59) node [anchor=north west][inner sep=0.75pt]    {$3$};
% Text Node
\draw (209,59) node [anchor=north west][inner sep=0.75pt]    {$4$};
% Text Node
\draw (235,79) node [anchor=north west][inner sep=0.75pt]    {$1$};
% Text Node
\draw (230,140) node [anchor=north west][inner sep=0.75pt]    {$2$};
% Text Node
\draw (419,59) node [anchor=north west][inner sep=0.75pt]    {$1$};
% Text Node
\draw (469,59) node [anchor=north west][inner sep=0.75pt]    {$2$};
% Text Node
\draw (495,79) node [anchor=north west][inner sep=0.75pt]    {$3$};
% Text Node
\draw (490,140) node [anchor=north west][inner sep=0.75pt]    {$4$};
% Text Node
\draw (309,60) node [anchor=north west][inner sep=0.75pt]    {$1$};
% Text Node
\draw (359,59) node [anchor=north west][inner sep=0.75pt]    {$2$};
% Text Node
\draw (289,79) node [anchor=north west][inner sep=0.75pt]    {$4$};
% Text Node
\draw (342,140) node [anchor=north west][inner sep=0.75pt]    {$3$};
% Text Node
\draw (29,169) node [anchor=north west][inner sep=0.75pt]    {$\Gamma _{1}^s =[ 2,[ 3,4]]$};
% Text Node
\draw (159,169) node [anchor=north west][inner sep=0.75pt]    {$\Gamma _{2}^s =[[ 3,4] ,1]$};
% Text Node
\draw (419,169) node [anchor=north west][inner sep=0.75pt]    {$\Gamma _{4}^s =[[ 1,2] ,3]$};
% Text Node
\draw (289,170) node [anchor=north west][inner sep=0.75pt]    {$\Gamma _{3}^s =[ 4,[ 1,2]]$};

\end{tikzpicture}
\caption{All Lie monomials that can be obtained from the 4-point $s$-channel Feynman diagram $\Gamma^s\in \mc G_4$. The four depicted trees are isomorphic as graphs, and differ only in the identification of the root leg. }
\end{figure}
Given any function $f$ of orderings $\omega\in S_n$ valued in the space of Lorentz invariants described earlier, we may extend it to Lie monomials by expanding the commutators linearly, with the root leg placed in the final position. For example,
\begin{equation}
  f(\Gamma^s_4, 4) = f([[1,2],3]\,4)
  = f(1234) - f(2134) - f(3124) + f(3214)\,.
  \label{eq:bracket-expansion}
\end{equation}
Note that because $\Gamma_i$ carries a sign ambiguity, so does $f(\Gamma_i,i)$. Now following the nomenclature of \cite{Chen:2019ywi,Chen:2021chy}, we introduce the notion of a BCJ \textit{pre-numerator} $\mc N$, which refers to any expression that is related to a half-ladder numerator via
\begin{align}
   \mc N ([[\ldots [[1,\omega_2],\omega_3],\ldots],\omega_{n-1}],n)=N(1\omega n),\label{eq:num-from-prenum}
\end{align}
where $N(1\omega n)$ is a BCJ half-ladder numerator, and $\omega=\omega_2\ldots \omega_{n-1}$ is a permutation of the set $\{2,\ldots,n-1\}$. The amplitude can be decomposed in terms of any set of pre-numerators as
\begin{align}
    \mc A_n=g^{n-2}\sum_{\Gamma\in \mc G_n}\frac{ \mc C(\Gamma_n,n)\mc N(\Gamma_n,n)}{d_\Gamma},\label{eq:prenum-decomp}
\end{align}
where $\Gamma$ runs over all cubic trees. In Eq.~(\ref{eq:prenum-decomp}), the color factor is written in terms of the Lie algebra generators $t$ as
\begin{align}
    \mc C(\omega_1\ldots \omega_n)=2\Tr(t^{a_{\omega_1}}\ldots t^{a_{\omega_n}}),
\end{align}
where the trace form is normalized such that $\Tr(t^a t^b)=\frac12\delta^{ab}$, and $[t^a,t^b]=if^{abc}t^c$. We directly observe from this formula that because the action of $\Gamma_n$ appears twice, the sign ambiguity in the definition of $\Gamma_n$ does not affect the overall amplitude. Furthermore, because the trace form is invariant, meaning that
\begin{align}
    \Tr([t^{a_1},t^{a_2}]t^{a_3})=\Tr(t^{a_1}[t^{a_2},t^{a_3}]),
\end{align}
it follows that $\mc C(\Gamma_i,i)=\pm \mc C(\Gamma_j, j)$ for any $i,j$.

Lastly, we say that a pre-numerator $\mc N$ is \textit{$S_{n-1}$-covariant} if it satisfies the identity
\begin{align}
    \mc N(\omega_1\ldots \omega_{n-1}n)=\mc N(1\ldots n)|_{\omega}
\end{align}
for any $\omega\in S_{n-1}$. Here and throughout the article, the notation $|_{\omega}$ denotes a relabeling of the polarizations, momenta, and color factors of the external gluons, e.g.\ $(\varepsilon_i\cdot \varepsilon_j)|_{\omega}=(\varepsilon_{\omega_i}\cdot \varepsilon_{\omega_j})$.

\subsection{Symmetric Numerators}
\label{sec:crossing-symmetry}

In a Lagrangian formalism, the numerator associated to any diagram whose external states are identical bosons must depend only on the graph $\Gamma$ itself, and cannot depend on any choice of external leg. Stated more precisely, any Lagrangian will generate numerators that satisfy $n_{\sigma(\Gamma)}=n_{\Gamma}|_{\sigma}$ for all $\sigma\in S_n$; we say that a numerator is ``manifestly crossing symmetric'' if it satisfies this property. This complicates our task, because many of the known closed-form BCJ numerators in the literature ~\cite{Chen:2022nei,Brandhuber:2022enp,Brandhuber:2021bsf,Cheung:2021zvb,Fu:2017uzt} are not manifestly crossing symmetric. Furthermore, the decomposition (\ref{eq:prenum-decomp}) itself singles out leg $n$ as special.

We can circumvent this difficulty by considering a new decomposition of the amplitude which treats all particles on equal footing. We call an expression $\tilde {\mc N}$ a \textit{symmetric numerator} if it is $S_n$-covariant,
\begin{align}
    \tilde {\mc N}(\omega_1\ldots \omega_n)=\tilde {\mc N}(1\ldots n)|_{\omega},\label{eq:relabeling-covariant}
\end{align}
and also satisfies the property that the Yang-Mills amplitude can be decomposed as
\begin{align}
    \mc A_n=g^{n-2}\sum_{i=1}^n\sum_{\Gamma\in \mc G_n} \frac{\mc C(\Gamma_i,i) \tilde{\mc N}(\Gamma_i,i)}{d_\Gamma}.\label{eq:crossing-decomp}
\end{align}
This gives a manifestly relabeling invariant representation of the amplitude. If we collect this back into the $c_\Gamma n_\Gamma$ basis of Eq.~(\ref{eq:bcj-decomp-intro}), we find that the numerator associated to any graph is given by the sum of $\tilde {\mc N}$ over all possible choices for the root edge, i.e.
\begin{align}
    n_\Gamma=\sum_{i=1}^n \tilde{\mc N}(\Gamma_i,i),\label{eq:n-from-Ntilde}
\end{align}
where we fix the sign of $\Gamma_i$ by demanding that $\mc C(\Gamma_i,i)=\mc C(\Gamma_n,n)$ for all $i$. For example, a five-point half-ladder numerator is written in terms of the symmetric numerator as
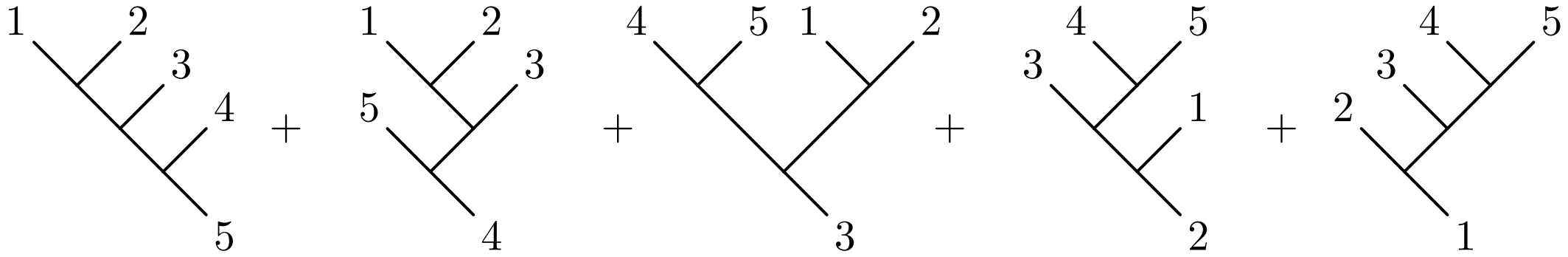
\begin{figure}[H]
  \centering
  \begin{tikzpicture}[execute at begin picture={\thinmuskip=0mu\thickmuskip=3mu\def\bk{\mkern-1mu}},
      term/.style  = {inner sep=0pt, outer sep=0pt, anchor=base west},
      plus/.style  = {term, xshift=0.19em},
      under/.style = {rrtree, shift={($(#1.south)+(0,-5.3)$)}},
    ]
    \node[term] (lhs) at (0,0) {$N(12345)={}$};
    \node[term] (t5) at (lhs.base east) {$\tilde{\mathcal N}(\bk[\bk[\bk[1,2],3],4]5)$};
    \node[plus] (p1) at (t5.base east)  {$+$};
    \node[plus] (t4) at (p1.base east)  {$\tilde{\mathcal N}(\bk[5,[\bk[1,2],3]\bk]4)$};
    \node[plus] (p2) at (t4.base east)  {$+$};
    \node[plus] (t3) at (p2.base east)  {$\tilde{\mathcal N}(\bk[\bk[4,5],[1,2]\bk]3)$};
    \node[plus] (p3) at (t3.base east)  {$+$};
    \node[plus] (t2) at (p3.base east)  {$\tilde{\mathcal N}(\bk[\bk[3,[4,5]\bk],1]2)$};
    \node[plus] (p4) at (t2.base east)  {$+$};
    \node[plus] (t1) at (p4.base east)  {$\tilde{\mathcal N}(\bk[2,[3,[4,5]\bk]\bk]1)\rlap{.}$};
    \begin{scope}[under=t5, xshift=11pt]
      \draw (0,0)--(-1,1) (-1,1)--(-2,2) (-2,2)--(-3,3) (-2,2)--(-1,3) (-1,1)--(0,2) (0,0)--(1,1) (0,0)--(1,-1);
      \node[rrlbl,anchor=south east] at (-3,3) {$1$};
      \node[rrlbl,anchor=south west] at (-1,3) {$2$};
      \node[rrlbl,anchor=south west] at (0,2) {$3$};
      \node[rrlbl,anchor=south west] at (1,1) {$4$};
      \node[rrlbl,anchor=north west] at (1,-1) {$5$};
    \end{scope}
    \begin{scope}[under=t4, xshift=-5.5pt]
      \draw (0,0)--(-1,1) (0,0)--(1,1) (1,1)--(0,2) (0,2)--(-1,3) (0,2)--(1,3) (1,1)--(2,2) (0,0)--(1,-1);
      \node[rrlbl,anchor=south east] at (-1,1) {$5$};
      \node[rrlbl,anchor=south east] at (-1,3) {$1$};
      \node[rrlbl,anchor=south west] at (1,3) {$2$};
      \node[rrlbl,anchor=south west] at (2,2) {$3$};
      \node[rrlbl,anchor=north west] at (1,-1) {$4$};
    \end{scope}
    \begin{scope}[under=t3]
      \draw (0,0)--(-2,2) (-2,2)--(-3,3) (-2,2)--(-1,3) (0,0)--(2,2) (2,2)--(1,3) (2,2)--(3,3) (0,0)--(1,-1);
      \node[rrlbl,anchor=south east] at (-3,3) {$4$};
      \node[rrlbl,anchor=south west] at (-1,3) {$5$};
      \node[rrlbl,anchor=south east] at (1,3) {$1$};
      \node[rrlbl,anchor=south west] at (3,3) {$2$};
      \node[rrlbl,anchor=north west] at (1,-1) {$3$};
    \end{scope}
    \begin{scope}[under=t2, xshift=5.5pt]
      \draw (0,0)--(-1,1) (-1,1)--(-2,2) (-1,1)--(0,2) (0,2)--(-1,3) (0,2)--(1,3) (0,0)--(1,1) (0,0)--(1,-1);
      \node[rrlbl,anchor=south east] at (-2,2) {$3$};
      \node[rrlbl,anchor=south east] at (-1,3) {$4$};
      \node[rrlbl,anchor=south west] at (1,3) {$5$};
      \node[rrlbl,anchor=south west] at (1,1) {$1$};
      \node[rrlbl,anchor=north west] at (1,-1) {$2$};
    \end{scope}
    \begin{scope}[under=t1, xshift=-11pt]
      \draw (0,0)--(-1,1) (0,0)--(1,1) (1,1)--(0,2) (1,1)--(2,2) (2,2)--(1,3) (2,2)--(3,3) (0,0)--(1,-1);
      \node[rrlbl,anchor=south east] at (-1,1) {$2$};
      \node[rrlbl,anchor=south east] at (0,2) {$3$};
      \node[rrlbl,anchor=south east] at (1,3) {$4$};
      \node[rrlbl,anchor=south west] at (3,3) {$5$};
      \node[rrlbl,anchor=north west] at (1,-1) {$1$};
    \end{scope}
    \foreach \p in {p1,p2,p3,p4}
      \node at ($(\p.center |- t5.south)+(0,-4.3*11pt)$) {$+$};
  \end{tikzpicture}
  \caption{The numerator of the five-point half-ladder as the sum (\ref{eq:n-from-Ntilde}) over the five choices of root leg. All five graphs have the same half-ladder topology, and differ only in the identification of the root leg. The sum over the choice of root leg restores crossing symmetry to the numerators $n_\Gamma$.}
  \label{fig:rerooting}
\end{figure}
The numerators generated by (\ref{eq:n-from-Ntilde}) automatically satisfy both the Jacobi identity and the crossing symmetry relation $n_{\sigma(\Gamma)}=n_{\Gamma}|_{\sigma}$. Therefore if a Lagrangian generates numerators of the form (\ref{eq:n-from-Ntilde}), then it must be manifestly BCJ. Due to the manifest crossing symmetry in this approach, this will generally be easier to argue than proving the Lagrangian generates an expression of the form (\ref{eq:bcj-decomp-intro}) or (\ref{eq:prenum-decomp}).

This construction of $\tilde{\mc N}$ is very useful, because it turns out that it is quite easy to construct a symmetric numerator if one already knows a pre-numerator, by using a procedure that essentially ``averages'' a pre-numerator $\mc N$ over the choice of the root leg. There are already many well-understood examples of pre-numerators in the literature, so this gives us a straightforward way to proceed without needing to worry about crossing symmetry.

To construct a symmetric numerator given a pre-numerator $\mc N$, let $P$ be any operator on the space of functions of Lorentz invariants from Section \ref{sec:bcj-numerators} that commutes with relabelings, $P(f|_\sigma)=P(f)|_{\sigma}$ for any permutation $\sigma$ that fixes $n$, is linear over rational functions of Mandelstam invariants (e.g.\ $P(f/(p_i\cdot p_j))=P(f)/(p_i\cdot p_j)$), and satisfies the identity
\begin{align}
    \sum_{i=1}^n P (f|_{i\leftrightarrow n})|_{i\leftrightarrow n}=f.\label{eq:pou}
\end{align}
Then the $\tilde{\mc N}$ related to $\mc N$ via
\begin{align}
    \tilde{\mc N}(\omega)=P(\mc N(1\ldots n))|_\omega\label{eq:def-N}
\end{align}
is a symmetric numerator in the sense of Eq.~(\ref{eq:crossing-decomp}). This statement is essentially a broader generalization of the procedure used to construct ``bi-scalar'' numerators studied in \cite{Ben-Shahar:2022ixa}, where it simplified the authors' analysis. It appears complicated at a glance, but there are simple choices one can make for the operator $P$ that satisfy all of the stated requirements. For example, Section~\ref{sec:lagrangian-construction} uses the operator
\begin{align}
    P_s(f(\omega))&=\frac1n f(\omega),
\end{align}
which one can straightforwardly check satisfies all of the required constraints. Section~\ref{sec:nkmhv} will make use of a more complicated $P$ operator in Eq.~(\ref{eq:sector-num1}), and the proof we present here is sufficiently general to cover both cases. In general, we find that a well-chosen $P$ operator can ultimately produce a much simpler Lagrangian.

This construction works as follows. We can extend $P$ to expressions involving color factors by defining $P(t^a\otimes f)\equiv t^a\otimes Pf$. Relabeling invariance of the amplitude ($\mc A_n|_{i\leftrightarrow n}=\mc A_n$) plus Eq.~(\ref{eq:pou}) then imply that
\begin{align}
    \mc A_n&=\sum_i P(\mc A_n|_{i \leftrightarrow n})|_{i \leftrightarrow n}=\sum_i P(\mc A_n)|_{i\leftrightarrow n}.
\end{align}
Now if we expand the amplitude as a sum of pre-numerators, we obtain
\begin{align}
    \mc A_n&=g^{n-2}\sum_{i=1}^n \sum_{\Gamma\in \mc G_n}\frac{\mc C(\Gamma_n, n)P(\mc N(\Gamma_n, n))}{d_{\Gamma}}\Big|_{i\leftrightarrow n}=g^{n-2}\sum_{i=1}^n\sum_{\Gamma\in \mc G_n}\frac{\mc C(\Gamma_n, n)\tilde {\mc N}(\Gamma_n, n)}{d_{\Gamma}}\Big|_{i\leftrightarrow n},\label{eq:step2}
\end{align}
where the first equality uses the linearity of $P$ over $d_\Gamma$, and the second uses the $S_{n-1}$ covariance of $\mc N$ and the operator $P$, together with Eq.~(\ref{eq:def-N}). We can simplify this expression as follows. Let $\Gamma^{(i\leftrightarrow n)}\in\mc G_n$ denote the tree obtained from $\Gamma$ by swapping labels $i$ and $n$. Since $\mc C$, $\tilde{\mc N}$, and $d_\Gamma$ are all $S_n$-covariant, we can rewrite (\ref{eq:step2}) as
\begin{align}
    \mc A_n=g^{n-2}\sum_{i=1}^n\sum_{\Gamma\in \mc G_n} \frac{\mc C(\Gamma_i^{(i\leftrightarrow n)},i) \tilde{\mc N}(\Gamma_i^{(i\leftrightarrow n)},i)}{d_{\Gamma^{(i\leftrightarrow n)}}}.
\end{align}
But sending $\Gamma\mapsto \Gamma^{(i\leftrightarrow n)}$ is a bijection on $\mc G_n$, so we can just rewrite the above sum as Eq.~(\ref{eq:crossing-decomp}).

To summarize, we now have defined three subtly different classes of numerator-like objects: a half-ladder numerator $N$, a pre-numerator $\mc N$, and a symmetric numerator $\tilde {\mc N}$. The symmetric numerator $\tilde {\mc N}$ will be the most natural object to work with when constructing Lagrangians due to its role in manifesting crossing symmetry. However, we will still be required to work with the other two forms in order to make contact with existing numerators in the literature.

\subsection{Cotangent Construction}
\label{sec:cotangent}

In this section, we describe our general framework for determining a Lagrangian given a symmetric numerator. A summary of this procedure is outlined below.

\begin{tcolorbox}[strategybox, title=General Strategy]
Our pipeline for generating a manifestly BCJ Lagrangian will work by the following steps:
\begin{enumerate}
    \item Determine an $S_{n-1}$-covariant pre-numerator $\mc N$. In this article, we will use several different families of pre-numerators, but all will ultimately be derived from the ``increasing-tree'' numerators of \cite{Du:2017kpo}.
    \item Choose an operator $P$ satisfying (\ref{eq:pou}), and define a symmetric numerator $\tilde {\mc N}$ by acting on $\mc N$ with $P$.
    \item Determine a pre-Lie algebra $(\mathfrak A,\star,\expval{,})$ for which $\expval{\xi_1\star\ldots\star \xi_{n-1},\xi_n}=2\tilde {\mc N}(1\ldots n)$. This is the most involved step of the construction, and is the primary focus of Sections \ref{sec:lagrangian-construction} and \ref{sec:nkmhv}.
    \item Read off the Lagrangian directly from Eqs.~(\ref{eq:kinetic-term})-(\ref{eq:cotangent-lagrangian}); this step is automatic.
\end{enumerate}
\end{tcolorbox}
\noindent Steps 1 and 2 have been explained in the previous sections. For the remainder of this section, we will elaborate on steps 3 and 4.
We will prove that the action produced by this procedure generates the correct tree-level, on-shell Yang-Mills amplitudes.

First we define some terminology. Let $\star:V\times V\to V$ be a bilinear operator on a vector space $V$, for which the following identity holds:
\begin{align}
    (H_1\star H_2)\star H_3-(H_1\star H_3)\star H_2=H_1\star (H_2\star H_3-H_3\star H_2).\label{eq:prelie}
\end{align}
A vector space with a bilinear operator satisfying (\ref{eq:prelie}) is called a pre-Lie algebra \cite{Gerstenhaber1963,Burde2006}.\footnote{More precisely, (\ref{eq:prelie}) is the definition of a \textit{right} pre-Lie algebra. Our choice to use right pre-Lie algebras is arbitrary, and it is possible to rewrite all constructions in this paper using the complementary notion of left pre-Lie algebras. Throughout the article, the term ``pre-Lie algebra'' will always refer to a right pre-Lie algebra.} If $\star$ satisfies Eq.~(\ref{eq:prelie}), then the bracket defined by
\begin{align}
    [H_1,H_2]=H_1\star H_2-H_2\star H_1
\end{align}
satisfies the Jacobi identity, and therefore turns $V$ into a Lie algebra. Note that the $\star$ product is not assumed to be associative, and the products we consider in this paper will generically violate associativity. This property will differentiate the constructions we consider in this paper from the quasi-shuffle Hopf algebras of \cite{Brandhuber:2021bsf,Brandhuber:2022enp,Chen:2022nei}, which are all equipped with an associative $\star$ product. We comment further on the connection to these algebras in Appendix \ref{app:quasi-shuffle}.

Now say we have chosen a symmetric numerator $\tilde {\mc N}$ via steps 1 and 2 above, and we would now like to write down a Lagrangian that generates this numerator. To do this, we pick a set of fields $H^{(i)}_I$ that our theory will be built on, where $I$ is a tensor index and $(i)$ runs over a set of labels of different field species. Rather than defining the Lagrangian right away, we first build up a more abstract construction in relation to the numerator $\tilde {\mc N}$. Let $\mathfrak A$ denote the vector space of $H_I^{(i)}$ field configurations. For the purposes of studying scattering amplitudes, it is simplest to restrict to those field configurations that are finite linear combinations of plane wave states, following the formalism of \cite{Reiterer:2019dys,Rosly:1996vr,Mizera:2018jbh}. We can therefore denote a set of basis elements as fields of the form $H(p)=T_{\mu_1\ldots \mu_m} e^{ip\cdot x}$ where $T$ is a tensor, and define $\mathfrak A$ as the complex vector space spanned by these states.

We then choose a pre-Lie product on $\mathfrak A$, and a symmetric nondegenerate bilinear form $\expval{,}$, with the property that
\begin{align}
    \expval{\xi_1\star \ldots \star \xi_{m-1},\xi_m}=2\tilde {\mc N}(1\ldots m)\label{eq:min-num}
\end{align}
for all $3\leq m\leq n$, where $\xi_i= \varepsilon_i e^{ip_i\cdot x}$ is an element of $\mathfrak A$ corresponding to gluon $i$. The $\star$ products written as above will always be assumed to be ``left-nested'', so that $\xi_1\star\ldots \star \,\xi_{m-1}=(\ldots ((\xi_1\star \xi_2)\star\xi_3)\star\ldots)\star \xi_{m-1}$. Finding such a $\star$ and $\expval{,}$ for a given numerator $\tilde{\mc N}$ is generally very difficult, and will be the main focus of Sections~\ref{sec:lagrangian-construction} and~\ref{sec:nkmhv}. The bracket $[H_1,H_2]=H_1\star H_2-H_2\star H_1$ turns $\mathfrak A$ into a Lie algebra, which we call the theory's \textit{kinematic algebra}.

We first attempt a naive construction to see where it fails. Consider the equation of motion
\begin{align}
    M_{ik}\square H^{c,i}=-g f^{abc}V_{ijk}\, H^{a,i} H^{b,j},\label{eq:eom}
\end{align}
where the operators $M,V$ are defined in relation to $\mathfrak A$ via
\begin{align}
    H^iM_{ij} H^j\delta^{p}_{-q}&=\langle{H^i(p),H^j(q)}\rangle,\label{eq:kinetic-term}\\
    V_{ijk}H^iH^j H^k\delta^{p+q}_{-r}&=i\sqrt 2\,\langle{H^i(p)\star H^j(q), H^k(r)} \rangle .\label{eq:interaction-term}
\end{align}
Solving the equation of motion (\ref{eq:eom}) perturbatively generates the following sum over cubic tree-level diagrams:
\begin{align}
    2^{n/2}g^{n-2}\sum_{\Gamma\in\mc G_n}\frac{\mc C(\Gamma_n,n)\,\tilde{\mc N}(\Gamma_n,n)}{d_\Gamma},\label{eq:eom_num}
\end{align}
which is the $i=n$ term of Eq.~(\ref{eq:crossing-decomp}), up to a rescaling.

Our goal then is to write down a Lagrangian that generates the average of Eq.~(\ref{eq:eom_num}) over the choice of root leg. The simplest way that this could happen would be to find an action whose variation with respect to $H$ is (\ref{eq:eom}). Its tree amplitudes would then be given by (\ref{eq:eom_num}), and since amplitudes derived from an action are automatically invariant under relabeling, the result would be the same for every choice of root, and hence equal to its own average. However, in general, it is not possible to construct an action $S[H^i]$ out of the original fields that, when varied, produces the same equation of motion, unless the equations of motion satisfy particular Helmholtz integrability conditions \cite{Helmholtz1887,Douglas:1941inverse}. For example, a reasonable candidate Lagrangian would be
\begin{align}
    \mc L= \frac12 H^{a,i} M_{ij}\square H^{a,j}+ g f^{abc}\,V_{ijk}H^{a,i} H^{b,j} H^{c,k}.
\end{align}
But its variation reproduces (\ref{eq:eom}) up to an overall scaling of $g$ if and only if the form $\expval{,}$ is invariant, $\expval{[H_1,H_2],H_3}=\expval{H_1,[H_2,H_3]}$, which is the integrability condition imposed in~\cite{Helmholtz1887,Douglas:1941inverse}. In general, our form $\expval{,}$ is not invariant, so we need a different solution.

If we allow for the introduction of auxiliary fields, then this can always be accomplished using a construction known as the cotangent field theory \cite{Costello:2011but}. For each field $H^i$, we introduce a ``dual'' Lagrange multiplier field $\tilde H^i$. We then consider the Lagrangian
\begin{align}
    \mc L=  \tilde H^{a,i} M_{ij}\square H^{a,j}+ g f^{abc}\,V_{ijk}H^{a,i} H^{b,j} \tilde H^{c,k},\label{eq:cotangent-lagrangian}
\end{align}
whose Feynman rules are
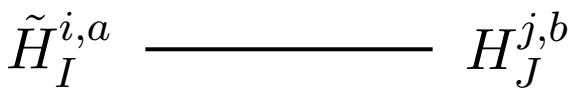
\begin{align*}
\vcenter{\hbox{\makebox[3.8cm][c]{\begin{tikzpicture}[x=1cm,y=1cm,line width=0.75pt]
  \draw (0,0) node[left=2pt] {$\tilde H^{i,a}_I$} -- (1.9,0) node[right=2pt] {$H^{j,b}_J$};
\end{tikzpicture}}}}
\quad&=\frac{-i\delta^{ab}\,D^{IJ}_{ij}}{p^{2}},\\[10pt]
\vcenter{\hbox{\makebox[3.8cm][c]
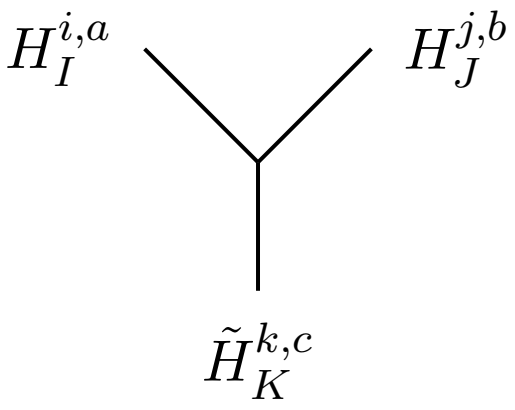
{\begin{tikzpicture}[x=1cm,y=1cm,line width=0.75pt]
  \coordinate (v) at (0,0);
  \draw (-0.75,0.75) node[left=2pt] {$H^{i,a}_I$} -- (v);
  \draw (0.75,0.75) node[right=2pt] {$H^{j,b}_J$} -- (v);
  \draw (v) -- (0,-0.85) node[below=2pt] {$\tilde H^{k,c}_K$};
\end{tikzpicture}}}}
\quad&=ig f^{abc}\big(V^{IJK}_{ijk}-V^{JIK}_{jik}\big),
\end{align*}
\noindent where $D_{ij}=(M^{-1})_{ij}$. Varying this action with respect to $\tilde H$ recovers the equation of motion (\ref{eq:eom}). Therefore given any equation of motion, we can automatically construct an action principle in this manner. Our claim now is that this also extends to amplitudes. The idea is that the Feynman rules of this Lagrangian enforce that all tree-level amplitudes vanish except for those in which exactly one external field is a $\tilde H$, and all the rest are $H$ fields. Then summing over all choices of external leg that the $\tilde H$ sits on effectively implements a sum over the root. Below we prove that if the $\star$ product satisfies the pre-Lie identity and satisfies Eq.~(\ref{eq:min-num}) for some symmetric numerator $\tilde{\mc N}$ and all $3\leq m\leq n$, and $\expval{,}$ is symmetric and nondegenerate, then the Lagrangian (\ref{eq:cotangent-lagrangian}) generates manifestly BCJ Yang-Mills numerators up to $n$ points.

We can see this as follows. Since the propagator of (\ref{eq:cotangent-lagrangian}) has an incoming $H$ and an outgoing $\tilde H$, and every vertex has 2 $H$ lines and one $\tilde H$ line, every tree diagram in the theory has exactly one external $\tilde H$ leg. Therefore the amplitude for the scattering of $n$ gauge field states $A=(H+\tilde H)/\sqrt 2$ expands out into a sum of $H\ldots H\to \tilde H$ amplitudes:
\begin{align}
    \mc A_n(A_1,\ldots,A_n)=\frac{1}{\sqrt2^{\,n}}\sum_{i=1}^n \mc A_n(H_1,\ldots,\hat H_i,\ldots, H_{n}\to \tilde H_i)
\end{align}
where a $\hat H_i$ denotes that $H_i$ is omitted from the incoming states. Expanding this out using the Feynman rules of (\ref{eq:cotangent-lagrangian}) gives the amplitude as
\begin{align}
    \mc A_n&=\frac{g^{n-2}}{2}\sum_{\Gamma\in \mc G_n}\sum_{i=1}^n\frac{\mc C(\Gamma_i,i)\langle\Gamma_i(\xi_1\ldots \hat \xi_i\ldots \xi_{n}), \xi_i\rangle}{d_\Gamma}.\label{eq:AmpFromN}
\end{align}
Here the nested commutators $\Gamma_i(\xi_1\ldots\hat\xi_i\ldots\xi_n)$ are evaluated with the bracket $[H_1,H_2]=H_1\star H_2-H_2\star H_1$ of $\mathfrak A$. From here we argue that
\begin{align}
    \langle\Gamma_i(\xi_1\ldots \hat \xi_i\ldots \xi_{n}), \xi_i\rangle=2\,\tilde{\mc N}(\Gamma_i,i).\label{eq:Gamma-N}
\end{align}
This statement would follow immediately from (\ref{eq:min-num}) if $\star$ were associative. For non-associative $\star$, adjoin to $\mathfrak A$ a vector $e$ with $e\star b=b$, and for $b\in\mathfrak A$ let $R_b(x)=x\star b$. For a word $w=w_1\ldots w_m$ of gluon labels, define the map $ \rho_w=R_{w_m}\circ \ldots \circ R_{w_1}$ and extend by linearity to Lie monomials expanded as in (\ref{eq:bracket-expansion}). We want to prove $\rho_{\beta}=R_{\beta(\xi)}$ for any Lie monomial $\beta$. Assume this holds for all $\beta$ of length $\leq m$; it is trivially true for $m=1$. Then if $\beta=[\beta_L,\beta_R]$ has length $m+1$,
\begin{align}
\rho_\beta=\rho_{\beta_R}\circ\rho_{\beta_L}-\rho_{\beta_L}\circ\rho_{\beta_R}
=R_{\beta_R(\xi)}\circ R_{\beta_L(\xi)}-R_{\beta_L(\xi)}\circ R_{\beta_R(\xi)}
=R_{[\beta_L(\xi),\beta_R(\xi)]}=R_{\beta(\xi)},
\end{align}
where the second equality is the inductive hypothesis, and the third is (\ref{eq:prelie}). Therefore we obtain
\begin{align}
\langle\Gamma_i(\xi_1\ldots \hat\xi_i\ldots \xi_n),\xi_i\rangle
=\langle R_{\Gamma_i(\xi_1\ldots \hat\xi_i\ldots \xi_n)}(e),\xi_i\rangle
=\langle \rho_{\Gamma_i}(e),\xi_i\rangle
=2\,\tilde{\mc N}(\Gamma_i,i),
\end{align}
where the final equality is (\ref{eq:min-num}). This reproduces (\ref{eq:Gamma-N}) as desired. Plugging into (\ref{eq:AmpFromN}) we find that the amplitude is equivalent to
\begin{align}
    \mc A_n&=g^{n-2}\sum_{i=1}^n\sum_{\Gamma\in \mc G_n} \frac{ \mc C(\Gamma_i,i)\tilde{\mc N}(\Gamma_i,i)}{d_\Gamma},
\end{align}
which is exactly the expression for the Yang-Mills amplitude provided in Eq.~(\ref{eq:crossing-decomp}). This completes the proof.

We also note that the action produced by this procedure is one-loop exact, meaning that there are no diagrams in the theory with two or more loops. This is true of any cotangent theory. We can see this as follows. Every vertex involves exactly one $\tilde H$ field, and every internal edge involves exactly one $\tilde H$ field. This forces the number of vertices to be greater than or equal to the number of internal edges. By the Euler formula $L=E-V+1$, this forces any diagram to have at most one loop.

As a brief aside before moving forward, we can use the cotangent Lagrangian to construct an analogue of Eq.~(\ref{eq:min-num}) that writes the pre-numerator $\mc N$, rather than the symmetric numerator $\tilde{\mc N}$, in terms of a nested commutator operation. This is known as the cotangent algebra of $\mathfrak A$ \cite{Drinfeld:1986in}. This is not a necessary ingredient in our procedure for constructing Lagrangians, but will be helpful for the symmetry analysis in Sec.~\ref{sec:diff}. The algebra we construct is in some sense a generalization of the one used to rewrite the Yang-Mills Lagrangian in \cite{Fu:2016plh}.

As a vector space, the cotangent algebra is $\mathfrak B=\mathfrak A\oplus \mathfrak A$,\footnote{In the standard treatment the cotangent Lie algebra is defined on the vector space $\mathfrak A\oplus \mathfrak A^*$, where $\mathfrak A^*$ is the dual of $\mathfrak A$. Our definition, which uses $\mathfrak A\oplus \mathfrak A$, is a subspace of $\mathfrak A\oplus \mathfrak A^*$ obtained by identifying the right copy of $\mathfrak A$ with the subset of $\mathfrak A^*$ given by the image of the map $H\mapsto \expval{H,\cdot}$.} with the two copies of $\mathfrak A$ corresponding to the spaces of $H$ and $\tilde H$ fields respectively. We denote elements of the ``left'' subspace $\mathfrak A\oplus 0$ as $H$, and elements of the ``right'' subspace $0\oplus\mathfrak A$ as $\tilde H$. The symmetric bilinear form of $\mathfrak B$ can be read off from the kinetic term of (\ref{eq:cotangent-lagrangian}):
\begin{align}
    \tilde H^iM_{ij} H^j\delta^{p}_{-q}&=\langle{\tilde H^i(p),H^j(q)}\rangle,\label{eq:kinetic-term2}
\end{align}
with $\langle{H_1,H_2}\rangle=\langle{\tilde H_1,\tilde H_2}\rangle=0$. In terms of $\mathfrak A$, this is
\begin{align}
    \langle{H_1,\tilde H_2}\rangle_{\mathfrak B}=\langle{H_1,H_2}\rangle_{\mathfrak A}.\label{eq:bracket0}
\end{align}
The Lie bracket on $\mathfrak B$ can be read off from the following ``color-stripped'' interaction term of (\ref{eq:cotangent-lagrangian}):
\begin{align}
    i(V_{jik}-V_{ijk})H^iH^j \tilde H^k\delta^{p+q}_{-r}&=\langle{[H^i(p), H^j(q)], \tilde H^k(r)} \rangle =\langle{H^i(p), [H^j(q), \tilde H^k(r)]} \rangle \label{eq:interaction-term2}
\end{align}
with $[\tilde H^i,\tilde H^j]=0$. This characterizes the bracket uniquely due to the nondegeneracy of $\expval{,}$. The $\mathfrak B$ and $\mathfrak A$ algebras are then related on the ``left'' subspace via
\begin{align}
   [ H_1,H_2]_{\mathfrak B}=\sqrt 2[H_1,H_2]_{\mathfrak A}\oplus 0.\label{eq:bracket}
\end{align}
Lastly, the gauge fields can be identified with the following elements $\eta_i\in\mathfrak B$:
\begin{align}
    \eta_i=\frac{\xi_i+\tilde \xi_i}{\sqrt 2}.\label{eq:A-xi}
\end{align}
We can read off some of the basic features of the cotangent theory from properties of the algebra. From our definition in Eq.~(\ref{eq:interaction-term2}), it immediately follows that $\expval{,}_{\mathfrak B}$ is an invariant form, which reflects the crossing symmetry guaranteed by the Lagrangian formalism. One can also check by direct calculation that $[,]_{\mathfrak B}$ inherits the Jacobi identity from $\mathfrak A$, so $\mathfrak B$ is a Lie algebra. Lastly, a nice property of this algebra is that it gives us a kinematic analogue of the decomposition of the color factor into trees. The $n$-gluon amplitude can be decomposed as in Eq.~(\ref{eq:prenum-decomp}), with
\begin{align}\begin{split}
    \mc C(\Gamma_n,n)&= 2\Tr[\Gamma_n(t^{a_1}\ldots t^{a_{n-1}})t^{a_n}],\\
    \mc N(\Gamma_n,n)&=\expval{\Gamma_n(\eta_1\ldots\eta_{n-1}),\eta_n}.
\end{split}\end{align}

\subsection{Example: MHV Sector}
\label{sec:mhv-example}
We provide a concrete example of the ideas in this section using the maximal-helicity-violating (MHV) sector of Yang-Mills theory, where the kinematic algebra is already well understood. As we will discuss in more detail in Section \ref{sec:nkmhv}, with a suitable choice of reference momenta, the MHV amplitudes receive contributions only from the ``polarization-power-one'' sector. This is the part of $\mc A_n$ in which every term contains exactly one contraction $(\varepsilon_i\cdot\varepsilon_j)$ between polarization vectors. In this sector, the BCJ numerators are well-understood \cite{Monteiro:2011pc,Bjerrum-Bohr:2012kaa}. A valid MHV pre-numerator is obtained by restricting the following expression to this sector:
\begin{align}
    \mc N_{\rm MHV}(\omega n)=\frac{(-2)^{n-2}}{n-1}\sum_{a\sqcup b=\{\omega_2\ldots \omega_{n-1}\}}(-1)^{|a|}(\varepsilon_n\cdot F_{\omega_1}\cdot F_{a_1}\cdots F_{a_{|a|-1}} \cdot \varepsilon_{a_{|a|}})\prod_{\alpha\in b}(p_{<\alpha}\cdot \varepsilon_{\alpha}),
\end{align}
where $p_{<\omega_i}=\sum_{j<i} p_{\omega_j}$ is the sum of momenta, $F_{\mu\nu}=p_\mu\varepsilon_\nu-\varepsilon_\mu p_\nu$ is the linearized field strength tensor, and the set $a$ is taken to be written in increasing order of $\omega$. In the edge case $a=\varnothing$, the term in the sum is read as $(\varepsilon_{\omega_1}\cdot \varepsilon_n)\prod_{i\in b}(p_{<i}\cdot \varepsilon_{i})$. This pre-numerator agrees with the polarization-power-one part of the pre-numerator (\ref{eq:u-prenum}) that we will derive and study in Section \ref{sec:routed-trees}. We can act on this pre-numerator with the operator
\begin{align}
    P=\sum_{1\leq j<n} \frac{\varepsilon_j\cdot \varepsilon_n}{2} \pdv{(\varepsilon_j\cdot \varepsilon_n)},\label{eq:P-op}
\end{align}
which satisfies (\ref{eq:pou}) up to terms that lie outside the polarization-power-one sector. This yields the symmetric numerator
\begin{align}
    \tilde{\mc N}_{\rm MHV}(1\ldots n)=P(\mc N_{\rm MHV}(1\ldots n))=\frac12(-2)^{n-2}(\varepsilon_1\cdot \varepsilon_n)\prod_{i=2}^{n-1}(p_{<i}\cdot \varepsilon_i).\label{eq:mhv-num}
\end{align}
This agrees with the polarization-power-one part of the ``bi-scalar'' numerator defined in \cite{Ben-Shahar:2022ixa}. Now let $\mathfrak A_{\rm MHV}$ denote the space of finite linear combinations of plane-wave vector fields on $\R^d$. Then we can generate the above numerators recursively through repeated application of
\begin{align}
    v\star w=2i(w\cdot \partial) v.
\end{align}
On plane waves $\xi_i=\varepsilon_i e^{ip_i\cdot x}$ this gives $\xi_1\star\xi_2=-2(p_1\cdot\varepsilon_2)\,\varepsilon_1e^{i(p_1+p_2)\cdot x}$. This satisfies the pre-Lie identity (\ref{eq:prelie}), since one can compute
\begin{align}
    (u \star v) \star w-u \star(v \star w)=-4 w^\mu v^\nu \partial_\mu \partial_\nu u,
\end{align}
and observe that the right side is symmetric in $v$ and $w$. We also define a bilinear form induced by the metric,
\begin{align}
    \expval{v(p),w(q)}=v_\mu w^\mu \delta^p_{-q}.
\end{align}
Then we can express our symmetric numerator as
\begin{align}
    \expval{((\xi_1\star \xi_2)\star \ldots \star\xi_{n-1}), \xi_n}=2\tilde{\mc N}_{\rm MHV}(1\ldots n),
\end{align}
where $\xi_i=\varepsilon_i e^{ip_i\cdot x}$. Now we observe that the bracket
\begin{align}
    [v,w]=v\star w-w\star v=2i(w\cdot \partial) v-2i(v\cdot \partial) w
\end{align}
is just the Lie derivative of $v$ with respect to $w$ up to an overall factor of $2i$. Therefore $(\mathfrak A_{\rm MHV},[,])$ is closely related to the algebra of infinitesimal diffeomorphisms on $\R^d$. We will make this connection precise in Section \ref{sec:kinematic-lie-groups}.

We can now immediately write down our manifestly BCJ Lagrangian directly from Eqs.~(\ref{eq:kinetic-term}) and (\ref{eq:interaction-term}). The result is a theory with two adjoint vector fields, $H_\mu^a$ and $\tilde H_\mu^a$, with Lagrangian
\begin{align}
    \mc L_{\rm MHV}= H^a_\mu\square \tilde H^{a\mu}-2\sqrt 2 gf^{abc} (\partial^\mu H_\nu^a)H_\mu^b\tilde H^{c\nu}.\label{eq:mhv-lagrangian}
\end{align}
The gauge field is identified with $A_\mu^a=\frac{1}{\sqrt 2}(H_\mu^a+\tilde H_\mu^a)$. This Lagrangian coincides with one found via a similar ``Drinfel'd double'' construction in \cite{Fu:2016plh}. It is guaranteed to generate manifestly BCJ numerators in the polarization-power-one sector; this means it is correct up to 5 points for a suitable choice of reference momenta. We can rewrite this in the basis $A =(H+\tilde H)/\sqrt 2$, $B=(H-\tilde H)/\sqrt 2$ to obtain
\begin{align}
    \mc L_{\rm MHV}&=\frac12 A_\mu^a\square A^{a\mu}-\frac12 B_\mu^a\square B^{a\mu}-g f^{abc}(\partial^\mu{(A+B)_\nu^a})(A+B)_\mu^b (A-B)^{c\nu}.
\end{align}
We can see that this reproduces the standard Yang-Mills Lagrangian up to cubic order in $A$, coupled to an additional field $B$ that will not contribute to the three-point amplitude. The role of $B$ is instead to perform a reshuffling of terms at higher points that brings the amplitude into a manifestly BCJ form. The quartic $A^4$ term does not appear in this action, as it only contributes to sectors with polarization power 2 or higher. We also note that the kinetic term of $B$ is negative, meaning that this theory is non-unitary. This is true of any cotangent construction. However, the non-unitarity is not unexpected, since the theory is only required to reproduce the polarization-power-one part of the Yang-Mills $S$-matrix, rather than a full unitary $S$-matrix.

As we move on to the fully general case, we will still apply the same basic steps enumerated above.

\section{Shuffle Lagrangian}
\label{sec:lagrangian-construction}

In this section, we construct our first Lagrangian, which is capable of generating BCJ numerators for arbitrary multiplicities. This Lagrangian is derived using the increasing-tree numerators of \cite{Du:2017kpo}. We will show that these numerators can be built recursively using a pre-Lie algebra structure on a space of trees, and will then map this down to a pre-Lie algebra product of fields. In terms of notation, the Lagrangian we construct in this section is considerably simpler than the one we will later construct in Section \ref{sec:nkmhv}. The drawbacks of this Lagrangian compared to that of Section \ref{sec:nkmhv} are that it does not admit a clean geometric interpretation, and that it requires a larger overall number of field components.

\subsection{Numerators from Routed Trees}
\label{sec:routed-trees}
Our Lagrangian in Section~\ref{sec:shuffle-lagrangian} will produce BCJ numerators closely based on the ``increasing-tree'' construction of \cite{Du:2017kpo}. In this section, we will provide an alternative definition of these numerators that is more suited to our Lagrangian construction. We then determine a corresponding pre-numerator that generates these numerators.

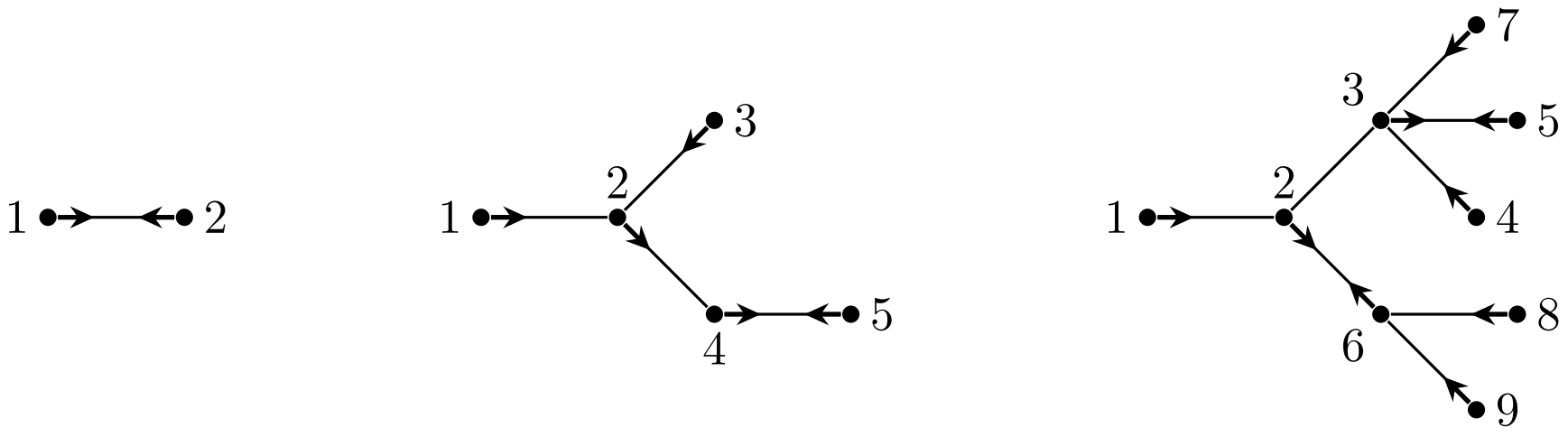
\begin{figure}[H]
    \centering
    \tikzset{sttree/.append style={x=1cm, y=1cm}, stlab/.append style={font=\small}}
    \begin{tikzpicture}[sttree]
        \stV[left]{v1}{0,0}{1}
        \stV[right]{v2}{1,0}{2}
        \stE{v1}{v2}
        \stA{v1}{v2}\stA{v2}{v1}
    \end{tikzpicture}
    \hspace{1.2cm}
    \begin{tikzpicture}[sttree]
        \stV[left]{v1}{0,0}{1}
        \stV[above]{v2}{1,0}{2}
        \stV[right]{v3}{1.71,0.71}{3}
        \stV[below]{v4}{1.71,-0.71}{4}
        \stV[right]{v5}{2.71,-0.71}{5}
        \stE{v1}{v2}\stE{v2}{v3}\stE{v2}{v4}\stE{v4}{v5}
        \stA{v1}{v2}\stA{v2}{v4}\stA{v3}{v2}\stA{v4}{v5}\stA{v5}{v4}
    \end{tikzpicture}
    \hspace{1.2cm}
    \begin{tikzpicture}[sttree]
        \stV[left]{v1}{0,0}{1}
        \stV[above]{v2}{1,0}{2}
        \stV[above left]{v3}{1.71,0.71}{3}
        \stV[right]{v4}{2.41,0}{4}
        \stV[right]{v5}{2.71,0.71}{5}
        \stV[below left]{v6}{1.71,-0.71}{6}
        \stV[right]{v7}{2.41,1.41}{7}
        \stV[right]{v8}{2.71,-0.71}{8}
        \stV[right]{v9}{2.41,-1.41}{9}
        \stE{v1}{v2}\stE{v2}{v3}\stE{v2}{v6}\stE{v3}{v4}\stE{v3}{v5}\stE{v3}{v7}\stE{v6}{v8}\stE{v6}{v9}
        \stA{v1}{v2}\stA{v2}{v6}\stA{v3}{v5}\stA{v4}{v3}\stA{v5}{v3}\stA{v6}{v2}\stA{v7}{v3}\stA{v8}{v6}\stA{v9}{v6}
    \end{tikzpicture}
    \caption{Examples of routed, increasing trees. Each vertex is assigned exactly one ``chosen'' edge, indicated by a small arrow. Each tree is increasing with respect to the standard numerical ordering of its labels. The leftmost tree is compatible with the reference ordering 2. The middle tree is compatible only with reference orderings that begin with $5$, e.g.\ $5324$. The final tree is compatible with many different reference orderings, one example being $96285734$. In our drawings, we will always orient trees so that the root is on the left.}
    \label{fig:edges}
\end{figure}

Our numerators will be written as a sum over trees. The trees we consider have the following structure:
\begin{itemize}
    \item Each tree consists of a set of vertices that are connected by edges, and has one vertex identified as its root. Given a vertex $v$, another vertex $u\neq v$ whose shortest path to the root passes through $v$ is called a \textit{descendant} of $v$.
    \item Each tree has a \textit{routing}, which is an assignment to each vertex $v$ of an edge connecting to $v$, denoted by an arrow at $v$ that points along the chosen edge.
    \item Given a total ordering $\omega$ on the vertices of a tree $T$, we say that $T$ is \textit{increasing with respect to $\omega$} if every vertex in $T$ is smaller than all of its descendants with respect to $\omega$.
    \item We call a total ordering $R$ on the set of non-root vertices of a tree $T$ a \textit{reference ordering}. We say that $T$ and $R$ are \textit{compatible} if the arrow at each vertex points either toward the root of $T$, or toward the subtree containing the vertex's descendant that is earliest (i.e.\ leftmost) with respect to the reference ordering $R$. We further require that a non-root vertex $v$ may point away from the root only if its leftmost descendant precedes $v$ in $R$, while the root vertex must always point toward the subtree containing its leftmost descendant.
\end{itemize}
Some examples of routed, increasing trees are depicted in Fig. \ref{fig:edges}.
We emphasize here that the trees discussed in this section do not directly correspond to Feynman diagrams; each tree is just a pictorial representation of a particular contraction of $p_i$ and $\varepsilon_i$ that contributes to the numerator. We now review the increasing-tree construction of BCJ numerators using reference orderings, which was originally written out in \cite{Du:2017kpo}. We will recast this in the language of routed trees described above.

To construct the numerators, we first fix a reference ordering $R=(n,R_2,\ldots,R_{n-1})$, which may be any ordering of the set $\{2,\ldots,n\}$ that begins with $n$. The BCJ half-ladder numerator $N_R$ associated to $R$ is defined as
\begin{align}
    N_R(1\omega n)=\frac12\sum_{T\in {\mc S}_R(1\omega n)} K(T),\label{eq:num}
\end{align}
where ${\mc S}_R(1\omega n)$ is the set of all $n$-vertex routed trees that are compatible with $R$ and where each vertex is labeled by a number $1\ldots n$ such that the tree is increasing with respect to the ordering $1\omega n$. Here $K(T)$ is defined by contracting $\varepsilon_i$ and $p_i$ in accordance with the tree structure; specifically, we say
\begin{align}
    K(T)=(-1)^{a(T)+1}\prod_{E\in T}\begin{cases}
        2p_i\cdot p_j&E=\begin{tikzpicture}[sttree, x=1cm, y=1cm, stlab/.append style={font=\small}, baseline={(0,-0.08)}]\stV{ei}{0,0}{i}\stV{ej}{1,0}{j}\stE{ei}{ej}\end{tikzpicture}\\
        2\varepsilon_i\cdot p_j&E=\begin{tikzpicture}[sttree, x=1cm, y=1cm, stlab/.append style={font=\small}, baseline={(0,-0.08)}]\stV{ei}{0,0}{i}\stV{ej}{1,0}{j}\stE{ei}{ej}\stA{ei}{ej}\end{tikzpicture}\\
        2\varepsilon_i\cdot\varepsilon_j&E=\begin{tikzpicture}[sttree, x=1cm, y=1cm, stlab/.append style={font=\small}, baseline={(0,-0.08)}]\stV{ei}{0,0}{i}\stV{ej}{1,0}{j}\stE{ei}{ej}\stA{ei}{ej}\stA{ej}{ei}\end{tikzpicture}
    \end{cases},\label{eq:numerator-def}
\end{align}
where $a(T)$ is the number of vertices pointing toward the root of $T$, excluding the root vertex itself. The product runs over all edges $E$ in the tree $T$.\footnote{Eq.~(\ref{eq:num}) is equivalent, up to an overall rescaling of the coupling, to the numerators of \cite{Du:2017kpo}, which assigns to each tree a product of linearized field strengths contracted along paths determined by the reference ordering. Expanding each $F_v=p_v\varepsilon_v-\varepsilon_v p_v$ in their formula amounts to choosing the edge along which $\varepsilon_v$ is contracted, i.e.\ the arrow at $v$, and the choices allowed by their path decompositions are exactly the routings compatible with $R$.}

We would now like to construct a pre-numerator that generates the numerator $N_R(\omega)$. One immediate way this could be done is by defining the pre-numerator as $\mc N(\omega)=\frac1{n-1}N(\omega)$, which automatically satisfies Eq.~(\ref{eq:num-from-prenum}) due to the Dynkin-Specht-Wever lemma \cite{Dynkin:1947,Specht:1948,Wever:1949,Reutenauer1993}; this approach is used e.g.\ in \cite{Brandhuber:2021bsf}. However, this pre-numerator would not be $S_{n-1}$-covariant, as the formula (\ref{eq:num}) treats legs $1$ and $n$ differently from the others. This will create problems down the line for a Lagrangian formulation, so we instead will construct a pre-numerator via a different procedure, which becomes $S_{n-1}$-covariant once it is averaged over reference orderings in Eq.~(\ref{eq:u-prenum}).

Our pre-numerator is defined as
\begin{align}
    \mc N_R(\omega n)=\frac12\sum_{T\in {\mc S}_R(n\omega) } K(T)|_{p_n\to 0},\label{eq:prenum}
\end{align}
where $R$ is any ordering of the set $\{1,\ldots, n-1\}$. This is very similar to the original numerator formula: the only differences are that the root is now particle $n$ rather than particle $1$, the reference ordering is not required to start at $n$, and vertex $n$ connects exclusively to vertex $\omega_1$ and no others due to the $p_n\to 0$ substitution.

We will first prove that
\begin{align}
    \mc N_R([[\ldots[[1,2],3],\ldots],n-1] n)=N_{R'}(1\ldots n)
\end{align}
where $R=(1,R_2,\ldots,R_{n-1})$ and $R'=(n,R_2,\ldots, R_{n-1})$. To accomplish this, we can expand out the nested commutator on the left side as
\begin{align}
    \mc N_R([[\ldots[[1,2],3],\ldots],n-1] n)=\sum_{S\sqcup S'=\{2\ldots n-1\}}(-1)^{|S|}\mc N_R(\cev S 1  S' n)
\end{align}
where $\cev S$ denotes the set $S$ written in reverse numerical order, and $S'$ is written in increasing numerical order. We now write the above expression in terms of $K(T)$:
\begin{align}
    =\frac12\sum_{S\sqcup S'=\{2\ldots n-1\}}(-1)^{|S|}\sum_{T\in \mc S_R(n\cev S 1  S')}K(T)|_{p_n\to 0}\label{eq:sumformula1}
\end{align}
For $T$  rooted at vertex $n$, let $T'$ denote the same tree but with vertex $1$ identified as the root. From the definition of $K(T)$, one can see that for a tree $T$ compatible with $R$, that
\begin{align}
    K(T)=(-1)^{k(T)}K(T'),\label{eq:signflip}
\end{align}
where $k(T)$ is the number of vertices on the path between $1$ and $n$ in $T$. Plugging (\ref{eq:signflip}) into (\ref{eq:sumformula1}) and exchanging the order of the sums gives
\begin{align}
\mc N_R([[\ldots[[1,2],3],\ldots],n-1] n)&=\frac12\sum_{T}(-1)^{k(T)}K(T')|_{p_n\to 0}\Bigg[\sum_{\substack{S\sqcup S'=\lbrace 2,\ldots,n-1\rbrace\\ T\in\mathcal S_R(n\cev S 1 S')}}(-1)^{|S|}\Bigg].\label{eq:exchangesum}
\end{align}
The bracketed sum here evaluates to $(-1)^{k(T)}$ if $T'\in \mc S_{R'}(1\ldots n)$, and 0 otherwise. To see this, we first note that only trees $T$ for which $n$ has a single neighbor contribute, since every other edge at $n$ gives $K(T)$ a factor of $p_n\to 0$. For such trees, $T$ is compatible with $R$ if and only if $T'$ is compatible with $R'$. Since compatibility does not depend on $S$, it remains to count the $S$ for which $T$ is increasing with respect to $n\cev S 1 S'$. We break into the two cases of the result:

For the first case, if $T$ is increasing with respect to $n\cev S 1 S'$ and $T'$ is increasing with respect to $1\ldots n$, then this forces $S$ to be exactly the set of vertices lying on the path between $1$ and $n$ (excluding $1$ and $n$ themselves). Therefore for any such $T$ the inner sum only has one term, and it is $(-1)^{|S|}=(-1)^{k(T)}$.

For the second case, if $T$ is increasing with respect to $n\cev S 1 S'$ but $T'$ is not increasing with respect to $1\ldots n$, then $T'$ must possess some smallest vertex $v$ that is not on the $1-n$ path, but whose parent $u$ satisfies $u>v$. The parent $u$ must lie in $S$, and all of $v$'s children must lie in $S'$. Therefore for any pair $S,S'$ appearing in the sum, moving $v$ between $S$ and $S'$ with all other vertices unchanged gives another pair that appears in the sum, but with the opposite sign. Such pairs cancel against each other, so the sum evaluates to zero.

This confirms that the inner sum evaluates to $(-1)^{k(T)}$ if $T'\in \mc S_{R'}(1\ldots n)$, and 0 otherwise. Therefore the $(-1)^{k(T)}$ factors cancel out of (\ref{eq:exchangesum}), and the entire sum collapses to
\begin{align}
    =\frac12\sum_{T'\in \mc S_{R'}(1\ldots n)}K(T')=N_{R'}(1\ldots n)
\end{align}
which was what we wanted. From here, for any relabeling $\omega\in S_{n-1}$ this automatically extends to the statement
\begin{align}
    \mc N_R([[\ldots[\omega_1,\omega_2],\ldots],\omega_{n-1}]\,n)=N_{R'}(\omega\, n)
\end{align}
for any $R$ with $R_1=\omega_1$. We can then force equivalence for the remaining case $R_1\neq \omega_1$ by imposing the Jacobi identity, so we are done.

An example of the pre-numerator construction is depicted in Fig. \ref{fig:prenum-trees}.

\begin{figure}[H]
    \centering
\renewcommand{\arraystretch}{2.4}
\begin{tabular}{@{}c@{\hspace{4pt}}c@{\hspace{6pt}}l@{\hspace{10pt}}c@{\hspace{4pt}}c@{\hspace{6pt}}l@{}}
(a) & \rtChain{v4}{v1} & $8(\varepsilon_4\cdot\varepsilon_1)(p_1\cdot \varepsilon_2 )(p_2\cdot \varepsilon_3)$
& (e) & \rtBranch{v4} & $8(\varepsilon_4\cdot\varepsilon_1)( p_1\cdot \varepsilon_2)(p_1\cdot \varepsilon_3)$ \\
(b) & \rtChain{v4}{v3} & $-8(\varepsilon_4\cdot\varepsilon_1)(p_1\cdot p_2)(\varepsilon_2\cdot\varepsilon_3)$
& (f) & \rtBranch{v2} & $-8(\varepsilon_4\cdot p_1)(\varepsilon_1\cdot\varepsilon_2)(\varepsilon_3\cdot p_1)$ \\
(c) & \rtChain{v2}{v1} & $-8(\varepsilon_4\cdot p_1)(\varepsilon_1\cdot\varepsilon_2)(p_2\cdot \varepsilon_3)$
& (g) & \rtBranch{v3} & $-8(\varepsilon_4\cdot p_1)(\varepsilon_1\cdot\varepsilon_3)(p_1\cdot \varepsilon_2)$ \\
(d) & \rtChain{v2}{v3} & $8(\varepsilon_4\cdot p_1)(\varepsilon_1\cdot p_2)(\varepsilon_2\cdot\varepsilon_3)$
& & & \\
\end{tabular}

\vspace{10pt}
\renewcommand{\arraystretch}{1}
\begin{tabular}{c|c!{\color{lightgray}\vrule}c!{\color{lightgray}\vrule}c!{\color{lightgray}\vrule}c!{\color{lightgray}\vrule}c!{\color{lightgray}\vrule}c}
 & \multicolumn{6}{c}{Reference ordering $R$} \\
Tree & $123$ & $132$ & $213$ & $231$ & $312$ & $321$ \\ \hline
(a) & $\times$ & $\times$ & $\times$ & $\times$ & $\times$ & $\times$ \\ \arrayrulecolor{lightgray}\cline{1-7}\arrayrulecolor{black}
(b) &          & $\times$ &          &          & $\times$ & $\times$ \\ \arrayrulecolor{lightgray}\cline{1-7}\arrayrulecolor{black}
(c) &          &          & $\times$ & $\times$ & $\times$ & $\times$ \\ \arrayrulecolor{lightgray}\cline{1-7}\arrayrulecolor{black}
(d) &          &          &          &          & $\times$ & $\times$ \\ \arrayrulecolor{lightgray}\cline{1-7}\arrayrulecolor{black}
(e) & $\times$ & $\times$ & $\times$ & $\times$ & $\times$ & $\times$ \\ \arrayrulecolor{lightgray}\cline{1-7}\arrayrulecolor{black}
(f) &          &          & $\times$ & $\times$ &          &          \\ \arrayrulecolor{lightgray}\cline{1-7}\arrayrulecolor{black}
(g) &          &          &          &          & $\times$ & $\times$ \\
\end{tabular}

\caption{Top: all seven routed trees that can contribute to the pre-numerators $\mc N_R(1234)$, i.e.\ all routed trees that are increasing with respect to $4123$ and in which vertex $4$ connects only to vertex $1$, together with the value of $K(T)$ for each. Bottom: compatibility of each tree with each reference ordering $R\in S_3$. For example, $\mc N_{231}(1234)=\frac12\sum_{T}K(T)$ where $T$ runs only over (a), (c), (e), and (f).}
\label{fig:prenum-trees}
\end{figure}

Now we can obtain an $S_{n-1}$-crossing symmetric version of the pre-numerator by simply averaging over all reference orderings:
\begin{align}
    \mc N_{u}(\omega n)=\frac{1}{2(n-1)!}\sum_{R\in S_{n-1}}\sum_{T\in {\mc S}_{R}(n\omega) } K(T)|_{p_n\to 0}.\label{eq:u-prenum}
\end{align}
Lastly, the symmetric numerator that we intend for the Lagrangian to generate is just a rescaling of this pre-numerator:
\begin{align}
    \tilde {\mc N}_u(1\ldots n)=\frac{1}n \mc N_u(1\ldots n).\label{eq:shuffle-symmetric}
\end{align}
The operation $P=\frac1n$ straightforwardly satisfies (\ref{eq:pou}), so this defines a valid symmetric numerator. This object will form the basis for the construction in the next sections.

\subsection{Pre-Lie Algebra on Trees}

\label{sec:tree-algebra}

In this section, we construct a Lie algebra on trees that can be used to construct BCJ numerators. To do this, we will first extend our definition of a tree to allow for ``half-edges'', which are edges that connect only to a single vertex. In a routed tree, the arrow at each vertex may point along an edge or a half-edge. 

We extend our previous definitions to include trees with half-edges as follows. Let $|T|$ denote the total number of vertices plus half-edges of a tree $T$. Let $\mc S$ denote the set of routed trees $T$ with $|T|\leq n$ that have at least one half-edge, each with an assignment of an integer to each vertex. Each tree $T$ has one open half-edge identified as the root, rather than a vertex. Given a vertex $v$, a \textit{descendant} of $v$ now refers to either another vertex $u\neq v$ or a half-edge whose shortest path to the root passes through $v$. Lastly, a reference ordering $R$ is now defined as an ordering on all vertices and non-root half-edges on $T$. $R$ is said to be compatible with $T$ if the arrow at each vertex points either toward the root half-edge of $T$, or toward the subtree containing the vertex's leftmost descendant with respect to $R$. We further require that $v$ may point away from the root only if its leftmost descendant precedes $v$ in $R$. Some example elements of $\mc S$ are drawn below:
\begin{figure}[H]
    \centering
    \tikzset{sttree/.append style={x=1cm, y=1cm}, stlab/.append style={font=\small}}
    \begin{tikzpicture}[sttree]
        \stV[below]{v1}{0,0}{1}
        \stRoot
        \stHL{ha}{v1}{0.6,0}{\alpha}
        \stA{v1}{ha}
    \end{tikzpicture}
    \hspace{1.2cm}
    \begin{tikzpicture}[sttree]
        \stV[below]{v1}{0,0}{1}
        \stRoot
        \stHL[above]{ha}{v1}{0.42,0.42}{\alpha}
        \stV[below]{v2}{1,0}{2}
        \stV[right]{v3}{1.71,0.71}{3}
        \stHL[below right]{hb}{v2}{1.42,-0.42}{\beta}
        \stE{v1}{v2}\stE{v2}{v3}
        \stA{v1}{h0}\stA{v2}{hb}\stA{v3}{v2}
    \end{tikzpicture}
    \hspace{1.2cm}
    \begin{tikzpicture}[sttree]
        \stV[below]{v1}{0,0}{1}
        \stRoot
        \stHL[above]{ha}{v1}{0.42,0.42}{\alpha}
        \stV[below]{v2}{1,0}{2}
        \stV[above]{v3}{1.71,0.71}{3}
        \stV[below]{v4}{1.71,-0.71}{4}
        \stV[above]{v5}{2.71,0.71}{5}
        \stHL[above]{hb}{v3}{2.13,1.13}{\beta}
        \stHL{hg}{v4}{2.31,-0.71}{\gamma}
        \stHL{hd}{v5}{3.31,0.71}{\delta}
        \stE{v1}{v2}\stE{v2}{v3}\stE{v2}{v4}\stE{v3}{v5}
        \stA{v1}{v2}\stA{v2}{v1}\stA{v3}{v5}\stA{v4}{hg}\stA{v5}{v3}
    \end{tikzpicture}
    \caption{Example elements of $\mc S$ with $|T|=3$, $6$, and $10$. In each tree the root half-edge is drawn to the left of vertex $1$, and the remaining open half-edges are labeled so that reference orderings, which now order both vertices and non-root half-edges, can be stated. Each tree is increasing with respect to the numerical ordering of its labels. The leftmost tree is compatible only with the reference ordering $\alpha1$. The middle tree is compatible with any reference ordering in which $\beta$ precedes both $2$ and $3$, e.g.\ $\beta13\alpha2$. The rightmost tree is compatible with many reference orderings, one example being $\gamma\delta53421\beta\alpha$.}
    \label{fig:halfedge-trees}
\end{figure}
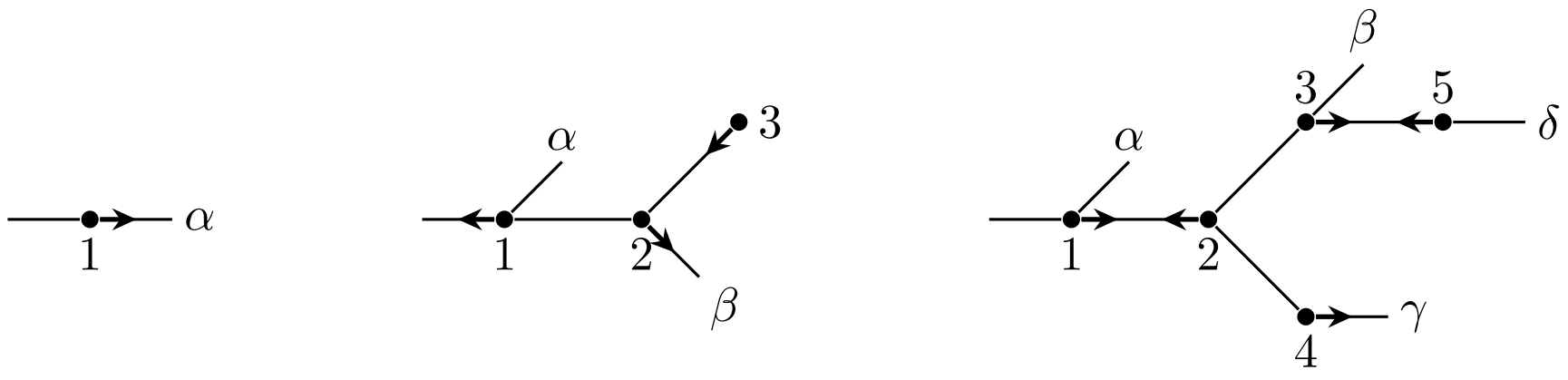

Now we define a Lie bracket on trees. Our construction is morally somewhat similar to the Lie bracket on rooted trees defined by Chapoton and Livernet \cite{Chapoton:2000nd}. Let $\mc V_s$ be the free complex vector space spanned by $\mc S$. Given trees $T,T'$, for any non-root half-edge $h\in T$, let $T\circ_h T'$ denote the tree obtained by grafting the root of $T'$ onto the half-edge $h$ of $T$. In terms of this operation, we can now define a pre-Lie product. If $|T|+|T'|\leq n+2$, we define
\begin{align}
    T\star T'=\sum_{h\in T}T\circ_h T',
\end{align}
where $h$ runs over all non-root half-edges of $T$, and otherwise $T\star T'=0$. For example,
\begin{figure}[H]
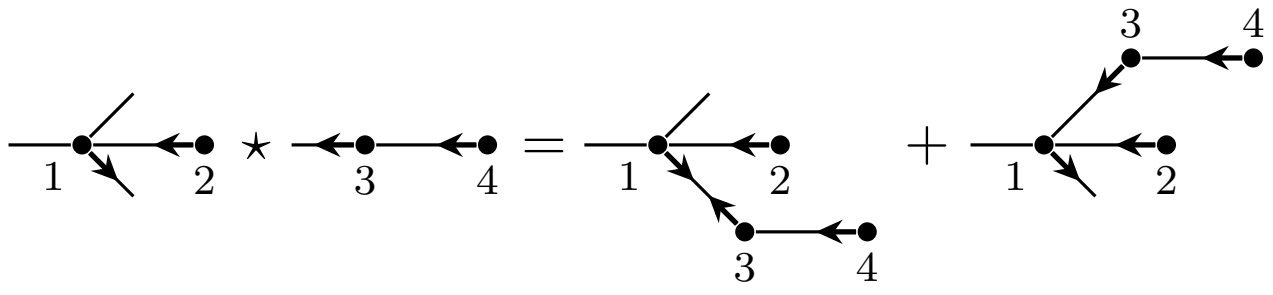

\centering
\begin{align*}
\stT{\stV[below left]{v1}{0,0}{1}\stV{v2}{1,0}{2}\stE{v1}{v2}\stRoot\stH{ha}{v1}{0.42,-0.42}\stH{hb}{v1}{0.42,0.42}\stA{v1}{ha}\stA{v2}{v1}}
\star
\stT{\stV{v1}{0,0}{3}\stV{v2}{1,0}{4}\stE{v1}{v2}\stRoot\stA{v1}{h0}\stA{v2}{v1}}
&=
\stT{\stV[below left]{v1}{0,0}{1}\stV{v2}{1,0}{2}\stE{v1}{v2}\stRoot\stH{hb}{v1}{0.42,0.42}\stA{v2}{v1}
\stV{v4}{0.71,-0.71}{3}\stV{v5}{1.71,-0.71}{4}\stE{v1}{v4}\stE{v4}{v5}\stA{v1}{v4}\stA{v4}{v1}\stA{v5}{v4}}
+\stT{\stV[below left]{v1}{0,0}{1}\stV{v2}{1,0}{2}\stE{v1}{v2}\stRoot\stH{ha}{v1}{0.42,-0.42}\stA{v1}{ha}\stA{v2}{v1}
\stV[above]{v4}{0.71,0.71}{3}\stV[above]{v5}{1.71,0.71}{4}\stE{v1}{v4}\stE{v4}{v5}\stA{v4}{v1}\stA{v5}{v4}}
\end{align*}
\caption{An example of the product $T\star T'$, assuming $n\geq 6$.}
\label{fig:tree-product}
\end{figure}
This product defines a pre-Lie algebra on $\mc V_s$. We also identify a set of elements $A_i\in\mc V_s$ as

\begin{figure}[H]
\centering
\[
A_i = \sum_{m=0}^{n-2}\frac{1}{m!}
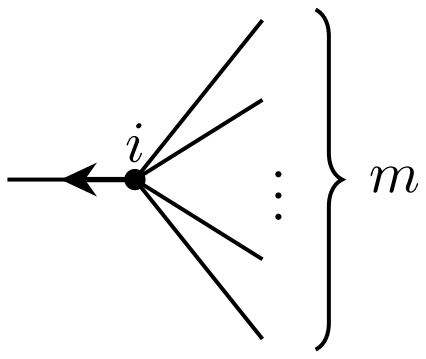
\begin{tikzpicture}[baseline=-0.5ex, x=1pt, y=1pt, line width=0.75pt]
  \draw (0,0) -- (-24,0);
  \draw[-{Stealth[length=6.8pt,width=6.3pt]}, line width=1.0pt, arrowcolor] (0,0) -- (-14,0);
  \foreach \y in {30,15,-15,-30} \draw (0,0) -- (24,\y);
  \node at (27,0) {$\vdots$};
  \fill (0,0) circle (2pt);
  \node[above=2pt, inner sep=1pt] at (0,0) {$i$};
  \draw[decorate, decoration={brace, amplitude=5pt}]
    (34,32) -- (34,-32) node[midway, right=6pt] {$m$};
\end{tikzpicture}
+ \sum_{m=1}^{n-2}\frac{1}{(m-1)!}
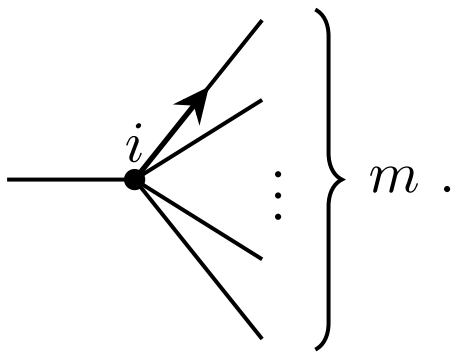
\begin{tikzpicture}[baseline=-0.5ex, x=1pt, y=1pt, line width=0.75pt]
  \draw (0,0) -- (-24,0);
  \foreach \y in {30,15,-15,-30} \draw (0,0) -- (24,\y);
  \draw[-{Stealth[length=6.8pt,width=6.3pt]}, line width=1.0pt, arrowcolor] (0,0) -- (14,17.5);
  \node at (27,0) {$\vdots$};
  \fill (0,0) circle (2pt);
  \node[above=2pt, inner sep=1pt] at (0,0) {$i$};
  \draw[decorate, decoration={brace, amplitude=5pt}]
    (34,32) -- (34,-32) node[midway, right=6pt] {$m$};
\end{tikzpicture}.
\]
\end{figure}
\noindent This is a sum over all single-vertex trees in $\mc S$ with label $i$, in which we have preemptively multiplied each term by a symmetry factor to prevent overcounting in Eq.~(\ref{eq:left-nested-A-sum}). Taking left-nested $\star$ products of the elements $A_i$ yields the sum
\begin{align}
    A_1\star\ldots \star A_m=\sum_{T}\frac{T}{|\text{Aut }T|}\qq{where} |\text{Aut }T|=\prod_{v\in T}(\text{\# of unarrowed non-root half-edges at }v)!\label{eq:left-nested-A-sum}
\end{align}
where $T$ runs over all trees with vertices labeled by $1,\ldots,m$ that are increasing with respect to this ordering. Note that for $T$ with no half-edges other than the root, which are the only trees that contribute to the numerator, we have $|\text{Aut }T|=1$. This operation can therefore be used to recursively construct BCJ numerators. For example, at four points we expand out each term in this expression as a sum of trees:
\begin{align*}
A_1\star A_2\star A_3=\Bigg[
\stT{\stV{v1}{0,0}{1}\stRoot\stH{h1}{v1}{0.6,0}\stA{v1}{h1}}
+\stT{\stV{v1}{0,0}{1}\stRoot\stH{h1}{v1}{0.6,0}\stA{v1}{h0}}
+\stT{\stV{v1}{0,0}{1}\stRoot\stH{h1}{v1}{0.49,0.34}\stH{h2}{v1}{0.49,-0.34}\stA{v1}{h1}}
+\frac12\times \stT{\stV{v1}{0,0}{1}\stRoot\stH{h1}{v1}{0.49,0.34}\stH{h2}{v1}{0.49,-0.34}\stA{v1}{h0}}
\Bigg]
\star\Bigg[
\stT{\stV{v1}{0,0}{2}\stRoot\stA{v1}{h0}}
+\stT{\stV{v1}{0,0}{2}\stRoot\stH{h1}{v1}{0.6,0}\stA{v1}{h1}}
+\stT{\stV{v1}{0,0}{2}\stRoot\stH{h1}{v1}{0.6,0}\stA{v1}{h0}}
\Bigg]\star
 \stT{\stV{v1}{0,0}{3}\stRoot\stA{v1}{h0}}+\ldots
\end{align*}
In writing this formula, for simplicity we have relegated some terms that had either too many or too few half-edges to give a nonzero contribution to the final numerator into the $(\ldots)$. We first evaluate the leftmost $\star$ product, which is obtained by grafting the root of every 2 tree onto every open half-edge of the 1 tree:
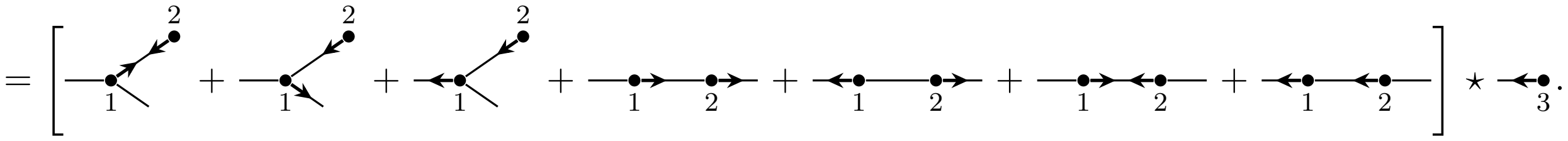
\begin{align*}
=\Bigg[
\stT{\stV{v1}{0,0}{1}\stV[above]{v2}{0.82,0.57}{2}\stE{v1}{v2}\stRoot\stH{h1}{v1}{0.49,-0.34}\stA{v1}{v2}\stA{v2}{v1}}
+\stT{\stV{v1}{0,0}{1}\stV[above]{v2}{0.82,0.57}{2}\stE{v1}{v2}\stRoot\stH{h1}{v1}{0.49,-0.34}\stA{v1}{h1}\stA{v2}{v1}}
+\stT{\stV{v1}{0,0}{1}\stV[above]{v2}{0.82,0.57}{2}\stE{v1}{v2}\stRoot\stH{h1}{v1}{0.49,-0.34}\stA{v1}{h0}\stA{v2}{v1}}
+\stT{\stV{v1}{0,0}{1}\stV{v2}{1,0}{2}\stE{v1}{v2}\stRoot\stH{h1}{v2}{1.6,0}\stA{v1}{v2}\stA{v2}{h1}}
+\stT{\stV{v1}{0,0}{1}\stV{v2}{1,0}{2}\stE{v1}{v2}\stRoot\stH{h1}{v2}{1.6,0}\stA{v1}{h0}\stA{v2}{h1}}
+\stT{\stV{v1}{0,0}{1}\stV{v2}{1,0}{2}\stE{v1}{v2}\stRoot\stH{h1}{v2}{1.6,0}\stA{v1}{v2}\stA{v2}{v1}}
+\stT{\stV{v1}{0,0}{1}\stV{v2}{1,0}{2}\stE{v1}{v2}\stRoot\stH{h1}{v2}{1.6,0}\stA{v1}{h0}\stA{v2}{v1}}
\Bigg]\star
 \stT{\stV{v1}{0,0}{3}\stRoot\stA{v1}{h0}}.
\end{align*}
We now do the same, grafting the 3 tree onto every open half-edge of the other trees:
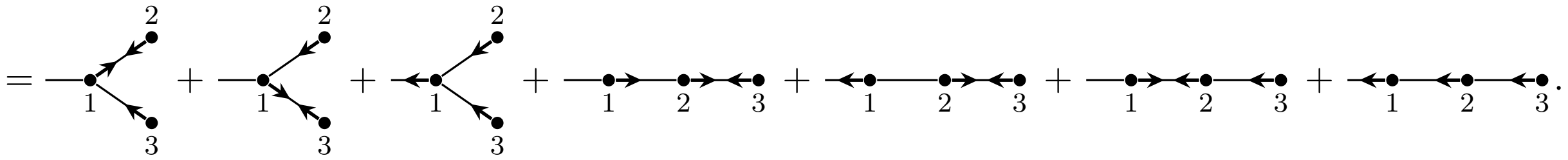
\begin{align*}
\tikzset{sttree/.append style={x=0.77cm, y=0.77cm}}%
=\stT{\stBranch\stRoot\stA{v1}{v2}\stA{v2}{v1}\stA{v3}{v1}}
+\stT{\stBranch\stRoot\stA{v1}{v3}\stA{v3}{v1}\stA{v2}{v1}}
+\stT{\stBranch\stRoot\stA{v1}{h0}\stA{v2}{v1}\stA{v3}{v1}}
+\stT{\stChain\stRoot\stA{v1}{v2}\stA{v2}{v3}\stA{v3}{v2}}
+\stT{\stChain\stRoot\stA{v1}{h0}\stA{v2}{v3}\stA{v3}{v2}}
+\stT{\stChain\stRoot\stA{v1}{v2}\stA{v2}{v1}\stA{v3}{v2}}
+\stT{\stChain\stRoot\stA{v1}{h0}\stA{v2}{v1}\stA{v3}{v2}}.
\end{align*}
We see that this generates a sum over increasing trees with three vertices and a half-edge root, with coefficient 1 on each term. The numerator can then be computed from this sum by attaching the final vertex to the root of each of these trees, multiplying each term in this sum by the number of reference orderings it is compatible with (i.e.\ the number of $\times$'s in each row in Fig. \ref{fig:prenum-trees}), and dividing by $2\times 4!$:
\begin{align*}
\tilde{\mc N}_u(1234)
=\frac1{2\times 4!}\Bigg[2\times{}&\stT{\stBranch\stFour\stA{v1}{v2}\stA{v2}{v1}\stA{v3}{v1}}
+2\times \stT{\stBranch\stFour\stA{v1}{v3}\stA{v3}{v1}\stA{v2}{v1}}
+6\times \stT{\stBranch\stFour\stA{v1}{v4}\stA{v2}{v1}\stA{v3}{v1}}
+2\times \stT{\stChain\stFour\stA{v1}{v2}\stA{v2}{v3}\stA{v3}{v2}}\\[4pt]
{}+{}3\times{}&\stT{\stChain\stFour\stA{v1}{v4}\stA{v2}{v3}\stA{v3}{v2}}
+4\times \stT{\stChain\stFour\stA{v1}{v2}\stA{v2}{v1}\stA{v3}{v2}}
+6\times \stT{\stChain\stFour\stA{v1}{v4}\stA{v2}{v1}\stA{v3}{v2}}\Bigg].
\end{align*}
To compute the final result, each tree $T$ in this sum can be substituted for the value $K(T)$:
\begin{align}\label{eq:final-result}\begin{split}
\tilde{\mathcal N}_u(1234)
&= \frac{8}{2\times 4!}\Big[-2(\varepsilon_4\cdot p_1)(\varepsilon_1\cdot\varepsilon_2)(p_1\cdot\varepsilon_3)
 -2(\varepsilon_4\cdot p_1)(\varepsilon_1\cdot\varepsilon_3)(p_1\cdot\varepsilon_2)\\
&\qquad\quad +6(\varepsilon_4\cdot\varepsilon_1)(p_1\cdot\varepsilon_2)(p_1\cdot\varepsilon_3)
 +2(\varepsilon_4\cdot p_1)(\varepsilon_1\cdot p_2)(\varepsilon_2\cdot\varepsilon_3)\\
&\qquad\quad -3(\varepsilon_4\cdot\varepsilon_1)(p_1\cdot p_2)(\varepsilon_2\cdot\varepsilon_3)
 -4(\varepsilon_4\cdot p_1)(\varepsilon_1\cdot\varepsilon_2)(p_2\cdot\varepsilon_3)\\
&\qquad\quad +6(\varepsilon_4\cdot\varepsilon_1)(p_1\cdot\varepsilon_2)(p_2\cdot\varepsilon_3)\Big]\\
&= \frac12(\varepsilon_1\cdot\varepsilon_4)\Big[2(p_1\cdot\varepsilon_2)\big((p_1+p_2)\cdot\varepsilon_3\big)
 -(p_1\cdot p_2)(\varepsilon_2\cdot\varepsilon_3)\Big]\\
&\quad -\frac{1}{3}(p_1\cdot\varepsilon_4)\Big[(\varepsilon_1\cdot\varepsilon_2)\big((p_1+2p_2)\cdot\varepsilon_3\big)
 +(\varepsilon_1\cdot\varepsilon_3)(p_1\cdot\varepsilon_2)
 -(\varepsilon_1\cdot p_2)(\varepsilon_2\cdot\varepsilon_3)\Big].
\end{split}\end{align}

\subsection{Shuffle Algebra}
\label{sec:shuffle-algebra}

Now we will map the abstract tree algebra of the previous section down to a space of tensor fields on which we will construct our Lagrangian theory. To construct an algebra that generates $\tilde{\mc N}_u$, for notational purposes it will be convenient to introduce a vector $q_\mu$ which is orthogonal to all $p_i$'s and $\varepsilon_i$'s in the problem. This can be realized physically by treating $q_\mu$ as a unit vector pointing along one additional internal direction. We define $q^2=1$, and $q\cdot \varepsilon=q\cdot p=0$ for every momentum and polarization. This is just a trick for cleaning up the notation, and in Section~\ref{sec:shuffle-lagrangian} we demonstrate that one may trade in this auxiliary dimension to obtain a real-space formula of the theory, but at the expense of the simplicity of our formulas.

The corresponding kinematic algebra is built on the vector space $\mathfrak A_s$ of plane-wave tensor fields on spacetime of rank at most $n$, where each index is allowed to point along a tangent spacetime direction, and each index other than index 1 is allowed to point along the vector $q_\mu$. We write $\mathfrak A^{(k)}_s$ for the subspace of rank-$k$ tensors. In particular, $\mathfrak A^{(1)}_s$ is the space of vector fields, which contains the gauge-field states $\xi_i=\varepsilon_i e^{ip_i\cdot x}$. Correspondingly, the theory describing $n$-point scattering contains two fields of each rank $1\leq k\leq n$, labeled $H_{\mu_1},\tilde H_{\mu_1},\ldots,H_{\mu_1\ldots \mu_{n}},\tilde H_{\mu_1\ldots \mu_{n}}$, and the gauge field is identified as $A_\mu=\frac{1}{\sqrt 2}(H_\mu+\tilde H_\mu)$. 

Because we are dealing with tensors of arbitrarily high rank, index notation becomes extremely cumbersome for many of the operations we are going to write. It will be more convenient to write elements of $\mathfrak A_s$ in a basis of vector ``words'', notated as $v_1\ldots v_k$, where each $v_i(x)$ is a vector field and $1\leq k\leq n$. So a generic element of $\mathfrak A_s$ is a linear combination of elements of the form
\begin{align}
    \left[v_1^{(1)}\oplus v_1^{(2)}v_2^{(2)}\oplus\ldots\oplus ( v_1^{(n)}\ldots v_n^{(n)})\right]e^{ip\cdot x}
\end{align}
where each $v_1^{(a)}$ is a $d$-dimensional vector and the remaining $v_2^{(a)},\ldots v_n^{(a)}$ are $(d+1)$-dimensional vectors. We write $|v|=k$ for the length (equivalently, the rank) of a word. One can translate between notations with
\begin{align}
    v_1^{\mu_1}\ldots v_m^{\mu_m}\to i^{\kappa+1-m} H^{\mu_1\ldots \mu_m}\label{eq:word-to-field}
\end{align}
where $\kappa$ is the number of vectors $v_i$ that point along $q$. The factor of $i$ here has been chosen to ensure that the resulting action we obtain in Section~\ref{sec:shuffle-lagrangian} is real. Following the procedure of Section~\ref{sec:cotangent}, we construct a pre-Lie algebra on $\mathfrak A_s$ that generates the symmetric numerator (\ref{eq:shuffle-symmetric}). The result is the following.

\begin{tcolorbox}[algebrabox, title=Shuffle Kinematic Algebra]
    The $n$-point shuffle kinematic algebra $\mathfrak A_s$ is the space of linear combinations of plane-wave tensor fields on $\R^d$ of rank at most $n$, with the first index valued along a tangent spacetime direction, and the remaining indices each valued along a tangent spacetime direction or along the vector $q$. It is equipped with a bilinear form
    \begin{align}
        \expval{T_1(p_1),T_2(p_2)}=(T_1\cdot T_2) \delta^{p_1}_{-p_2},
    \end{align}
    which is defined to vanish when $T_1$ and $T_2$ have different ranks. The algebra is equipped with a pre-Lie product $\star$, where $u\star v=0$ if any of $|u|=1$, $|v|=1$, or $|u|+|v|>n+2$ are true. Otherwise,
    \begin{align}
        (u_1\ldots u_m)\star (v_1\ldots v_r)=-2\sum_{i=2}^m (u_i\cdot v_1)u_1\ldots u_{i-1}v_2(u_{i+1}\ldots u_m\shuffle v_3\ldots v_r).\label{eq:star}
    \end{align}
    The algebra is also equipped with an invertible linear map $\Lambda:\mathfrak A_s\to\mathfrak A_s$, defined as
    \begin{align}\begin{split}
    (\Lambda(v_1\ldots v_m))(p)&=\begin{cases}
        \displaystyle \sum_{k\geq 0} (pv_1-v_1)(q\shuffle \underbrace{p\ldots p}_{k})&m=1\\
        \displaystyle v_1\ldots v_m+\frac{2}{m!}(q\cdot v_2)\ldots (q\cdot v_m)v_1&m>1
    \end{cases},
\end{split}\end{align}
where terms of rank $>n$ are discarded from the sum. In terms of this map we define a conjugated product $u\star_\Lambda v=\Lambda(\Lambda^{-1} u\star \Lambda^{-1} v)$.
\end{tcolorbox}

The above formula uses the shuffle product of tensors~\cite{Ree1958,Reutenauer1993}, which computes the sum over all interleavings of the two tensors' indices that preserve their original order. It is defined recursively for tensors $u,v$ and rank-one vectors $a,b$ as
\begin{align}
u\shuffle 1&=1\shuffle u=u,\\
u a \shuffle v b&=(u \shuffle vb ) a+(u a \shuffle v)b.
\end{align}
A closed-form representation is given by
\begin{align}
    (T\shuffle U)_{\mu_1\ldots\mu_{m+r}}=\sum_{\sigma}T_{\mu_{\sigma(1)}\ldots\mu_{\sigma(m)}}\,U_{\mu_{\sigma(m+1)}\ldots\mu_{\sigma(m+r)}},\label{eq:shuffle-closed}
\end{align}
where $T$ and $U$ are tensors with ranks $m$ and $r$, and $\sigma$ runs over all permutations of the set $\{1,\ldots,m+r\}$ satisfying $\sigma(1)<\ldots<\sigma(m)$ and $\sigma(m+1)<\ldots<\sigma(m+r)$. The shuffle product in our formula gives it some resemblance to the quasi-shuffle Hopf algebras studied in \cite{Brandhuber:2021bsf,Brandhuber:2022enp,Chen:2022nei} (see~\cite{Hoffman2000} for the general theory of quasi-shuffle products), which are also known to generate BCJ numerators for Yang-Mills theory. We comment further on this relation in Appendix \ref{app:quasi-shuffle}. We present a proof that this algebra generates $\tilde{\mc N}_u$ below, and in addition have checked numerically that this algebra reproduces Yang-Mills amplitudes in generic $d$ through seven points.

Let $\xi_1,\ldots,\xi_m\in\mathfrak A^{(1)}_s$ denote the gluon states that are being scattered. Then we argue that the kinematic pre-Lie algebra described above generates the symmetric numerators defined in Section~\ref{sec:routed-trees}:
\begin{align}\begin{split}
    \langle \xi_1\star_\Lambda\ldots \star_\Lambda \xi_{m-1},\xi_m\rangle&=2\mc {\tilde N}_u(1\ldots m).\label{eq:main-claim}
\end{split}\end{align} 

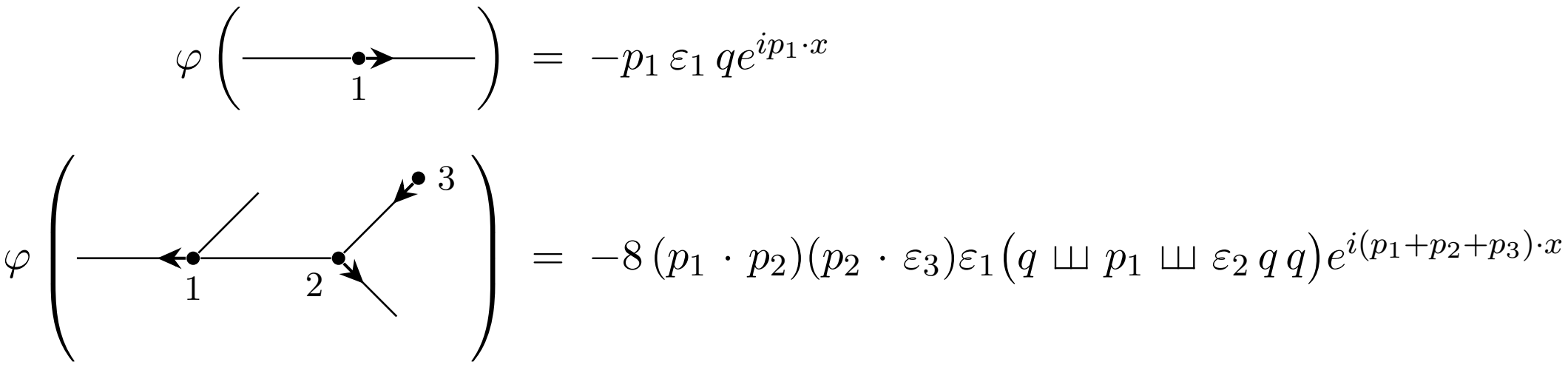
\begin{figure}[H]
\centering
\renewcommand{\arraystretch}{1.6}
\setlength{\tabcolsep}{3pt}
\begin{tabular}{r c l}
$\varphi\left(\begin{tikzpicture}[x=1.3cm, y=1.3cm, baseline={([yshift=-0.25em]0,0)}]
  \coordinate (r) at (0,0);
  \node[vtx] (1) at (0.8,0) {};
  \coordinate (a) at (1.6,0);
  \draw[edg] (r) -- (1) -- (a);
  \routeat{1}{a}
  \node[lab, below=1pt] at (1) {$1$};
\end{tikzpicture}\right)$
&
$=$
&
$-p_1\,\varepsilon_1\,qe^{ip_1\cdot x}$
\\[14pt]
$\varphi\left(\begin{tikzpicture}[x=1.3cm, y=1.3cm, baseline={([yshift=-0.25em]0,0)}]
  \coordinate (r) at (0,0);
  \node[vtx] (1) at (0.8,0) {};
  \coordinate (a) at (1.25,0.45);
  \node[vtx] (2) at (1.8,0) {};
  \node[vtx] (3) at (2.35,0.55) {};
  \coordinate (b) at (2.2,-0.4);
  \draw[edg] (r) -- (1) -- (2) -- (3);
  \draw[edg] (1) -- (a);
  \draw[edg] (2) -- (b);
  \routeat{1}{r}
  \routeat{2}{b}
  \routeat{3}{2}
  \node[lab, below=1pt] at (1) {$1$};
  \node[lab, below left=0pt] at (2) {$2$};
  \node[lab, right=1pt] at (3) {$3$};
\end{tikzpicture}\right)$
&
$=$
&
$-8\,(p_1\cdot p_2)(p_2\cdot\varepsilon_3)
  \varepsilon_1\big(q\shuffle p_1\shuffle\varepsilon_2\,q\,q\big)
  e^{i(p_1+p_2+p_3)\cdot x}$
\end{tabular}
\caption{The first two trees of Fig.~\ref{fig:halfedge-trees} and their images under $\varphi$,
Eq.~(\ref{eq:OX}). Each vertex of the tree contributes a factor $q$, each open half-edge at vertex $v$ contributes $\varepsilon_v$ if the arrow at $v$ points along it and $p_v$ otherwise, and the root half-edge contributes $\varepsilon_v$ or $p_v$ by the same rule. The tensors are ordered in accordance with the sum of all compatible reference orderings with the tree.}
\label{fig:phi-map}
\end{figure}

To see this, we define a map $\varphi:\mc V_s\to\mathfrak A_s$, which maps a tree with $|T|$ total vertices plus open half-edges onto a rank-$|T|$ tensor. The map is defined as
\begin{align}
   \varphi(T)=&\sum_RK(T)g_r g_{R_1}\ldots g_{R_{|T|-1}} e^{iP\cdot x},\label{eq:OX}
\end{align}
where $r$ is the root half-edge of $T$, $R$ runs over all reference orderings that are compatible with $T$, $P=\sum_{i\in T} p_i$ where $i$ runs over all vertex labels in $T$, and the vector $g_x$ for a vertex or half-edge $x$ is defined by
\begin{align}
    g_{x}=\begin{cases}
        q&x\qq{is a vertex}\\
        \varepsilon_{v}&x\qq{is a half-edge with arrow attached to vertex $v$}\\
        p_{v}&x\qq{is a half-edge without arrow attached to vertex $v$}\label{eq:tree-map}
    \end{cases}
\end{align}
The map $\varphi$ is extended to all of $\mc V_s$ by linearity. Here $K(T)$ for a tree $T$ whose root is a half-edge, rather than a vertex, is given by Eq.~(\ref{eq:numerator-def}), with the product running only over the full edges of $T$, and $a(T)$ now counting the total number of vertices whose arrow points toward or along the root half edge. The idea of this construction is that each vertex of the tree maps to a $q$ vector in the algebra. Since $q\cdot\varepsilon=q\cdot p=0$, the product (\ref{eq:star}) cannot graft a tree onto a vertex. We present the action of $\varphi$ on some example trees in Fig. \ref{fig:phi-map}.

We claim that $\varphi$ is a homomorphism of algebras. To see this we can explicitly compute
\begin{align}\begin{split}
    \varphi(T)\star\varphi(T')&=\sum_{R}K(T)g_r g_R e^{iP\cdot x}\star \sum_{R'}g_{r'}g_{R'} K(T')e^{iP'\cdot x}\\
    &=-2\sum_{h\in T} K(T)K(T')e^{i(P+P')\cdot x}\sum_{R,R'}(g_{h}\cdot g_{r'})g_rg_{<h}g_{R'_1}(g_{>h}\shuffle g_{>R'_{1}})\label{eq:varphi_star}
\end{split}\end{align}
where we used a shorthand $g_{R}=g_{ R_1}\ldots g_{ R_{| R|}}$, and $R$ and $R'$ run over all reference orderings compatible with $T$ and $T'$ respectively. Now directly from the definition of $K(T)$ one can argue the factorization identity
\begin{align}
    K(T\circ_h T')=-2K(T)K(T')(g_h\cdot g_{r'}),
\end{align}
where $r'$ is the root half-edge of $T'$. Furthermore, the set of orderings appearing in the shuffle product
\begin{align}
    R_{< h}R'_1(R_{>h}\shuffle R'_{>1}),
\end{align}
is exactly the set of reference orderings that are compatible with the tree $T\circ_h T'$. Therefore we can rewrite the sum (\ref{eq:varphi_star}) as
\begin{align}
\varphi(T)\star \varphi(T')&=\sum_{h\in T} \sum_{\bar R}K(T\circ_h T')g_r g_{\bar R} e^{i(P+P')\cdot x}=\sum_{h\in T} \varphi(T\circ_h T')=\varphi(T\star T'),
\end{align}
where in the first equality, $\bar R$ runs over all reference orderings compatible with $T\circ_h T'$. This completes the proof that $\varphi$ is a homomorphism. 

Next, using the homomorphism property together with Eq.~(\ref{eq:left-nested-A-sum}), we obtain
\begin{align}
    \varphi(A_1)\star \ldots\star \varphi(A_{m-1})=\sum_T \frac{\varphi(T)}{|\text{Aut}\,T|}.\label{eq:aut-T-2}
\end{align}
In order to obtain an equivalence of the form (\ref{eq:min-num}), we must introduce two maps. First, the $\star$ product here is acting on $\varphi(A_i)$ states rather than pure gluon states $\xi_i$. To amend this, we will introduce a map $\Pi$ which vanishes for all states with rank $>1$, and acts on the gluon subspace as
\begin{align}
     \Pi(\xi_i)&=\varphi(A_i)=-\sum_{k=0}^{n-3} p_i\varepsilon_i(q\shuffle \underbrace{p_i\ldots p_i}_{k})+\sum_{k=0}^{n-2}\varepsilon_i(q\shuffle \underbrace{p_i\ldots p_i}_{k}).\label{eq:Pi-equals-phi}
\end{align}
Second, we need a map which implements the procedure exemplified in Eq.~(\ref{eq:final-result}): it must attach the final vertex to the root of $T$, send all trees with remaining half-edges to zero, and evaluate $K(T)$ of the tree times the number of reference orderings it is compatible with. This can be accomplished using the map
\begin{align}
    \Omega(v_1\ldots v_{k})&=\frac{2}{k!} (v_2\cdot q)\ldots (v_k\cdot q)v_1,
\end{align}
defined for $v_1\ldots v_k$ of rank $k>1$, with $\Omega v_1=0$ for rank-one fields. If any index of $v_1\ldots v_m$ other than the very first one is not a $q^\mu$, then $\Omega(v_1\ldots v_m)$ vanishes, since $q\cdot \varepsilon=q\cdot p=0$. Therefore we can see this map evaluates to
\begin{align}
    \expval{(1+\Omega)\varphi(T),\xi_m}=\begin{cases}
        \frac{2}{m!}\sum_R(g_r\cdot\varepsilon_m)\,K(T)&T\text{ has no non-root half-edges}\\
        0&\text{otherwise}\label{eq:omega-eq}
    \end{cases},
\end{align}
where $R$ runs over all reference orderings compatible with $T$. For notational convenience, we can combine these operations into a map
\begin{align}
    \Lambda=(1+\Omega)(1-\Pi),&&\Lambda^{-1}=(1+\Pi)(1-\Omega),\label{eq:lam}
\end{align}
where one can verify these are inverses using the relations $\Omega^2=\Pi^2=0$. We then define a conjugated $\star$ product
\begin{align}
    H\star_\Lambda H'=\Lambda((\Lambda^{-1} H)\star (\Lambda^{-1} H')).
\end{align}
Now we can use everything we have established so far to write down a chain of equalities that proves Eq.~(\ref{eq:main-claim}).
\begin{align}\begin{split}
    \langle \xi_1\star_\Lambda\ldots \star_\Lambda \xi_{m-1},\xi_m\rangle&=\langle(1+\Omega)((1+\Pi)(\xi_1)\star \ldots\star (1+\Pi)(\xi_{m-1})),\xi_m\rangle\\
    &=\langle(1+\Omega)(\Pi(\xi_1)\star \ldots\star \Pi(\xi_{m-1})),\xi_m\rangle\\
    &=\expval{(1+\Omega)(\varphi(A_1)\star \ldots\star \varphi(A_{m-1})),\xi_m}\\
    &=\expval{(1+\Omega)\varphi(A_1\star \ldots\star A_{m-1}),\xi_m}\\
    &=\sum_T\expval{(1+\Omega)\varphi(T),\xi_m}\label{eq:big-chain}
\end{split}\end{align}
Here the first equality is just the definition of $\Lambda$. The second uses that both $\xi_i\star H=0$ and $\expval{(1+\Omega)(H\star \xi_i),\xi_m}=0$ for any $H\in \mathfrak A_s$. The third equality is Eq.~(\ref{eq:Pi-equals-phi}), the fourth is the homomorphism property, and the final equality is (\ref{eq:aut-T-2}). Now using Eq.~(\ref{eq:omega-eq}), we obtain
\begin{align}\begin{split}
    \langle \xi_1\star_\Lambda\ldots \star_\Lambda \xi_{m-1},\xi_m\rangle&=\frac{2}{m!}\sum_T\sum_{R} (g_r\cdot\varepsilon_m)K( T)\\
    &=2\mc {\tilde N}_u(1\ldots m).\label{eq:big-chain2}
\end{split}\end{align}
This gives the desired equivalence.

The final remaining check we must make is that $\star_\Lambda$ satisfies the pre-Lie identity. We accomplish this by direct calculation below, but note that for our purposes it would also be sufficient to prove that the $\star$ product of the tree algebra $\mc V_s$ satisfies the pre-Lie identity, as then the pre-Lie identity for $\star$ automatically holds on the image of $\varphi$ since $\varphi$ is a homomorphism.

Consider $u,v,w\in \mathfrak A_s$; we must prove that $(u\star v)\star w-(u\star w)\star v=u\star [v,w]$. If any of $u,v,w$ has rank 1, or if $|u|+|v|+|w|>n+4$, then both sides of this equation reduce to zero and the identity is satisfied trivially. The remaining case can be done somewhat straightforwardly by a long direct computation, but we can greatly simplify it by decomposing the star product in terms of a smaller operation $\circ$ as
\begin{align}
    u\star v=\sum_{i=2}^m u\circ_{u_i}v\qq{where} u\circ_{u_i}v=-2(u_i\cdot v_1)u_1\ldots u_{i-1}v_2(u_{i+1}\ldots u_m\shuffle v_3\ldots v_r)
\end{align}
for $|u|,|v|>1$ and $|u|+|v|\leq n+2$. In this notation, there are two key identities we will use:
\begin{align}
    (u\circ_{u_i}v)\circ_{u_j} w=(u\circ_{u_j}w)\circ_{u_i} v,\\
    u\circ_{u_i}(v\circ_{v_j} w)=(u\circ_{u_i}v)\circ_{v_j}w,
\end{align}
both of which are derived from the commutativity and associativity of the shuffle product $\shuffle$. In this notation, we can write nested $\star$ products as
\begin{align}
    (u\star v)\star w&=\sum_{i\neq j} (u\circ_{u_i}v)\circ_{u_j}w+\sum_{i,j}(u\circ_{u_i}v)\circ_{v_j}w,\\
    u\star (v\star w)&=\sum_{i,j} u\circ_{u_i}(v\circ_{v_j} w)=\sum_{i, j} (u\circ_{u_i}v)\circ_{v_j}w.
\end{align}
From this, the pre-Lie identity follows immediately:
\begin{align}\begin{split}
    (u\star v)\star w-(u\star w)\star v&=\sum_{i\neq j} (u\circ_{u_i}v)\circ_{u_j}w+\sum_{i,j} (u\circ_{u_i}v)\circ_{v_j}w\\
    &\quad-\sum_{i\neq j} (u\circ_{u_i}w)\circ_{u_j}v-\sum_{i,j} (u\circ_{u_i}w)\circ_{w_j}v\\
    &=\sum_{i,j} (u\circ_{u_i}v)\circ_{v_j}w-\sum_{i,j} (u\circ_{u_i}w)\circ_{w_j}v\\
    &=u\star (v\star w)-u\star (w\star v).
\end{split}\end{align}
Since $\star_\Lambda$ is the conjugate of $\star$ by the linear isomorphism $\Lambda$, it also satisfies the pre-Lie identity.

\subsection{The Lagrangian}
\label{sec:shuffle-lagrangian}
We can now straightforwardly construct a Lagrangian in the form of Eq.~(\ref{eq:cotangent-lagrangian}) by applying the identities (\ref{eq:kinetic-term}) and (\ref{eq:interaction-term}) to the pre-Lie algebra constructed in the previous section. The resulting color-kinematics-dual Yang-Mills Lagrangian is written as
\begin{equation}\label{eq:shuffle-lagrangian}
\mathcal{L}=H^{(a)\alpha}_I\Box\tilde H^{(a)\alpha I}
-2\sqrt 2 g f^{\alpha\beta\gamma }\tilde H^{(c)\gamma}_C\Lambda^{CF}_{c,f}\Big[V^{DEF}_{d,e,f}(\Lambda^{-1})^{DA}_{d,a}H^{(a)\alpha}_A(\Lambda^{-1})^{EB}_{e,b}H^{(b)\beta}_B\Big],
\end{equation}
where the interaction term is built out of the operators
\begin{align}
V^{IJK}_{a,b,c}&=(1-\delta^a_1)(1-\delta^b_1)\delta^{c}_{a+b-2}\sum_{i=2}^{a}\eta^{I_{< i}}_{K_{<i}}\eta^{I_i J_2}_{J_1 K_i}\eta^{I_{>i}\shuffle J_{>2}}_{K_{>i}},
\end{align}
\begin{align}\begin{split}
\Lambda^{AB}_{a,b}&=(1-\delta^a_1)\delta^a_b\eta^{A}{}_{B}
+\delta^b_1\Big((a-2)\partial^{A_1}\eta^{A_2}{}_{B}q^{(A_3}\partial^{A_{>3})}-(a-1)\eta^{A_1}{}_{B}q^{(A_2}\partial^{A_{>2})}\Big)\\
&\qquad+\delta^a_1(1-\delta^b_1)\frac{2}{b!}\eta^{A}{}_{B_1}q_{B_2}\cdots q_{B_b}.
\end{split}\end{align}
Here $I_{<k}=I_1\ldots I_{k-1}$, $I_{>k}=I_{k+1}\ldots I_{|I|}$, $\partial_{I_{>k}}=\partial_{I_{k+1}}\cdots\partial_{I_{|I|}}$, and any term containing an index beyond the rank of its multi-index is understood to vanish. $()$ denotes symmetrization of indices, weighted by a factor of $1/\ell!$. Partial derivatives act on the field immediately to their right, except those in $\Lambda^{CF}_{c,f}$ in Eq.~(\ref{eq:shuffle-lagrangian}), which act on the entire bracket. The gauge field is identified with $A_\mu=\big(H^{(1)}_\mu+\tilde H^{(1)}_\mu\big)/\sqrt2$. Above $\shuffle$ denotes the shuffle product of indices, e.g.
\begin{align}\begin{split}
    X^{(\mu\shuffle\nu\rho)}&=X^{\mu\nu\rho}+X^{\nu\mu\rho}+X^{\nu\rho\mu}.
\end{split}\end{align}
The above expression depends on the inverse matrix $\Lambda^{-1}$, which can be computed explicitly from (\ref{eq:lam}) as
\begin{align}\begin{split}
    (\Lambda^{-1})^{AB}_{a,b}=\>&\delta^a_b\eta^{A}{}_{B}
+\delta^b_1\Big(\eta^{A_1}{}_{B}(a-1)q^{(A_2}\partial^{A_{>2})}-(a-2)\partial^{A_1}\eta^{A_2}{}_{B}q^{(A_3}\partial^{A_{>3})}\Big)\\
&-(1-\delta^b_1)\frac{2}{b!}q_{B_2}\cdots q_{B_b}\Big(\delta^a_1\eta^{A}{}_{B_1}
+(a-1)\eta^{A_1}{}_{B_1}q^{(A_2}\partial^{A_{>2})}\\
&\hspace{4.3cm}-(a-2)\partial^{A_1}\eta^{A_2}{}_{B_1}q^{(A_3}\partial^{A_{>3})}\Big).
\end{split}\end{align}
We note that the $H^{(2)}$, $\tilde H^{(2)}$ fields completely decouple from the Lagrangian (\ref{eq:shuffle-lagrangian}) in any amplitude whose external states are all $H^{(1)}$ or $\tilde H^{(1)}$, so they can be dropped. Our Lagrangian can also be simplified with an appropriate field redefinition. If we redefine
\begin{align}
   H^a\to \Lambda^{ab} H^b,&&\tilde H^a\to (\Lambda^{-1})^{ba}|_{\partial\to-\partial}\tilde H^b,
\end{align}
where the partial derivative flips sign in order to give an integration-by-parts relation in the action, then the Lagrangian takes the following considerably simpler form:
\begin{tcolorbox}[lagrangianbox, title={The $n$-point Lagrangian}]
The $n$-point color-kinematics-dual Lagrangian is written as
\begin{align}
    \mathcal{L}=\sum_{a=2}^n H^{(a)\alpha}_I\Box\tilde H^{(a)\alpha I}
-2\sqrt 2 g f^{\alpha\beta\gamma}\sum_{a=2}^n\sum_{b=2}^{n+2-a}\sum_{i=2}^{a}
H^{(a)\alpha}_{I_{<i}\mu I_{>i}}H^{(b)\beta}_{\mu J_{>1}}
\tilde H^{(a+b-2)\gamma}_{I_{<i}J_2(I_{>i}\shuffle J_{>2})},
\end{align}
where the gauge fields are identified with the following function of the fields,
\begin{align}\begin{split}
A_\mu^a=\frac{1}{\sqrt2}\Bigg[&\sum_{m=2}^{n}\frac{2}{m!}q^{M_2}\cdots q^{M_m}H^{(m)a}_{\mu M_2\cdots M_m}\\
&+\sum_{m=2}^{n}(-1)^m\Big((m-1)q^{(M_2}\partial^{M_{>2})}\tilde H^{(m)a}_{\mu M_{>1}}
-(m-2)\partial^{M_1}q^{(M_3}\partial^{M_{>3})}\tilde H^{(m)a}_{M_1\mu M_{>2}}\Big)\Bigg].
\end{split}\end{align}
\end{tcolorbox}
\noindent In writing the new formula, we have dropped the $H^{(1)}$ and $\tilde H^{(1)}$ fields, as they now decouple. Under this field redefinition the rank-two fields no longer decouple entirely, so we include them in the definition of $A_\mu^a$. So by using field redefinitions, we can trade some of the notational complexity between the Lagrangian and the physical states, but we do not know of a way to eliminate it entirely.

The $n$-point Lagrangian computes manifestly BCJ numerators for tree-level on-shell Yang-Mills theory up to $n$ points. If one attempts to use the $n$-point Lagrangian to compute a scattering process with more than $n$ gluons, the amplitude evaluates to zero. The purpose of this truncation is only to guarantee that only finitely many fields propagate in any scattering amplitude. One can obtain a Lagrangian with infinitely many terms that computes BCJ numerators to all orders by removing the upper limit $n$ on the ranks of the fields.

A caveat to the $q$-vector notation we have chosen is that our fields cannot be consistently assigned a mass dimension. For the Lagrangian to have dimension $[\mc L]=d$, we must have $[q]=0$. But then the field configurations $H^{(3)}=\varepsilon qp$ vs. $H^{(3)}=\varepsilon qq$ have different mass dimensions. It is possible to fix this issue by trading in the auxiliary dimension to increase the number of fields. We can locally identify some $H$ field with $X^{a_1\ldots a_m}$ as follows. Let $b_1\ldots b_k$ denote the subset of the sequence of integers $1\ldots m$ for which $a_i=1$, and $\bar b_{1}\ldots \bar b_{m-k} $ denote the subset of the sequence of integers $1\ldots m$ for which $a_i=0$. Then we can identify these two fields as
\begin{align}
    H^{(m)}_{\mu_{1}\ldots \mu_m}&=\sum_a X_{\mu_{b_1}\ldots \mu_{b_k}}^{a_1\ldots a_m}q_{\mu_{\bar b_1}}\ldots q_{\mu_{\bar b_{m-k}}},\\
    \tilde H^{(m)}_{\mu_{1}\ldots \mu_m}&=\sum_a \tilde X_{\mu_{b_1}\ldots \mu_{b_k}}^{a_1\ldots a_m}q_{\mu_{\bar b_1}}\ldots q_{\mu_{\bar b_{m-k}}}.
\end{align}
Essentially, we exchange each appearance of $q$ in $H$ for the insertion of a zero in the label of $X$. For example, the field $X^{101001}_{\mu\nu\rho}=a_\mu b_\nu c_\rho$ is identified with $H_{\mu\sigma\nu\lambda\kappa\rho}^{(6)}=a_\mu q_\sigma b_\nu q_\lambda q_\kappa c_\rho$. Thus we see both descriptions are equivalent, but the $H$-field formalism simplifies the notation by circumventing the need to explicitly write out many long binary strings. In the $X$-field formalism applied to the Lagrangian (\ref{eq:shuffle-lagrangian}), the only fields that appear in a diagram with at most $n$ external gluons are the gauge-field pair and the fields of rank $3\leq m\leq n$ whose label begins with $1$ and contains at least two zeros, excluding the label $10\ldots$ at rank $n$. Counting these up gives that the number of fields needed at order $n$ is $2^{n+1}-n(n+1)-2$. For the field-redefined Lagrangian above, the external gluons are instead carried by fields whose label contains exactly one zero, so every label of rank $2\leq m\leq n$ that begins with $1$ and contains at least one zero is needed, for a total of $2^{n+1}-2n-2$ fields. If the coupling has dimension $[g]=(4-d)/2$, then these fields can now consistently be ascribed a dimension equal to
\begin{align}
    [X^{a}]=\frac d2+\|a\|-2,&&[\tilde X^{a}]=\frac d2-\|a\|,
\end{align}
where $\|a\|$ is the number of times that ``$1$'' appears in $a$. Lastly, we note that this Lagrangian does not retain any obvious connection to the algebra of diffeomorphisms, unlike what we saw in Section~\ref{sec:mhv-example}.

\section{\texorpdfstring{N$^k$MHV}{NkMHV} Sector Lagrangian}
\label{sec:nkmhv}

There are a couple of ways we can attempt to improve upon the Lagrangians constructed in the previous section. First, the Lagrangian (\ref{eq:shuffle-lagrangian}) uses one auxiliary dimension and $2n-2$ fields to describe the scattering of $n$ particles, which is a relatively small count. However, if one forbids the use of an auxiliary dimension, then the action can be rewritten in real space, now requiring $2^{n+1}-n(n+1)-2$ fields. It is worthwhile to search for a Lagrangian that can be written in real space, with a field count that grows at a slower rate. Additionally, the connection between the Lagrangian (\ref{eq:shuffle-lagrangian}) and the algebra of diffeomorphisms is far less clear than it was for the MHV Lagrangian in Section \ref{sec:mhv-example}. It may be beneficial to search for a Lagrangian with a cleaner geometric interpretation.

The approach we will use follows that of \cite{Ben-Shahar:2022ixa}: we will organize the Lagrangian by helicity sector, rather than particle number. This direction is in part motivated by the observation that the MHV sector Lagrangian in Section~\ref{sec:mhv-example} had a simple closed form. Furthermore, a large family of closed-form Lagrangians has also been found in the NMHV sector by \cite{Ben-Shahar:2022ixa}. In this section, we will construct a new Lagrangian that directly realizes an extension of the Lie algebra of spacetime diffeomorphisms, uses only finitely many auxiliary fields in each helicity sector, and uses fewer fields at each $n\geq 4$ than the previous real-space $X$-field Lagrangian.

First, following the same strategy as in \cite{Ben-Shahar:2022ixa}, we argue that in $d=4$ in the N$^k$MHV sector, there exists a gauge choice in which the number of polarization contractions of the form $\varepsilon_i\cdot \varepsilon_j$ that can appear in the amplitude is bounded above by $k+1$. Pick an arbitrary minus-helicity gluon $i$, and an arbitrary plus-helicity gluon $j$. Then choose the reference momentum for all plus-helicity gluons to be $r^+=p_i$, and for all minus-helicity gluons to be $r^-=p_j$. Then the only nonzero products of polarization vectors in the amplitude are those of the form $\varepsilon_a^+\cdot \varepsilon_b^-$ where $a,b\neq i,j$. Since the N$^k$MHV sector involves $k+2$ minus-helicity gluons and $n-k-2$ plus-helicity gluons, there cannot be more than $\min(k+1,n-k-3)$ factors of the form $(\varepsilon_i\cdot \varepsilon_j)$. We will write $\rho$ for the \textit{polarization power} of a term, i.e.\ the number of contractions $\varepsilon_i\cdot\varepsilon_j$ that it contains, so that in $d=4$ the N$^k$MHV sector has $\rho\leq k+1$. We will assume this gauge choice throughout the remainder of this section.

\subsection{Numerators by Polarization Power}
\label{sec:nkmhv-num}

In this section we present a new closed-form set of BCJ numerators. Our construction is very closely modeled after that of \cite{Edison:2020ehu}, and like theirs, it will take the form of a sum over increasing trees multiplied by numerical weights that are dependent on the structure of each tree. Our formula differs from theirs mainly in the exact values of the weights. Broadly speaking, we find that by constructing our numerator in such a way that the weight associated to a tree depends only on the placement of its $\varepsilon_i\cdot \varepsilon_j$ contractions, this enables us to find a set of numerators that are reproducible by a Lagrangian that uses only finitely many fields in each helicity sector.

We can decompose the amplitude into sectors based on which polarization contractions of the form $(\varepsilon_i\cdot \varepsilon_j)$ appear. We write
\begin{align}
    \mc A_n=\sum_{\rho= 1}^{\lfloor n/2\rfloor} \sum_{(i_1,i_2),\ldots (i_{2\rho-1},i_{2\rho})} \mc A_n^{(i_1,i_2),\ldots (i_{2\rho-1},i_{2\rho})},
\end{align}
where $\mc A_n^{(i_1,i_2),\ldots (i_{2\rho-1},i_{2\rho})}$ is the restriction of $\mc A_n$ to the part of the polarization-power-$\rho$ sector proportional to $(\varepsilon_{i_1}\cdot \varepsilon_{i_2})\ldots (\varepsilon_{i_{2\rho-1}}\cdot \varepsilon_{i_{2\rho}})$. Now we recall that the numerators defined in Section~\ref{sec:routed-trees} depended on a reference ordering $R$, but all dependence on $R$ canceled out from the overall amplitude. Because the amplitude $\mc A_n$ has no dependence on the reference ordering, the partial amplitudes $\mc A_n^{(i_1,i_2),\ldots (i_{2\rho-1},i_{2\rho})}$ also cannot depend on the reference ordering. Therefore we can freely choose a different reference ordering $R$ in each sector $(i_1,i_2),\ldots (i_{2\rho-1},i_{2\rho})$. We therefore define a pre-numerator as
\begin{align}
    \mc N_{h}(\omega n)=\sum_{(i_1,i_2),\ldots (i_{2\rho-1},i_{2\rho})} \mc N^{(i_1,i_2),\ldots (i_{2\rho-1},i_{2\rho})}_{h}(\omega n),
\end{align}
where the partial numerator is defined as an average over multiple reference orderings:
\begin{align}
    \mc N^{(i_1,i_2),\ldots (i_{2\rho-1},i_{2\rho})}_{h}(\omega n)=\frac{1}{(2\rho)!}\sum_{\sigma\in S_{2\rho}}\mc N_{R(\sigma)}(\omega n)|_{(i_1,i_2),\ldots (i_{2\rho-1},i_{2\rho})}.\label{eq:ro-average}
\end{align}
The reference ordering is chosen in a way that depends on the sector we are in. Specifically, we will average over reference orderings where all particles involved in a $(\varepsilon_i\cdot \varepsilon_j)$ contraction sit to the left of all particles that are not involved in such a contraction. We call a vertex of a tree $T$ \textit{contracted} if it appears in some $\varepsilon\cdot \varepsilon$ pair of $K(T)$. So we take $R(\sigma)_\ell= i_{\sigma_{\ell}}$ for $\ell\leq 2\rho$. Then any ordering on the remaining elements at $\ell>2\rho$ will produce identical numerators, since any vertex whose arrow points away from the root has a contracted vertex among its descendants, so its leftmost descendant is always a contracted vertex. Therefore we are free to order the remaining gluons arbitrarily. Additionally, index $n$ is dropped from $R$ above, since $R$ definitionally excludes vertex $n$.

We recall that a tree is compatible with a reference ordering $R$ if and only if each vertex $v\in T$  either points toward the root, or points toward the subtree containing the descendant with the leftmost appearance in $R$, and its leftmost descendant precedes $v$ in $R$. These conditions are mutually independent between vertices, so the fraction of reference orderings compatible with $T$ factorizes into a product of ``per-vertex'' fractions $p_T(v)$. We can therefore rewrite the above numerator in terms of the following product over the vertices of each tree:
\begin{align}
    \mc N_{h}=\frac12\sum_{T\in \mc S(n\omega)}\tilde K(T)|_{p_n\to 0}\qq{where}\tilde K(T)=K(T)\prod_{v\in T, v\neq n}p_T(v),
\end{align}
where $\mc S(n\omega)$ is the set of all routed trees that are increasing with respect to $n\omega$, and $p_T(v)$ is the fraction of all reference orderings appearing in the sum (\ref{eq:ro-average}) in which $v$ is either pointing toward the root of $T$, or is pointing toward the subtree containing the descendant with the lowest reference ordering, and that descendant precedes $v$. A similar decomposition to this one is used by \cite{Edison:2020ehu}, whose recursive formula establishes a similar product representation to the one we present here. If $v$ points toward the root, then trivially $p_T(v)=1$. Otherwise, $v$ points toward a child vertex $s$. Then $p_T(v)$ is the number of contracted vertices in the subtree rooted at $s$, divided by the number of contracted vertices in the subtree rooted at $v$. We can encode this rule by defining a quantity $\mc I(T)$ as the number of full edges in $T$ that have either zero or two arrows. Then we may define $p_T(v)$ as in Fig.~\ref{fig:tree-formula}:
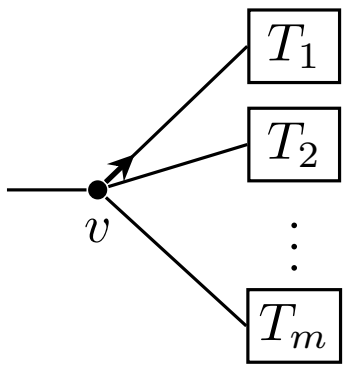
\begin{figure}[H]
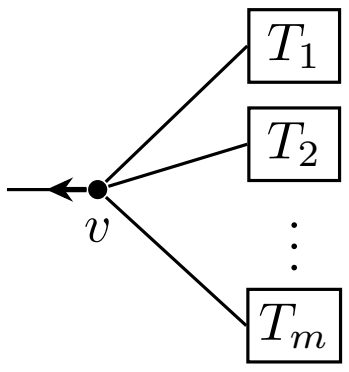

\centering
\tikzset{sttree/.append style={x=1cm, y=1cm}, stlab/.append style={font=\small}}
\begin{equation}
\begin{aligned}
\stT{\stFan\stA{v1}{t1.west}}&\qquad p_T(v)=\frac{1+\mc I(T_1)}{1+\mc I(T_0)},\\[16pt]
\stT{\stFan\stA{v1}{h0}}&\qquad p_T(v)=1,
\end{aligned}
\end{equation}
\caption{Weight factor assigned to each vertex in an increasing tree. Here $T_0$ denotes the full subtree rooted at $v$.}
\label{fig:tree-formula}
\end{figure}
To get the value of $p_T(v)$ in the first case, we used that since each vertex carries one arrow, and $T_0$ and $T_1$ each have one more vertex than they have edges, $T_0$ and $T_1$ each contain exactly one more contracted vertex than they have edges with zero or two arrows.

Lastly, we define the symmetric numerator $\tilde {\mc N}_{h}$ as
\begin{align}
    \tilde {\mc N}_h(1\ldots n)&=\sum_{\rho=1}^{\lfloor n/2\rfloor}\sum_{1\leq j<n} \frac{\varepsilon_j\cdot \varepsilon_n}{2\rho} \pdv{(\varepsilon_j\cdot \varepsilon_n)} \mc N^{(\rho)}_h(1\ldots n),\label{eq:sector-num1}
\end{align}
where $\mc N^{(\rho)}$ denotes the restriction of $\mc N$ to the polarization-power-$\rho$ sector. This numerator takes the explicit form
\begin{align}
    \tilde{\mc N}_h(1\ldots n)=\frac12\sum_{T\in\mc S(n1\ldots (n-1))} K(T)|_{p_n\to 0,p_{1}\cdot\varepsilon_n\to 0}\frac{\prod_{v\in T, v\neq n}p_T(v)}{1+\mc I(T)}.\label{eq:h-num}
\end{align}
At four points, the condition $p_1\cdot\varepsilon_4\to0$ keeps only the trees of Fig.~\ref{fig:prenum-trees} in which vertex $1$ points back to vertex $4$. This gives the symmetric numerator as the sum
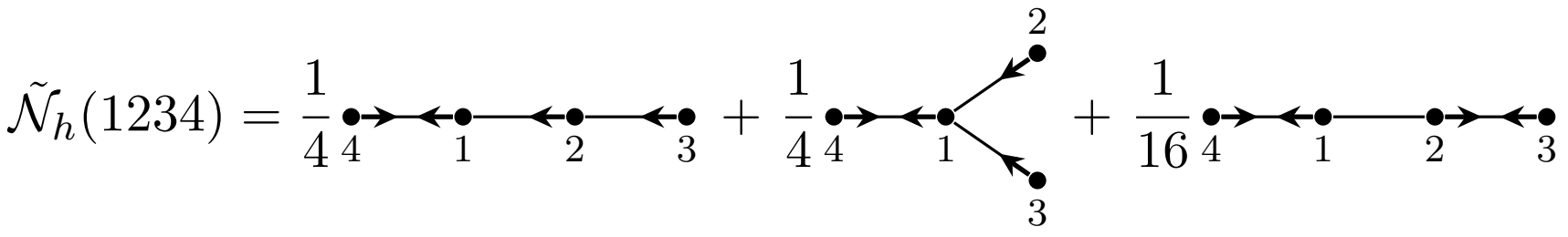
\begin{align}\label{eq:Nh-4pt}\begin{split}
\tilde{\mc N}_h(1234)
&=\frac14\stT{\stChain\stFour\stA{v1}{v4}\stA{v2}{v1}\stA{v3}{v2}}
+\frac14\stT{\stBranch\stFour\stA{v1}{v4}\stA{v2}{v1}\stA{v3}{v1}}
+\frac1{16}\stT{\stChain\stFour\stA{v1}{v4}\stA{v2}{v3}\stA{v3}{v2}}\\
&=2(\varepsilon_4\cdot\varepsilon_1)(p_1\cdot\varepsilon_2)(p_2\cdot\varepsilon_3)
+2(\varepsilon_4\cdot\varepsilon_1)(p_1\cdot\varepsilon_2)(p_1\cdot\varepsilon_3)
-\frac12(\varepsilon_4\cdot\varepsilon_1)(p_1\cdot p_2)(\varepsilon_2\cdot\varepsilon_3)\\
&=(\varepsilon_1\cdot\varepsilon_4)\Big[2(p_1\cdot\varepsilon_2)\big((p_1+p_2)\cdot\varepsilon_3\big)
-\frac12(p_1\cdot p_2)(\varepsilon_2\cdot\varepsilon_3)\Big].
\end{split}\end{align}

\subsection{\texorpdfstring{N$^k$MHV}{NkMHV} Algebra}
\label{sec:nkmhv-algebra}

Our theory will consist of tensor fields of the form $H^{a_1\ldots a_m}_{\mu_1\ldots \mu_m}$ where $1\leq m\leq k+1$, and $a_{1\ldots m}$ is a sequence of integers between 0 and $2k$ inclusive. However, it will be more convenient conceptually and notationally to encode these high-rank tensor fields as vector fields on an enlarged spacetime. Specifically, we consider the space $\R^{(2k+1)d}=\R^d\times\R^{2kd}$ with coordinates $x^\mu$ on the original spacetime and $y_1^\mu,\ldots,y_{2k}^\mu$ on the auxiliary directions. As in Section~\ref{sec:mhv-example}, our plane-wave states are complex vector fields on this space, and it will be convenient to write $y_0^\mu\equiv ix^\mu$, so that $e^{p\cdot y_0}=e^{ip\cdot x}$ and $\partial/\partial y_0=-i\,\partial/\partial x$. It will also be useful to define a second coordinate chart $z_0,\ldots,z_{2k}$ on the extended space, related to the $y$ coordinates as
\begin{align}
    y_r=\begin{cases}
        z_0&r=0\\
        z_r+z_{r-1}&r>0,\text{ even}\\
        z_r+\frac{r}{r+1}z_{r-1}&r\text{ odd}
    \end{cases}.
\end{align}
The kinematic algebra is built on the space spanned by vector fields on this space, which take the form
\begin{align}
    e^{p\cdot y_0} h_\mu(y_1,\ldots,y_{2k})\pdv{z_r^\mu},\label{eq:element-form1}
\end{align}
where $h_\mu$ is a polynomial function of the coordinates $y_1,\ldots,y_{2k}$.

We identify our labeled tensor fields on spacetime with tangent vector fields on this space via the map
\begin{align}
    H^{a_1\ldots a_m}_{\mu_1\ldots \mu_m}(x)\to i^{\,1-|a|}H_{\mu_1\ldots \mu_m}^{a_1\ldots a_m}(y_0) y_{a_2}^{\mu_2}\ldots y_{a_m}^{\mu_m}\pdv{z_{a_1}^{\mu_1}},\label{eq:element-form}
\end{align}
where the phase has been chosen so that the action has real coefficients, and define a bilinear form as
\begin{align}
  \expval{H_{I}^a(p),
          K_{J}^b(q)}=\delta^a_b (H\cdot K)\delta^p_{-q},
\end{align}
where without loss of generality we assume the elements outside the first index of $a$ and $b$ are both written in ascending order. We can now define the kinematic algebra on this extended space.
\begin{tcolorbox}[algebrabox, title=N$^k$MHV Algebra]
    The N$^k$MHV kinematic algebra $\mathfrak A_h$ is the space of linear combinations of vector fields on $\R^{(2k+1)d}$ of the form (\ref{eq:element-form1}). The algebra is equipped with a pre-Lie product $\star$, given by
    \begin{align}
        H_1\star H_2=-2(H_2\cdot\partial)H_1.
    \end{align}
    The algebra is also equipped with an invertible linear map $\Lambda:\mathfrak A_h\to\mathfrak A_h$, defined on a vector field $H=e^{p\cdot z_0}h_\mu\frac{\partial}{\partial z_r^\mu}$ as
    \begin{align}\begin{split}
        \Lambda(H)=H+\begin{cases}\displaystyle-\sum_{\ell=1}^{2k}P_\ell\!\left[\left(h_\mu-p_\mu\sum_{\lambda=0}^{2k-1}\frac{\lambda+1}{\ell+1}\,(z_\lambda\cdot h) \right)e^{\,p\cdot\sum_{\lambda=0}^{2k}z_{\lambda}}\right]\frac{\partial}{\partial z_\ell^\mu}&r=0\\
       \displaystyle \frac{2}{r+2}e^{p\cdot z_0}h_\mu\frac{\partial}{\partial z_0^\mu}& r>0\text{ even}\\
        0& r\text{ odd}
    \end{cases},\end{split}\label{eq:lam-H}\end{align}
    where $P_\ell$ expands its argument in the $y$ coordinates, and then keeps only the terms of total weight $\ell$, i.e.\ $P_\ell(y_{a_1}\cdots y_{a_m})=y_{a_1}\cdots y_{a_m}$ if $\sum_i a_i=\ell$ and vanishes otherwise. For fields with non-constant coefficients in $y$, $\Lambda(H)=H$. In terms of this map we define a conjugated product $u\star_\Lambda v=\Lambda(\Lambda^{-1} u\star \Lambda^{-1} v)$. Gauge fields are identified with $\xi_i=\varepsilon_i\, e^{p_i\cdot z_0}\,\partial/\partial z_0$.
\end{tcolorbox}
The $\star_\Lambda$ product is the standard pre-Lie product of vector fields conjugated by a linear isomorphism, so it must be a pre-Lie product as already discussed for the MHV case in Section~\ref{sec:mhv-example}. It remains to prove that this product generates the symmetric numerator defined in Section~\ref{sec:nkmhv-num} up to polarization power $k+1$:
\begin{equation}
  \langle \xi_1\star_\Lambda\cdots\star_\Lambda\xi_{m-1},\,\xi_m\rangle
  = 2\,\tilde{\mathcal{N}}_h(1\ldots m)\big|_{\rho\leq k+1},
  \label{eq:claim4}
\end{equation}
where $|_{\rho\leq k+1}$ denotes the restriction to terms with polarization power at most $k+1$. The proof will closely mimic the structure of the one in Section~\ref{sec:shuffle-algebra}. 

We consider again a vector space $\mc V_h$ of trees similar to the one in Section~\ref{sec:tree-algebra}, with the restriction $\mc I_{\min}(T)\leq 2k$ where $\mc I_{\min}(T)$ is the number of full edges of $T$ that have either 0 or 2 arrows, plus $1$ for each non-root half-edge with an arrow and $2$ for each non-root half-edge without one. We recall that given a half-edge $h\in T_1$, the element $T_1\circ_h T_2$ is the tree obtained by grafting the root of $T_2$ onto $h$. We now introduce for a vertex $v\in T_1$ the tree $T_1\circ_v T_2$, which is the tree obtained by adding a half-edge (with no arrow) to vertex $v$, and then grafting the root of $T_2$ onto that half-edge. We then define the product
\begin{align}
    T_1\star T_2=\begin{cases}
        \sum_{v\in T_1}T_1\circ_v T_2+\sum_{h\in T_1\text{ with arrow}}T_1\circ_h T_2
            &\parbox[c]{.3\linewidth}{\raggedright $T_2$ has no non-root half-edges or double-arrow edges}\\[1ex]
        \sum_{h\in T_1}T_1\circ_h T_2&\text{otherwise}
    \end{cases},
\end{align}
where any tree on the right side with $\mc I_{\min}>2k$ is discarded. It is worth noting that this defines a pre-Lie algebra on $\mc V_h$, though our proof will never actually require this fact. We provide an example of the action of this product below.
\begin{figure}[H]
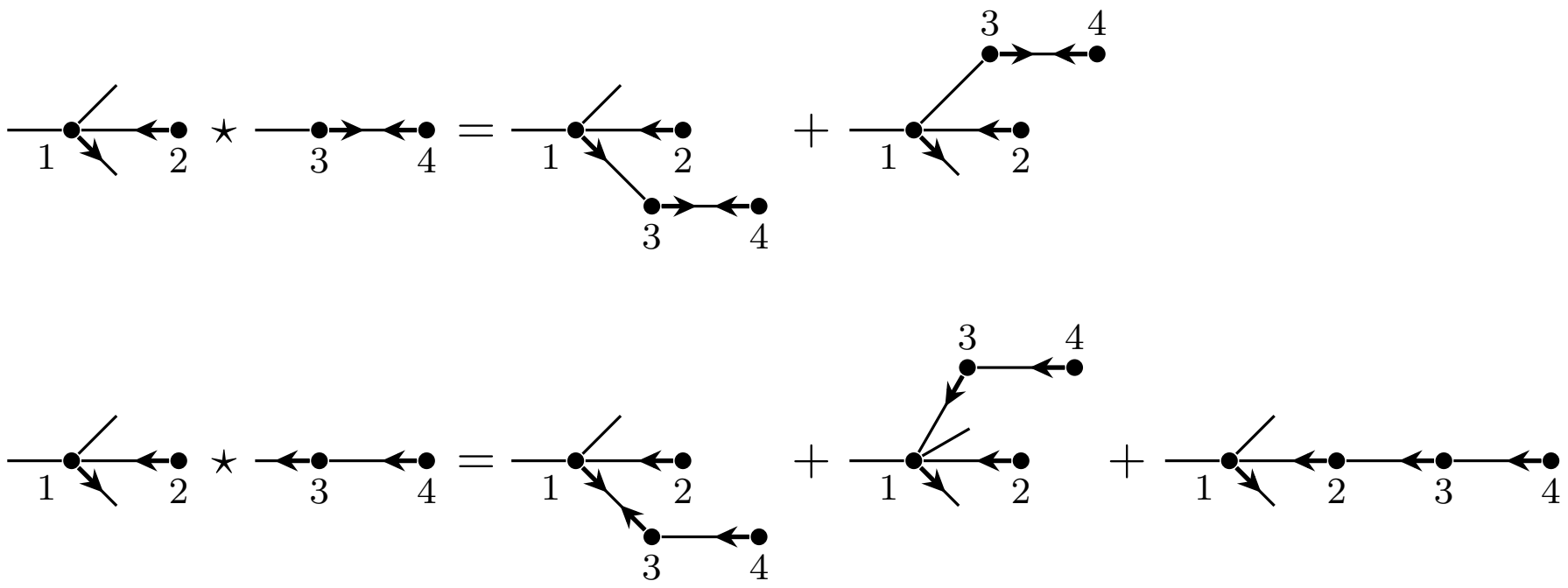

\centering
\begin{align*}
\stT{\stV[below left]{v1}{0,0}{1}\stV{v2}{1,0}{2}\stE{v1}{v2}\stRoot\stH{ha}{v1}{0.42,-0.42}\stH{hb}{v1}{0.42,0.42}\stA{v1}{ha}\stA{v2}{v1}}
\star
\stT{\stV{v1}{0,0}{3}\stV{v2}{1,0}{4}\stE{v1}{v2}\stRoot\stA{v1}{v2}\stA{v2}{v1}}
&=
\stT{\stV[below left]{v1}{0,0}{1}\stV{v2}{1,0}{2}\stE{v1}{v2}\stRoot\stH{hb}{v1}{0.42,0.42}\stA{v2}{v1}
\stV{v4}{0.71,-0.71}{3}\stV{v5}{1.71,-0.71}{4}\stE{v1}{v4}\stE{v4}{v5}\stA{v1}{v4}\stA{v4}{v5}\stA{v5}{v4}}
+\stT{\stV[below left]{v1}{0,0}{1}\stV{v2}{1,0}{2}\stE{v1}{v2}\stRoot\stH{ha}{v1}{0.42,-0.42}\stA{v1}{ha}\stA{v2}{v1}
\stV[above]{v4}{0.71,0.71}{3}\stV[above]{v5}{1.71,0.71}{4}\stE{v1}{v4}\stE{v4}{v5}\stA{v4}{v5}\stA{v5}{v4}}
\\[10pt]
\stT{\stV[below left]{v1}{0,0}{1}\stV{v2}{1,0}{2}\stE{v1}{v2}\stRoot\stH{ha}{v1}{0.42,-0.42}\stH{hb}{v1}{0.42,0.42}\stA{v1}{ha}\stA{v2}{v1}}
\star
\stT{\stV{v1}{0,0}{3}\stV{v2}{1,0}{4}\stE{v1}{v2}\stRoot\stA{v1}{h0}\stA{v2}{v1}}
&=
\stT{\stV[below left]{v1}{0,0}{1}\stV{v2}{1,0}{2}\stE{v1}{v2}\stRoot\stH{hb}{v1}{0.42,0.42}\stA{v2}{v1}
\stV{v4}{0.71,-0.71}{3}\stV{v5}{1.71,-0.71}{4}\stE{v1}{v4}\stE{v4}{v5}\stA{v1}{v4}\stA{v4}{v1}\stA{v5}{v4}}
+\stT{\stV[below left]{v1}{0,0}{1}\stV{v2}{1,0}{2}\stE{v1}{v2}\stRoot\stH{ha}{v1}{0.42,-0.42}\stH{hb}{v1}{0.52,0.3}\stA{v1}{ha}\stA{v2}{v1}
\stV[above]{v4}{0.5,0.87}{3}\stV[above]{v5}{1.5,0.87}{4}\stE{v1}{v4}\stE{v4}{v5}\stA{v4}{v1}\stA{v5}{v4}}
+\stT{\stV[below left]{v1}{0,0}{1}\stV{v2}{1,0}{2}\stE{v1}{v2}\stRoot\stH{ha}{v1}{0.42,-0.42}\stH{hb}{v1}{0.42,0.42}\stA{v1}{ha}\stA{v2}{v1}
\stV{v4}{2,0}{3}\stV{v5}{3,0}{4}\stE{v2}{v4}\stE{v4}{v5}\stA{v4}{v2}\stA{v5}{v4}}
\end{align*}
\caption{In the first line, the right factor has a double-arrow edge, so it is grafted onto each of the two non-root half-edges. In the second line, the right factor has no non-root half-edges or double-arrow edges, so it is grafted onto the half-edge with an arrow and onto each of the two vertices, but not onto the half-edge without an arrow. Here we assume $k\geq 2$.}
\label{fig:nkmhv-product}
\end{figure}

The elements $A_i$ are defined the same as in Section \ref{sec:tree-algebra}, except that the number $m$ of non-root half-edges is now bounded by $k$ rather than by $n-2$:

\begin{figure}[H]
\centering
\[
A_i = \sum_{m=0}^{k}\frac{1}{m!}
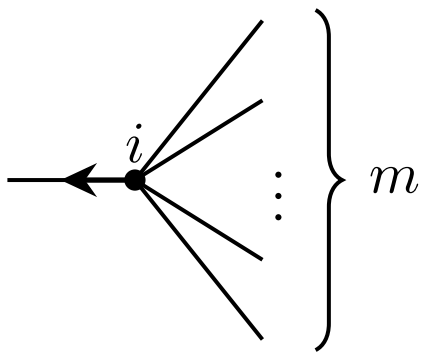
\begin{tikzpicture}[baseline=-0.5ex, x=1pt, y=1pt, line width=0.75pt]
  \draw (0,0) -- (-24,0);
  \draw[-{Stealth[length=6.8pt,width=6.3pt]}, line width=1.0pt, arrowcolor] (0,0) -- (-14,0);
  \foreach \y in {30,15,-15,-30} \draw (0,0) -- (24,\y);
  \node at (27,0) {$\vdots$};
  \fill (0,0) circle (2pt);
  \node[above=2pt, inner sep=1pt] at (0,0) {$i$};
  \draw[decorate, decoration={brace, amplitude=5pt}]
    (34,32) -- (34,-32) node[midway, right=6pt] {$m$};
\end{tikzpicture}
+ \sum_{m=1}^{k}\frac{1}{(m-1)!}
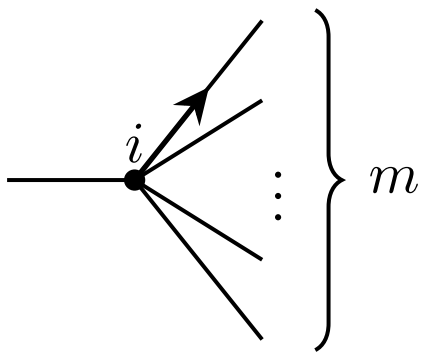
\begin{tikzpicture}[baseline=-0.5ex, x=1pt, y=1pt, line width=0.75pt]
  \draw (0,0) -- (-24,0);
  \foreach \y in {30,15,-15,-30} \draw (0,0) -- (24,\y);
  \draw[-{Stealth[length=6.8pt,width=6.3pt]}, line width=1.0pt, arrowcolor] (0,0) -- (14,17.5);
  \node at (27,0) {$\vdots$};
  \fill (0,0) circle (2pt);
  \node[above=2pt, inner sep=1pt] at (0,0) {$i$};
  \draw[decorate, decoration={brace, amplitude=5pt}]
    (34,32) -- (34,-32) node[midway, right=6pt] {$m$};
\end{tikzpicture}.
\]
\end{figure}
\noindent Under these definitions, we again have
\begin{align}
    A_1\star\ldots \star A_m=\sum_{T}\frac{T}{|\text{Aut }T|}.\label{eq:aut-T}
\end{align}

We introduce the notion of a weighting on a routed tree, which is an assignment $\lambda$ of a positive integer to every non-root half-edge of $T$, with the property that half-edges with arrows are assigned odd integers, half-edges without arrows are assigned even integers, and $\mc I(T,\lambda)\leq 2k$. We define $\mc I(T,\lambda)$ to be the number of full edges that have either 0 or 2 arrows, plus the sum $\norm{\lambda}$ of all elements in $\lambda$. For a half-edge $h$, $\mc I(h,\lambda)=\lambda_h$. Furthermore, given a vertex $v\in T$, we define $\mc I(v,\lambda)$ as the number of full edges that have either 0 or 2 arrows in the subtree of descendants of $v$, plus the sum of all elements in $\lambda$ that correspond to half-edge descendants of $v$. We extend the definition of $\tilde K(T)$ to include weighted trees:
\begin{align}
    \tilde K(T,\lambda)=K(T)\prod_{v\to s}\frac{1+{\mc I}(s,\lambda)}{1+{\mc I}(v,\lambda)}
\end{align}
where the product runs over all vertices $v$ that point toward a descendant vertex or half-edge $s$.

Now we define a map $\varphi:\mc V_h\to \mathfrak A_{h}$ as
\begin{align}
  \varphi(T)=e^{P\cdot y_0}\sum_\lambda \tilde K(T,\lambda)
  Y_\lambda(T)D_\lambda(T)\label{eq:varphi-def}
\end{align}
where
\begin{align}
    Y_\lambda(T)=\prod_{h\neq h_0}\big(g_h\cdot y_{\lambda_h}\big),\qquad
    D_\lambda(T)=g_{h_0}^{\mu}\pdv{z^{\mu}_{\mc I(T,\lambda)}}.
\end{align}
This formula is motivated by the structure of the analogous one in Eq.~(\ref{eq:OX}), and we now explain each piece. The exponential factor $e^{P\cdot y_0}$ tells us that $\varphi$ maps each tree onto a plane-wave state with momentum equal to the total momentum of all the input fields. We will generically refer to all non-root half-edges $h$ and vertices $v$ of a tree $T$ as the ``attachment sites'' of $T$. The $g$ factors assign a $y$-component to each attachment site and the root of $T$, defined by
\begin{align}
 g_x= \begin{cases}\varepsilon_v & x \text { is a half-edge with arrow } \\ p_v & x \text { is a half-edge without arrow }\\
 p_x&x\text{ is a vertex}\end{cases}\end{align}
where $v$ is the vertex attached to $x$ if $x$ is a half-edge.

We claim $\varphi$ is an algebra homomorphism. Using $\varphi(T)\star\varphi(T')=-2(\varphi(T')\cdot\partial)\varphi(T)$, expanding out the product rule gives
\begin{align}
    \varphi(T)\star\varphi(T')=-2\sum_{\lambda,\lambda'}\sum_{x\in T}
    \tilde K(T,\lambda)\,\tilde K(T',\lambda')\,(g_x\cdot g_{h_0'})\,
    \pdv{y_{\lambda_x}}{z_{\mc I(T',\lambda')}}
    e^{(P+P')\cdot y_0}\,Y^{\hat x}_\lambda(T)\,Y_{\lambda'}(T')\,D_\lambda(T),\label{eq:leibniz}
\end{align}
where $x$ runs over the attachment sites of $T$, $h_0'$ is the root half-edge of $T'$, and we define $\lambda_v=0$ for a vertex $v$. Here $Y^{\hat x}_\lambda(T)$ is $Y_\lambda(T)$ with the factor $(g_x\cdot y_{\lambda_x})$ removed if $x$ is a half-edge, and is $Y_\lambda(T)$ itself if $x$ is a vertex. We can rewrite the above in terms of the tree $T\circ_x T'$, using the identities
\begin{align}
    \tilde K(T\circ_x T',\lambda\cup\lambda')&=-2\,\tilde K(T,\lambda)\,\tilde K(T',\lambda')\,(g_x\cdot g_{h_0'})\,\pdv{y_{\lambda_x}}{z_{\mc I(T',\lambda')}}&\\
    Y_{\lambda\cup\lambda'}(T\circ_x T')&=Y^{\hat x}_\lambda(T)\,Y_{\lambda'}(T')\\
    D_{\lambda\cup\lambda'}(T\circ_x T')&=D_\lambda(T)
\end{align}
which hold whenever $\partial y_{\lambda_x}/\partial z_{\mathcal I(T',\lambda')}\neq 0$. All of these can be verified by directly expanding out the corresponding definitions. Substituting these into (\ref{eq:leibniz}) gives $\varphi(T)\star\varphi(T')=\sum_{x}\varphi(T\circ_x T')=\varphi(T\star T')$, so $\varphi$ is a homomorphism. We now observe that
\begin{align}
    \varphi(A_1)\star \ldots\star \varphi(A_{m-1})=\sum_T \frac{\varphi(T)}{|\text{Aut}\,T|}.
\end{align}
Here $T$ runs over all trees in Eq.~(\ref{eq:aut-T}). In order to obtain an equivalence of the form (\ref{eq:min-num}), we need to have the $\star$ product act on $\varphi(A_i)$ states rather than pure gluon states $\xi_i$. This is accomplished by a map $\Pi$, which is defined on the space of $H^{(0)}_\mu$ elements (equivalently, those that take the form $e^{p \cdot y_0} v \cdot \partial_{z_0}$) as
\begin{align}\label{eq:phiA}\begin{split}
    (1+\Pi)(\xi_i)=\varphi(A_i)&=e^{p_i\cdot y_0}\sum_{m=0}^k\frac{1}{m!}\sum_{s_1,\ldots,s_m\geq 1{,\ \|s\|\leq k}}\prod_{j=1}^{m}\big(p_i\cdot y_{2s_j}\big)\\
    &\qquad\times\left(\varepsilon_i^\mu\frac{\partial}{\partial z^\mu_{2\|s\|}}-2p_i^\mu\sum_{\lambda=0}^{k-\|s\|-1}\frac{\lambda+1}{2\|s\|+2\lambda+2}\,\big(y_{2\lambda+1}\cdot\varepsilon_i\big)\frac{\partial}{\partial z^\mu_{2\|s\|+2\lambda+1}}\right),
\end{split}\end{align}
and vanishes on all other elements. The expansion is large and complex, but we can write it more compactly using an exponential:
\begin{align}
    (1+\Pi)(\xi_i)&=\sum_{\ell=0}^{2k}P_\ell\!\left[\left(\varepsilon^\mu_i-2p^\mu_i\sum_{\lambda=0}^{k-1}\frac{\lambda+1}{\ell+1}\,(y_{2\lambda+1}\cdot \varepsilon_i) \right)e^{\,p_i\cdot\sum_{\lambda=0}^{k}y_{2\lambda}}\right]\frac{\partial}{\partial z_\ell^\mu}
\end{align}
where $P_\ell$ projects onto the ``weight-$\ell$'' part of the answer, i.e.\ $P_\ell(y_{a_1}\cdots y_{a_m})=y_{a_1}\cdots y_{a_m}$ if $\sum_i a_i=\ell$ and 0 otherwise. Upon changing coordinates from $y$ to $z$, this reproduces the corresponding expression in Eq.~(\ref{eq:lam-H}). We also need a map which implements the procedure used in Eq.~(\ref{eq:final-result}): it must attach the final vertex to the root $h_0$ of $T$, send all trees with remaining half-edges to zero, and evaluate $K(T)$ of the tree times its weighting factor. This is accomplished by the map
\begin{align}
    \Omega\left(e^{p\cdot z_0}h_\mu\pdv{z_r^\mu}\right)=\begin{cases}
        \frac{2}{r+2}e^{p\cdot z_0}P_0(h_\mu)\pdv{z_0^\mu}&r>0,\text{ even}\\
        0&\text{otherwise}
    \end{cases}.
\end{align}
If $T$ has any non-root half-edges, then $\varphi(T)$ depends on $y_1,\ldots,y_{2k}$, so both $\Omega\varphi(T)$ and $\expval{\varphi(T),\xi_m}$ vanish. Therefore we can see this map evaluates to
\begin{align}
    \expval{(1+\Omega)\varphi(T),\xi_m}=\begin{cases}
        \frac{2g_{h_0}\cdot \varepsilon_m}{\mc I(T)+2}\tilde K(T)&T\text{ has no non-root half-edges, and its root has an arrow}\\
        0&\text{otherwise}
    \end{cases},\label{eq:omega}
\end{align}
Now we can define $\Lambda=(1+\Omega)(1-\Pi)$, and use everything we have established so far to write down the following chain of equalities:
\begin{align}\begin{split}
    \langle \xi_1\star_\Lambda\ldots \star_\Lambda \xi_{m-1},\xi_m\rangle&=\sum_T\expval{(1+\Omega)\varphi(T),\xi_m}\\
    &=\sum_{T,\ \mc I(T)\leq 2k}\frac{2g_{h_0}\cdot \varepsilon_m}{\mc I(T)+2}\tilde K( T)\\
    &=2\tilde{\mc N}_h(1\ldots m)\big|_{\rho\leq k+1}.
\end{split}\end{align}
The first equality follows from near identical reasoning to that of Eq.~(\ref{eq:big-chain}), the second is Eq.~(\ref{eq:omega}), and the third comes from Eq.~(\ref{eq:h-num}).

We have additionally checked numerically that this algebra reproduces Yang-Mills amplitudes through eight points.

Lastly, the definition of the $\mc I$ function constrains which vector fields can appear in the image of $\varphi$, and this will determine the field content of the Lagrangian in the next section. The value $\mc I(T,\lambda)$ must satisfy
\begin{align}
     \norm{\lambda} + \max\big(o(\lambda)-1,\,0\big)\le\mc I(T,\lambda) \le 2k,
  \label{eq:weightbound}
\end{align}
where $o(\lambda)$ is the number of odd numbers contained in $\lambda$. The bound $\norm{\lambda}\leq\mc I(T,\lambda)\leq 2k$ is immediate from our definition of $\mc I(T,\lambda)$. To obtain the tighter lower bound, note that the total number of arrows in $T$ is equal to the number of vertices, and $T$ has one more vertex than it has full edges, so $T$ has one more arrow than it has full edges. At least $o(\lambda)$ of its arrows lie on half-edges, so the number of arrows on full edges is at most the number of full edges minus $(o(\lambda)-1)$. Therefore at least $o(\lambda)-1$ full edges have no arrows, which forces $\mc I(T,\lambda)\geq \norm{\lambda}+o(\lambda)-1$.

Furthermore, since every even entry of $\lambda$ is $\geq 2$, we must have $\norm{\lambda}\ge 2|\lambda|-o(\lambda)$. Combining this with Eq.~(\ref{eq:weightbound}) gives
\begin{align}
    |\lambda|\le k. \label{eq:degree-bound}
\end{align}
So every polynomial vector field in the image of $\varphi$ has degree at most $k$.

\subsection{The Lagrangian}
\label{sec:nkmhv-lagrangian}

We can now construct a Lagrangian by reading off the algebra when written in terms of the tensor fields $H$, defined by the map in Eq.~(\ref{eq:element-form}). The tensor fields are written as $H^a_I$, $\tilde H^a_I$, where the labels $a$ are elements of $\mathcal F$. $\mathcal F$ denotes the set of equivalence classes of finite, nonempty sequences $a$ of non-negative integers, where two sequences are equivalent if they have the same first entry and their remaining entries $a_2\ldots a_{|a|}$ are related by a permutation. $\mathcal F$ is restricted to sequences where either all entries are positive or $a=(0)$, and which satisfy
\begin{align}
    \lVert\hat a_1\rVert + \max\big(o(\hat a_1)-1,0\big) \le a_1 \le 2k \label{eq:F-restrict}
\end{align}
where $o$ counts the number of odd elements in a sequence. These restrictions are just the bounds (\ref{eq:weightbound}) and (\ref{eq:degree-bound}), now written at the level of tensor fields. Because these bounds apply to all fields in the image of $\varphi$, and the image of $\varphi$ is closed under $\star$, all fields that can appear in any diagram in the theory must lie in this set.

Before writing the Lagrangian, we first define some relevant notational conventions.
\begin{itemize}
    \item Lorentz multi-indices are denoted by uppercase Latin letters (e.g.\ $X_I=X_{I_1I_2\ldots I_m}$). Doubled Latin indices are contracted according to
    \begin{align}
        X_{I}Y^I=X_I\eta^{I,J}Y_J=  X_{I_1\ldots I_m}\eta^{I_1J_1}\ldots \eta^{I_m J_m} Y_{J_1\ldots J_m}.
    \end{align}
    \item Partial derivatives are assumed to act on the field immediately to their right. A partial derivative with a multi-index is shorthand for a multiple derivative, $\partial_A=\partial_{A_1}\ldots \partial_{A_m}$.
    \item Given a sequence $a=(a_1,\ldots, a_{|a|})\in \mathcal F$, we define $|a|$ to be its length, and $\norm{a}=\sum_i a_i$ its norm. For $a,b\in \mathcal F$, we define $ab\in \mathcal F$ as (the equivalence class of) their concatenation. Lastly, repeated Latin indices are summed over all elements of $\mathcal F$, so $H^aH^a= \sum_{a\in\mathcal F} H^a H^a$.
    \item Let $a_{\hat i}=(a_1,\ldots,a_{i-1},a_{i+1},\ldots, a_{|a|})$ denote the sequence $a$ with element $i$ removed. Whenever an expression refers to individual entries $a_i$, or to the order of the indices of $H^a$, it is evaluated on a representative of $a$, with the indices of $H^a$ ordered to match. By Eq.~(\ref{eq:permutation}) below, the result does not depend on which representative is chosen. In the terms containing $\theta^{a_2}_1$, we always choose a representative whose second entry is odd, if one exists.
    \item Given $a,b\in \mathcal F$, we define $\delta^a_b=1$ if $a\sim b$ are the same element of $\mathcal F$, and $\delta^a_b=0$ otherwise. We define $\theta^a_2=1$ if every element of $a$ is even and positive, and $\theta^a_2=0$ otherwise. We define $\theta^a_1=1$ if every element of $a$ is odd and $\theta^a_1=0$ otherwise. $\theta$ applied to the empty set is always 1. Lastly, for a sequence $x$, we define the symmetry factor $\sigma(x)=\prod_j n_j(x)!$, where $n_j(x)$ is the number of entries of $x$ equal to $j$. For example, $\sigma(2,4)=1$ and $\sigma(2,2,4)=2$.
\end{itemize}

The theory consists of auxiliary fields of the form $H^{a,\alpha}_I$, $\tilde H^{a,\alpha}_I$. Each auxiliary field has an adjoint color index $\alpha$, a Lorentz multi-index $I$, and a set of ``flavor'' indices described by $a\in \mathcal F$. The number of spacetime indices in $I$ is always equal to the number of flavor indices $|a|$. Because each label $a\in\mathcal F$ is an equivalence class of different orderings, a field $H^a$ may be written with its last $|a|-1$ indices ordered according to any representative of $a$, and the components written with different representatives are related by a simultaneous permutation of indices and flavor labels. To state this more precisely, for any pair of fields $H^{a_1\ldots a_m},\tilde H^{a_1\ldots a_m}$ and any $\sigma\in S_{m-1}$, we identify the fields
\begin{align}
    H^{a_1\ldots a_m}_{\mu_1\ldots \mu_m}\sim H^{a_{1}a_{\sigma_2}\ldots a_{\sigma_m}}_{\mu_{1}\mu_{\sigma_2}\ldots \mu_{\sigma_m}},&&\tilde H^{a_1\ldots a_m}_{\mu_1\ldots \mu_m}\sim \tilde H^{a_{1}a_{\sigma_2}\ldots a_{\sigma_m}}_{\mu_{1}\mu_{\sigma_2}\ldots \mu_{\sigma_m}}.\label{eq:permutation}
\end{align}
This is needed due to the symmetry of the $y$ polynomials in our algebra. The fields $H^a_I$ are extracted from the algebra elements of the previous section by writing each algebra element as
\begin{equation}
\sum_{a\in\mathcal F} i^{1-|a|}H^{a}_{I}y^{I_2}_{a_2}\cdots y^{I_{|a|}}_{a_{|a|}}\frac{\partial}{\partial z^{I_1}_{a_1}},\label{eq:to-tensor}
\end{equation}
where the phase factor has been chosen so that the action is real. In terms of these fields, we can finally write down our Yang-Mills Lagrangian that manifests color-kinematics duality:
\begin{equation}
\mathcal{L}_{\text{N}^k\text{MHV}} = H^{a,\alpha}_{I}\Box\tilde H^{a,\alpha I} - 2\sqrt{2}gf^{\alpha\beta\gamma}\tilde H^{c,\gamma}_{C}\Lambda^{CF}_{c,f}\Big[V^{DEF}_{d,e,f}(\Lambda^{-1})^{DA}_{d,a}H^{a,\alpha}_{A}\ (\Lambda^{-1})^{EB}_{e,b}H^{b,\beta}_{B}\Big],
\label{eq:NkMHV-Lagrangian}
\end{equation}
where the interaction term is built out of the operators
\begin{align*}
V^{IJK}_{a,b,c} &= \delta^{a}_{c}\delta^{b}_{(0)}\eta^{IK}\partial^{J} + \sum_{i=2}^{|a|}\left(\delta^{a_i}_{b_1} + \delta^{a_i}_{b_1+1}\left(1-\frac{\theta^{a_i}_{1}}{a_i+1}\right)\right)\delta^{\hat a_i\hat b_1}_{c}\eta^{I_iJ_1}\eta^{\hat I_i\hat J_1,K},\\[1ex]
\Lambda^{AB}_{a,b} =\>& \delta^{a}_{b}\eta^{AB} - \delta^{b}_{(0)}\delta^{a_1}_{\|\hat a_1\|}\left(\frac{\theta^{a}_{2}}{\sigma(\hat a_1)}\eta^{A_1B}\partial^{\hat A_1} - \frac{\theta^{a_2}_{1}\theta^{a_{>2}}_{2}}{\sigma(a_{>2})}\frac{a_2+1}{a_1+1}\eta^{A_2B}\partial^{\hat A_2}\right)\\
&+ \delta^{a}_{(0)}\delta^{|b|}_{1}\frac{2\theta^{b}_{2}}{b_1+2}\eta^{AB}.
\end{align*}
The derivatives in $\Lambda^{CF}_{c,f}$ act on the entire bracket in Eq.~(\ref{eq:NkMHV-Lagrangian}). The gauge field is defined via the identification $A_\mu = \big(H^{(0)}_\mu + \tilde H^{(0)}_\mu\big)/\sqrt{2}$. The inverse map appearing in (\ref{eq:NkMHV-Lagrangian}) is
\begin{multline}
(\Lambda^{-1})^{AB}_{a,b} = \delta^{a}_{b}\eta^{AB} - \delta^{a}_{(0)}\delta^{|b|}_{1}\frac{2\theta^{b}_{2}}{b_1+2}\eta^{AB}\\
+ \left(\delta^{b}_{(0)} - \delta^{|b|}_{1}\frac{2\theta^{b}_{2}}{b_1+2}\right)\delta^{a_1}_{\|\hat a_1\|}\left(\frac{\theta^{a}_{2}}{\sigma(\hat a_1)}\eta^{A_1B}\partial^{\hat A_1} - \frac{\theta^{a_2}_{1}\theta^{a_{>2}}_{2}}{\sigma(a_{>2})}\frac{a_2+1}{a_1+1}\eta^{A_2B}\partial^{\hat A_2}\right).
\end{multline}
Our Lagrangian can again be simplified with an appropriate field redefinition. If we redefine
\begin{align}
    H^a\to \Lambda^{ab} H^b,&&\tilde H^a\to (\Lambda^{-1})^{ba}|_{\partial\to-\partial}\tilde H^b,
\end{align}
then the Lagrangian takes the following form:
\begin{tcolorbox}[lagrangianbox, title={The N$^k$MHV Lagrangian}]
The N$^k$MHV BCJ Lagrangian is written as
\begin{align}\begin{split}
\mathcal{L}=H^{a\alpha}_I\Box\tilde H^{a\alpha I}
-&2\sqrt2 g f^{\alpha\beta\gamma}\bigg[(\partial_\mu H^{a\alpha}_I)H^{(0)\beta\mu}\tilde H^{a\gamma I}\\
&+\sum_{i=2}^{|a|}\Big(\delta^{a_i}_{b_1}+\delta^{a_i}_{b_1+1}\Big(1-\frac{\theta^{a_i}_1}{a_i+1}\Big)\Big)
H^{a\alpha}_{I_{<i}\mu I_{>i}}H^{b\beta\mu}{}_{J_{>1}}\tilde H^{\hat a_i\hat b_1\gamma I_{<i}I_{>i}J_{>1}}\bigg].
\end{split}\end{align}
The gauge field is identified with
\begin{align}\begin{split}
A_\mu=\frac{1}{\sqrt2}\Bigg[&H^{(0)}_\mu+\tilde H^{(0)}_\mu+\sum_{r=1}^{k}\frac{1}{r+1}H^{(2r)}_\mu\\
&+\sum_a (-1)^{|a|-1}\delta^{a_1}_{\|\hat a_1\|}\bigg(\frac{\theta^a_2}{\sigma(\hat a_1)}\partial^{\hat A_1}\tilde H^{a}_{\mu\hat A_1}
-\frac{\theta^{a_2}_1\theta^{a_{>2}}_2}{\sigma(a_{>2})}\frac{a_2+1}{a_1+1}\partial^{A_1}\partial^{A_{>2}}\tilde H^{a}_{A_1\mu A_{>2}}\bigg)\Bigg].
\end{split}\end{align}
\end{tcolorbox}
The action is manifestly BCJ-dual on account of the arguments in the previous section. As a sanity check, if the coupling has dimension $[g]=(4-d)/2$, and the fields are assigned mass dimensions
\begin{align}\begin{split}
    [H^{a}]=\frac{d}{2}+|a|-2,\quad
    [\tilde H^{a}]=\frac{d}{2}-|a|,\label{eq:mass-dim}
\end{split}\end{align}
then $[\mc L_{\text{N}^k\text{MHV}}]=d$ and $[A]=(d-2)/2$, as expected. As another sanity check, we can restrict the Lagrangian to the polarization-power-one sector (i.e.\ $k=0$) by dropping out all terms that do not exclusively contain the $H^{(0)}$ and $\tilde H^{(0)}$ fields:
\begin{align}
    \mc L_{\rm MHV}= H^{(0)\alpha}_\mu\square \tilde H^{(0)\alpha\mu}-2\sqrt 2 gf^{\alpha\beta\gamma} (\partial^\mu H_\nu^{(0)\alpha})H_\mu^{(0)\beta}\tilde H^{(0)\gamma\nu}.\label{eq:nkmhv-mhv}
\end{align}
This is exactly the Lagrangian we found in Section~\ref{sec:mhv-example}, with $H^{(0)}$ and $\tilde H^{(0)}$ in place of $H$ and $\tilde H$.

The number of field pairs $H,\tilde H$ needed to describe scattering up to the N$^{\leq k}$MHV helicity sector can be read off from the constraints in Eq.~(\ref{eq:F-restrict}). This gives a field count of $6$ in the $k=1$ sector, $20$ at $k=2$, and $53$ at $k=3$. The counts are also displayed in Table~\ref{tab:field-counts}. In the N$^k$MHV sector, all needed fields have rank at most $k+1$. In terms of the number of needed auxiliary fields, our results for the NMHV sector are sub-optimal compared to those presented in Eq.~(4.33) of \cite{Ben-Shahar:2022ixa}, where the authors were able to construct an NMHV-sector Lagrangian using only four auxiliary fields in addition to the gauge field, rather than the eleven that were needed here. This suggests that further simplification of our Lagrangian may be possible, but upon examining the fields and interactions relevant to the NMHV sector, there does not appear to be any obvious pattern or simplification that persists to higher values in $k$. This is relatively unsurprising, as the Lagrangians presented in the paper \cite{Ben-Shahar:2022ixa} do not strictly produce NMHV sector numerators. Rather, they produce correct NMHV terms, plus additional terms that sit in higher helicity sectors but do not reproduce the full numerator in those sectors. If one restricts our Lagrangian to the NMHV sector, our Lagrangian produces exactly the MHV and NMHV parts of the amplitude, without polluting the higher sectors.

\subsection{Double Copy to Gravity}
All of our Lagrangians can immediately be double copied into a gravity action following the method prescribed in \cite{Bern:2010yg}. Here we consider the N$^k$MHV Lagrangian for concreteness. We first define
\begin{align}\begin{split}
    Q^{ABC}_{abc}=&\,V_{d,e,f}^{DEF} (\Lambda^{-1})_{d,a}^{DA} (\Lambda^{-1})_{e,b}^{EB} \Lambda_{c,f}^{CF}-(A\leftrightarrow B,\> a\leftrightarrow b),\end{split}\label{eq:new-Q}
\end{align}
so that the original action may be written as
\begin{align}
     \begin{split}
    \mc L_{\rm YM}=\> H_I^{a,\alpha}\square \tilde H^{a,\alpha I}- \sqrt 2 g f^{\alpha\beta\gamma}Q_{abc}^{ABC} H^{a,\alpha}_A H^{b,\beta}_B  \tilde H^{c,\gamma}_C,\end{split}\label{eq:yang-mills1}
\end{align}
where the absence of a factor of $2$ on the interaction term accounts for the antisymmetrization in Eq.~(\ref{eq:new-Q}). Now we can directly double copy the action. We introduce fields $W,X,Y,Z$, each carrying a pair of labels $i,j$, related to the original ones schematically by
\begin{align}\begin{split}
   H_I^{i}\otimes H_J^j &\to X_{IJ}^{i,j},\quad\quad\quad
    H_I^{i}\otimes \tilde H_J^j \to Y_{IJ}^{i,j},\\
     \tilde H_I^{i}\otimes H_J^j &\to Z_{IJ}^{i,j},\quad\quad\quad
      \tilde H_I^{i}\otimes \tilde H_J^j \to W_{IJ}^{i,j}.\end{split}
\end{align}
The double copy Lagrangian is then
\begin{align}\begin{split}
    \mc L_{\rm gravity}= &X_{A\bar A}^{a\bar a}\square W^{a\bar a A\bar A}+Y_{A\bar A}^{a\bar a}\square Z^{a\bar a A\bar A}+\kappa Q^{ABC}_{abc} Q^{\bar A\bar B\bar C}_{\bar a\bar b\bar c} (X^{a\bar a}_{A\bar A}X^{b\bar b}_{B\bar B}W^{c\bar c}_{C\bar C}-2X^{a\bar a}_{A\bar A}Y^{b\bar c}_{B\bar C}Z^{c\bar b}_{C\bar B}).\end{split}\label{eq:gravity1}
\end{align}
At tree level, the numerators generated by (\ref{eq:gravity1}) are products of the numerators generated by the two Yang-Mills copies. Via the double copy~\cite{Bern:2010yg,Bjerrum-Bohr:2010pnr}, its tree-level amplitudes must agree with those of gravity coupled to a dilaton and two-form field~\cite{Bern:2019prr}. The external states of (\ref{eq:gravity1}) have polarizations $\varepsilon_{\mu}\bar\varepsilon_{\nu}$, whose symmetric traceless part is identified with the graviton. At tree level, the dilaton and two-form decouple from amplitudes with only external graviton states, so this Lagrangian's all-graviton tree-level amplitudes coincide with those of pure gravity.

We see that Eqs.~(\ref{eq:yang-mills1}) and (\ref{eq:gravity1}) satisfy a schematic relationship $\mc L_{\rm gravity}\sim \mc L_{\rm YM}^2$, which was what we wanted. We note that the action (\ref{eq:gravity1}) is one-loop exact, just as our Yang-Mills actions were. We also see that in the new gravity action, the left unbarred indices never contract with the right barred indices, consistent with the observations of \cite{Siegel:1993xq,Bern:1999ji,Hohm:2011dz,Cheung:2016say}. One can therefore manifest a ``twofold Lorentz symmetry'' of this theory by extending it to a doubled spacetime, by following the procedure of \cite{Cheung:2016say}.

\section{Diffeomorphism Symmetry}
\label{sec:diff}

\subsection{MHV Lagrangian}
\label{sec:kinematic-lie-groups}

It is interesting to study the Lie group associated to our kinematic Lie algebras. For concreteness, we begin by considering the MHV Lagrangian of Section \ref{sec:mhv-example}. Throughout this section we work on $\R^{1,d-1}$ spacetime with $d\geq 2$.

We recall that the MHV action depends on two adjoint vector fields, $H^a_\mu$ and $\tilde H^a_\mu$, and takes the form
\begin{align}
    S_{\rm MHV}=\int\dd^d x\>\left( H^{a\mu}\square \tilde H^{a}_\mu-2\sqrt 2 gf^{abc} (\partial_\mu H^{a\nu})H^{b\mu}\tilde H^{c}_\nu\right).\label{eq:mhv-action}
\end{align}
The cotangent algebra defined in Section~\ref{sec:cotangent} extends to the full space of color-stripped field configurations as
\begin{align}
    \langle H_1,\tilde H_2\rangle&=\int \dd^d x\> H_1^\mu\,\tilde H_{2\mu},\\
    [H_1,H_2]^\mu&=H_1\cdot \partial H_2^\mu-H_2\cdot \partial H_1^\mu,\\
    [H_1, \tilde{H}_2]_\mu&=\left(H_1 \cdot \partial\right) \tilde{H}_{2 \mu}+\left(\partial \cdot H_1\right) \tilde{H}_{2 \mu}+\tilde{H}_{2 \nu} \partial_\mu H_1^\nu,\\
    [\tilde H_1,\tilde H_2]&=0,
\end{align}
where overall scalings have been omitted.\footnote{Note that this inner product is only well-defined on fields with appropriate decay conditions at infinity.} We can therefore rewrite the action as
\begin{align}
    S_{\rm MHV}=\langle H^a,\square \tilde H^{a}\rangle+\sqrt 2 gf^{abc} \langle{[H^a,H^b],\tilde H^c}\rangle.
\end{align}
From this we see that a vector field $K$ generates a transformation that can be written in terms of the Lie derivative $\mc L$ as
\begin{align}
    \delta H=[K,H]=\mc L_K H&&\delta \tilde H=[K,\tilde H]=\mc L_K \tilde H.
\end{align}
Via the Jacobi identity, we find that the interaction term is invariant under these transformations, which correspond to infinitesimal diffeomorphisms where $H$ transforms like a vector field and $\tilde H$ transforms like a one-form density. We conclude that the interaction term of the Lagrangian is invariant under all orientation-preserving spacetime diffeomorphisms, since any orientation-preserving diffeomorphism of $\R^d$ is the flow of some time-dependent vector field $K$~\cite{Banyaga1997,Hirsch1976}.\footnote{Note that here we are only interested in the connected group generated by the cotangent algebra, which is not generally the full symmetry group of the interaction term. For example, the interaction term is also invariant under orientation-reversing diffeomorphisms.} This symmetry is also evident immediately from the form of (\ref{eq:mhv-action}), since the interaction term does not depend on the metric.

A dual field $\tilde K$ generates the transformation
\begin{align}
    \delta H=0&&\delta\tilde H=-\mc L_H\tilde K.
\end{align}
This transformation generates the abelian group $\Omega^1$ of one-form densities with addition. We can conclude that the continuous symmetry group generated by the cotangent algebra is what is known as the \textit{cotangent group} $T^*(\text{Diff}^+(\R^d))$ of the group of orientation-preserving diffeomorphisms, defined by
\begin{align}
    T^*(\text{Diff}^+(\R^d))=\text{Diff}^+(\R^d)\ltimes_{\varphi} \Omega^1\qq{with}\varphi_f(\omega)=(f^{-1})^*\omega,\label{eq:mhv-sym-group}
\end{align}
where $(f^{-1})^*\omega$ is the pullback of the 1-form density $\omega$ under the diffeomorphism $f^{-1}$. From this computation, we note some key differences compared to the story of more typical symmetries:
\begin{itemize}
    \item The cotangent algebra is defined in terms of the BCJ numerators, but the scattering amplitude is constructed by a sum over numerators weighted by factors of the propagators. We therefore should not expect all of the transformations generated by the kinematic algebra to literally correspond to symmetries of the action. We will instead find that they generate symmetries of the interaction term, most of which are broken by the kinetic term. This ``symmetry-breaking'' picture was previously suggested in the conclusion of \cite{Chen:2019ywi}.
    \item The generators of the algebra are vectors and therefore transform nontrivially under spacetime isometries. Therefore if the theory has any leftover internal symmetries generated by the kinematic algebra that weren't broken by the kinetic term, this would be in apparent violation of the Coleman-Mandula theorem~\cite{Coleman:1967ad,Haag:1974qh}, which argues that internal symmetries cannot mix with spacetime symmetries. However, in line with a possibility pointed out by \cite{Borsten:2021gyl}, our theory circumvents this due to the fact that our kinetic term is not positive-definite and therefore our theory is non-unitary, so the Coleman-Mandula theorem does not apply on the full auxiliary field space. We will show shortly that the leftover internal symmetries shift physical gluon
    states only by unphysical modes, so they are not true symmetries of the $S$-matrix.
    \item This Lagrangian has a global color symmetry with no gauge redundancy, so the color Noether current is a Lorentz-covariant conserved operator. The Weinberg-Witten theorem~\cite{Weinberg:1980kq} would therefore forbid the existence of charged massless particles of helicity greater than $1/2$, which contradicts what we find in our theory. As with the Coleman-Mandula theorem, this is evaded because our theory is non-unitary on the full auxiliary field space. 
    \item Because the cotangent Lie algebra is infinite-dimensional, it may contain elements that do not exponentiate to any well-defined symmetry transformation. In our case, this can happen when $K$ is not a complete vector field.
\end{itemize}
Continuing on, the kinetic term in the Lagrangian breaks the group (\ref{eq:mhv-sym-group}) down to a much smaller subgroup, which we now compute. For any vector field $K$, the identity $\square (\mc L_K H)-\mc L_K(\square H)=0$ holds for all $H$ if and only if $K$ is a Killing field. Therefore the orientation-preserving diffeomorphism symmetries preserved by the kinetic term are exactly the proper Poincaré group. For one-form densities, the kinetic term is invariant under $\delta \tilde H=-\mc L_H \tilde K$ if and only if $\tilde K$ is a constant field. Each constant field can be associated to a translation generator valued in $\R^d$, so we conclude that the leftover symmetry is $\mc P\ltimes_\varphi \R^d$. This is a nontrivial mixing of the group of spacetime symmetries with an internal symmetry, which, as discussed above, is not inconsistent with the Coleman-Mandula theorem due to the non-unitarity of this theory. We can check that on transverse plane wave states $H=\varepsilon e^{ip\cdot x}$ the leftover $\R^d$ transformations act as
\begin{align}
    \delta H_\mu=0&&\delta \tilde{H}_\mu=-i p_\mu (\tilde{K} \cdot \varepsilon) e^{i p \cdot x}
\end{align}
so a transverse gluon is mapped to a combination of a longitudinal mode of $A=(H+\tilde H)/\sqrt2$ and a longitudinal mode of the auxiliary field $B=(H-\tilde H)/\sqrt2$. These transformations therefore do not preserve the space of physical states and do not act as symmetries of the physical S-matrix; they are only symmetries of the auxiliary field space, where the theory is non-unitary.

As a final note, when considering scattering amplitudes, we are not necessarily interested in the space of completely general field configurations, but rather only care about transversely-polarized plane waves, which make up the entire Hilbert space of gluon states in the tree-level theory. Such states correspond to divergence-free vector fields. The Lie bracket of any two divergence-free vector fields is divergence-free, so the divergence-free vector fields form a subalgebra of $(\mathfrak A_{\rm MHV},[,])$. When exponentiated, these correspond to volume-preserving diffeomorphisms on spacetime~\cite{Arnold1966,EbinMarsden1970}.

\subsection{\texorpdfstring{N$^k$MHV}{NkMHV} Lagrangian}
\label{sec:nkmhv-vpd}

In Section~\ref{sec:kinematic-lie-groups} we saw that the cotangent algebra of the MHV-sector Lagrangian is the cotangent algebra of vector fields on spacetime, and that, within its vector-field part $\mathfrak A_{\rm MHV}$, the physical states generate a subalgebra of the divergence-free vector fields, which exponentiate to volume-preserving diffeomorphisms. The N$^k$MHV algebra admits the same interpretation, now on the enlarged space $\R^{(2k+1)d}$ with real coordinates $y_0,\ldots,y_{2k}$.

The unconjugated product on $\mathfrak A_h$ is the standard pre-Lie product of vector fields, $u\star v=-2(v\cdot\partial)u$, where $\partial$ now runs over all $(2k+1)d$ coordinates of the enlarged space. Its commutator is therefore the ordinary Lie bracket of vector fields on $\R^{(2k+1)d}$, and the conjugated bracket
\begin{align}
    [u,v]_\Lambda=\Lambda\big[\Lambda^{-1} u,\Lambda^{-1} v\big]\label{eq:conj-bracket}
\end{align}
is isomorphic to it via $\Lambda$. Therefore the kinematic Lie algebra is embedded within the algebra of vector fields on $\R^{(2k+1)d}$. However, our algebra only consists of vector fields that are polynomials in the coordinates $y_1,\ldots, y_{2k}$, so it is not the entire algebra.

We can now attempt to describe the group generated by the kinematic algebra, though we will find that the description is not nearly as nice as it was for the MHV case. As before, we generalize to arbitrary field configurations of the form $f(y_0)p(y_1,\ldots,y_{2k})\,\partial/\partial z_r^\mu$, where $f$ is an arbitrary function and $p$ is a polynomial. Many of the field configurations in this space are not complete vector fields and therefore do not generate well-defined symmetry transformations. We do not attempt to classify the complete ones, but they include all fields of the form
\begin{align}
    f(y_0)\,p(y_1,\ldots,\hat y_j,\ldots,y_{2k})\,(a^\mu+b^\mu{}_\nu y_j^\nu)\pdv{y_j^\mu},\qquad 1\leq j\leq 2k,
\end{align}
where $f$ is an arbitrary function, $a^\mu$ and $b^\mu{}_\nu$ are arbitrary constants, and $p$ is a polynomial that does not depend on $y_j$, as well as all fields of the form $p(y_1,\ldots,y_{2k})\,v^\mu(y_0)\,\partial/\partial y_0^\mu$, where $v$ is a complete vector field on the original spacetime. Complete vector fields do not close under addition, and generate a complicated group that is difficult to characterize; however, it contains all orientation-preserving diffeomorphisms of the original spacetime, as well as all orientation-preserving affine transformations of the extended spacetime.

Only a subgroup of these preserves the kinetic term. First, we must classify the vector fields $K$ for which $[\square_0,\mc L_K]H=0$ for every vector field $H$, where $\square_0=\partial^2/\partial x^\mu\partial x_\mu$ is the d'Alembertian of the original spacetime, acting on each component of $H$. This holds if and only if $K$ has the form
\begin{align}
    K=\omega^\mu{}_\nu\, y_0^\nu\pdv{y_0^\mu}+f(y_1,\ldots,y_{2k}),
\end{align}
where $\omega_{\mu\nu}=-\omega_{\nu\mu}$ is a generator of the Lorentz group acting on the original ($y_0$) spacetime, and $f$ is any polynomial vector field on the extended space whose components do not depend on $y_0$. Second, our states consist only of fields which are polynomials in the auxiliary coordinates $y_1,\ldots,y_{2k}$, and therefore the symmetry group should be restricted to diffeomorphisms that preserve this space. This forces the components of $f$ along the original spacetime to be constant, since translating $y_0$ by a non-constant polynomial in the auxiliary coordinates maps a plane wave $e^{p\cdot y_0}$ to a non-polynomial function of those coordinates. Finally, just as in the MHV case, the kinetic term is invariant under $\delta\tilde H=-\mc L_H\tilde K$ if and only if the dual field $\tilde K$ does not depend on $y_0$. These restrictions reduce us to the group
\begin{align}
    (\mc P\times G)\ltimes_\varphi \Omega^1_0,
\end{align}
which consists of proper Poincaré transformations $\mc P$ of the original spacetime, and the abelian group $\Omega^1_0$ of dual fields that are constant along the original spacetime. $G$ is the group of polynomial automorphisms $\psi:\R^{2kd}\to\R^{2kd}$ of the auxiliary space, meaning that $\psi$ and $\psi^{-1}$ are both polynomial in the coordinates, that lie in the identity component and whose pushforward maps the space of field configurations of the theory onto itself. At $k=0$, $G$ is trivial, and the symmetries reduce to the group $\mc P\ltimes_\varphi\R^d$ of Section~\ref{sec:kinematic-lie-groups}. Unfortunately, we have not found a way to simplify the Lagrangian using this symmetry.

The caveats discussed in Section~\ref{sec:kinematic-lie-groups} apply here as well. Our Lie-algebra generators carry Lorentz indices, and the theory contains fields with arbitrarily high spin that carry a Lorentz-covariant current. These would typically violate Coleman-Mandula and Weinberg-Witten respectively, but this is circumvented by the fact the theory is non-unitary.

Lastly, we can ask which subalgebra is relevant for scattering of physical gluon states. In the MHV sector this was immediate: the transverse plane waves $\varepsilon e^{ip\cdot x}$ are divergence-free vector fields on spacetime, and divergence-free vector fields are closed under the Lie bracket, so we concluded that the algebra generated by physical vector field states is related to a subalgebra of the algebra of divergence-free vector fields. In the present case the bracket (\ref{eq:conj-bracket}) acts not on the gluon states $\xi_i$ themselves, but on $(1+\Pi)\xi_i$, which have components along the auxiliary directions and depend on the auxiliary coordinates. However, the image of $(1+\Pi)$ may be written schematically as a linear combination of vector fields of the form
\begin{align}
    V=e^{p\cdot z_0}\,(b_1\cdot z_{\lambda_1})\cdots(b_j\cdot z_{\lambda_j})\,b_0^\mu\pdv{z^\mu_{\lambda_0}},
\end{align}
for various $\lambda_0,\ldots,\lambda_j$, where each of the vectors $b_0,\ldots,b_j$ is either $\varepsilon$ or $p$, and exactly one of them is $\varepsilon$. In terms of this we compute
\begin{align}
    \partial\cdot V=\frac{\partial V^\mu}{\partial z_{\lambda_0}^\mu}= e^{p\cdot z_0}\Big[\delta_{\lambda_0,0}\,(p\cdot b_0)\prod_{l}(b_l\cdot z_{\lambda_l})+\sum_{l}\delta_{\lambda_0,\lambda_l}\,(b_l\cdot b_0)\prod_{l'\neq l}(b_{l'}\cdot z_{\lambda_{l'}})\Big].
\end{align}
Every contraction appearing here is of the form $p\cdot\varepsilon$ or $p\cdot p$, since the $b_l$ contain only a single $\varepsilon$ among them. Both vanish for on-shell, transverse gluons, so $\partial\cdot V=0$, and we conclude that $(1+\Pi)$ maps the physical gluon states to divergence-free vector fields. We conclude that the Lie algebra $(\mathfrak A_h,[,])$ when restricted to physical scattering states becomes a subalgebra of the infinitesimal volume-preserving diffeomorphisms of $\R^{(2k+1)d}$. The full cotangent algebra $\mathfrak B$ remains the cotangent extension of all of $\mathfrak A_h$: the dual components of nested brackets of the physical states $\eta_i$ of Eq.~(\ref{eq:A-xi}) are general one-form densities and satisfy no divergence condition.

\section{Discussion}
\label{sec:discussion}

We have constructed two distinct closed-form manifestly BCJ Lagrangians.
\begin{enumerate}
    \item We constructed a Lagrangian that can describe scattering of $n$ particles using $2n-2$ fields and one auxiliary dimension, or by using $2^{n+1}-n(n+1)-2$ fields and no auxiliary dimensions. This Lagrangian requires infinitely many fields to describe N$^k$MHV sector scattering for any $k\geq 0$.
    \item We constructed a Lagrangian that can describe scattering in the N$^k$MHV sector using two vector fields and $2kd$ auxiliary directions, or by using the number of tensor fields given in Section~\ref{sec:nkmhv-lagrangian}, each with rank at most $k+1$, and no auxiliary directions.
\end{enumerate}

The counts of field species and number of field components in our theories are compared in Table~\ref{tab:field-counts}.
\begin{table}[H]
\centering
\begin{tabular}{c|c|cc|cc|cc}
 & & \multicolumn{2}{c|}{Sec.~\ref{sec:lagrangian-construction} ($q$ direction)} & \multicolumn{2}{c|}{Sec.~\ref{sec:lagrangian-construction} ($X$-fields)} & \multicolumn{2}{c}{Sec.~\ref{sec:nkmhv}} \\
$n$ & $k$ & fields & components & fields & components & fields & components \\
\hline
4  & 0 & 6  & 1208      & 10   & 112      & 2   & 8    \\
5  & 0 & 8  & 6208      & 32   & 1016     & 2   & 8    \\
6  & 1 & 10 & 31208     & 84   & 7584     & 12  & 120  \\
7  & 1 & 12 & 156208    & 198  & 50664    & 12  & 120  \\
8  & 2 & 14 & 781208    & 438  & 315216   & 40  & 856  \\
9  & 2 & 16 & 3906208   & 932  & 1867352  & 40  & 856  \\
10 & 3 & 18 & 19531208  & 1936 & 10676608 & 106 & 4456 \\
\end{tabular}
\caption{Number of fields and real field components (per adjoint index) needed to describe $n$-point scattering in $d=4$, for the Lagrangian (\ref{eq:shuffle-lagrangian}) of Section~\ref{sec:lagrangian-construction} and (\ref{eq:NkMHV-Lagrangian}) of Section~\ref{sec:nkmhv}. For the Section~\ref{sec:lagrangian-construction} Lagrangian we give one count using the $q$-vector formalism, and one in the real-space $X$-field formalism of Section~\ref{sec:shuffle-lagrangian}. The counts for the N$^k$MHV Lagrangian rely on the gauge choice described at the beginning of Section~\ref{sec:nkmhv}.}
\label{tab:field-counts}
\end{table}

We see that while the Section~\ref{sec:lagrangian-construction} Lagrangian is organized in a way that uses fewer field species than the Section~\ref{sec:nkmhv} Lagrangian for $n=6$ and $n>7$, the Section~\ref{sec:nkmhv}  Lagrangian is far more optimized in terms of the total number of field components.

In the representation of the N$^k$MHV Lagrangian that uses two vector fields and $2kd$ auxiliary directions, the interaction term of this Lagrangian is invariant under a diffeomorphism group that can be identified with a subgroup of the diffeomorphisms of the extended spacetime. Furthermore, we have shown that within the vector field algebra $\mathfrak A_h$, the images $(1+\Pi)\xi_i$ of physical gluon states generate an algebra that can be identified with a subalgebra of the volume-preserving diffeomorphisms of this extended space. This takes the pre-existing understanding that the MHV sector kinematic algebra is a subalgebra of the volume-preserving diffeomorphisms on spacetime, and provides a generalized interpretation that holds for all helicity sectors.

When written in real space, both of our constructions become quite complex to write down. This makes it difficult to understand the symmetries and dynamics of the theories. A logical next step would be to identify steps made in this construction that could be altered to produce a simpler final result. The BCJ Lagrangian is not unique, and there are three main steps in our pipeline where ad-hoc choices were made:
\begin{enumerate}
    \item Our choice of numerator, and the choice of $P$ operator. We chose the increasing-tree numerators as a starting point because they allowed for the natural Lie-algebraic interpretation provided in Section~\ref{sec:tree-algebra}. However, the space of all BCJ numerators is large and not very well understood; there may exist a different set of numerators that is more optimal for a Lagrangian construction.
    \item Given a choice of numerators, there exist multiple non-isomorphic kinematic algebras that can produce them. Indeed, it is always possible to adjoin a ``trivial'' ideal to the algebra that sits in the kernel of the map $\expval{\cdot,\xi_n}$, and therefore gives no contribution to the numerators. This means one could potentially add or remove ``dummy'' fields that do not alter the numerators, but still enable some simplification of the resulting Lagrangian.
    \item Given a kinematic algebra, there are many different ways to identify elements of the algebra with the physical fields. This amounts to a field redefinition freedom; it is possible that there exists some field redefinition that does not alter our numerators nor the kinematic algebra, but still manages to simplify the resulting expressions.
\end{enumerate}

In our current approach, we first construct an explicit recursive formula for BCJ pre-numerators. We then impose crossing symmetry by introducing dual fields $\tilde H$ which effectively compute an average of the pre-numerators over choices of the ``root'' gluon. One possible simplification of our construction would be to implement this averaging procedure more naturally into the recursive form of the numerators, without introducing any additional fields. However, we notice that ``dual field pairs'' $H,\tilde H$ are present in all other explicit constructions written down so far \cite{Bern:2010yg,Ben-Shahar:2022ixa}, including in the original Chalmers-Siegel action for self-dual Yang-Mills theory \cite{Chalmers:1996rq,Parkes:1992rz,Bardeen:1995gk,Cangemi:1996rx}. From Eq.~(\ref{eq:mass-dim}), these fields are demanded to an extent by dimensional analysis. This may be a clue that these dual ``field pairs'' are a necessary element of this problem, and perhaps crossing symmetry cannot be restored without their use. However, we do not have a more precise statement nor a proof of this claim. Furthermore, it could be extremely valuable to find an alternate derivation of our Lagrangians at the level of fields. In our current approach, equivalence to Yang-Mills is not manifest, and is only a consequence of the fact that our Lagrangians produce BCJ numerators. A key insight would be to find a way to argue that our Lagrangian is equivalent to Yang-Mills on-shell at tree level purely using manipulations of the fields, rather than explicitly comparing the amplitudes produced by each.

Further work can be done to study the off-shell version of this problem. Off-shell Yang-Mills amplitudes are gauge-dependent, and our Lagrangian is inequivalent to off-shell Yang-Mills amplitudes in Feynman gauge. This is guaranteed by the fact that the off-shell five-point BCJ numerator is nonlocal (i.e.\ contains factors of $1/p^2$) in Feynman gauge \cite{Frost:2020eoa}, while all numerators that our Lagrangian produces are local. However, we do not know whether our Lagrangian reproduces the off-shell amplitudes of Yang-Mills theory in some other gauge. Further work could be done to attempt to construct such a gauge.

Another avenue for further research would be to think in more depth about whether an infinite tower of fields with arbitrarily high rank is truly a necessary component of a manifestly BCJ Lagrangian formulation. One generically expects BCJ half-ladder numerators to include terms proportional to $\prod_{i=1}^{\lfloor n/2\rfloor}(\varepsilon_i\cdot \varepsilon_{n-i+1})$, which, in a cubic Lagrangian whose Feynman rules carry each $\varepsilon_i\cdot\varepsilon_j$ contraction through the Lorentz indices of the fields, requires that the theory contains a tensor field of rank at least $n/2$. Under the assumptions of locality and crossing symmetry of the numerators, it was argued in~\cite{Ben-Shahar:2022ixa}, building on~\cite{Chen:2021chy}, that a six-point structure with three $\varepsilon\cdot\varepsilon$ contractions is unavoidable, so that such Lagrangians need fields of rank at least three to describe polarization-power-three scattering. Whether analogous lower bounds hold at all multiplicities is unknown to our knowledge. Therefore one naively expects that for a Lagrangian that generates BCJ numerators at arbitrarily large $n$, arbitrarily large tensor fields should be necessary. Imposing the absence of such terms as a constraint from the start could restrict the space of potential Lagrangians, potentially allowing one to find an action principle with only finitely many terms.

\section*{Acknowledgements}
The author thanks Zvi Bern for many helpful discussions. The author is also grateful to the Mani L. Bhaumik Institute for Theoretical Physics for support. Claude Opus 5.5 was used in the final stages of the draft only to check for correctness, assist with literature review, and generate TikZ figures. This material is based upon work supported by the National Science Foundation Graduate Research Fellowship under Grant No. DGE-2444110.

\appendix

\section{Example Calculations}
\label{app:examples}

In this appendix, we work through some explicit calculations using the algebras and Lagrangians described in Sections \ref{sec:shuffle-algebra}, \ref{sec:shuffle-lagrangian}, \ref{sec:nkmhv-algebra}, and \ref{sec:nkmhv-lagrangian}. These serve as consistency checks of the algebraic constructions and Lagrangians of the main text: each computation reproduces the symmetric numerators derived in Sections~\ref{sec:lagrangian-construction} and~\ref{sec:nkmhv}, and therefore computes the Yang-Mills amplitude via Eq.~(\ref{eq:crossing-decomp}). Throughout this appendix, symmetrizations and antisymmetrizations of indices are normalized as \ $X_{[\mu\nu]}=\frac12(X_{\mu\nu}-X_{\nu\mu})$ and $X_{(\mu_1\mu_2\mu_3)}=\frac16\sum_{\sigma\in S_3}X_{\mu_{\sigma_1}\mu_{\sigma_2}\mu_{\sigma_3}}$.

\subsection{Shuffle Algebra}

We first compute the four-point symmetric numerator in the shuffle algebra of Section~\ref{sec:shuffle-algebra}, at $n=4$. Using that $u\star v=0$ whenever $|u|+|v|>6$, and that only words of the form $v\,qqq$ survive the final pairing against $\xi_4$, in the calculation below we will preemptively drop all components of $\Lambda^{-1}\xi_2$ and $\Lambda^{-1}\xi_3$ that cannot contribute to the final value. We find
\begin{align}\label{eq:4pt-step3}\begin{split}
\xi_1\star_\Lambda\xi_2\star_\Lambda\xi_3
&=\Lambda\Big[\big(\Lambda^{-1}\xi_1\star\Lambda^{-1}\xi_2\big)\star\Lambda^{-1}\xi_3\Big]\\
&=\Lambda\Big[\big(-p_1\varepsilon_1 q-p_1\varepsilon_1(q\shuffle p_1)+\varepsilon_1 q
+\varepsilon_1(q\shuffle p_1)+\varepsilon_1(q\shuffle p_1p_1)\big)\\
&\qquad\star\big(-p_2\varepsilon_2 q+\varepsilon_2 q+\varepsilon_2(q\shuffle p_2)\big)
\star\big(\varepsilon_3 q\big)\Big]\\
&=-\Lambda\Big[\Big(4(\varepsilon_1\cdot p_2)\,p_1\varepsilon_2qq
-4(p_1\cdot\varepsilon_2)\,p_1\varepsilon_1qq\\
&\qquad-4(p_1\cdot p_2)\,\varepsilon_1\varepsilon_2qq
-2(p_1\cdot p_2)\,\varepsilon_1q\varepsilon_2q\\
&\qquad+4(p_1\cdot\varepsilon_2)\,\varepsilon_1\big[qq+qq\shuffle(p_1+p_2)\big]\\
&\qquad-2(\varepsilon_1\cdot\varepsilon_2)\,p_1\big[qq+q(q\shuffle p_1)+q(q\shuffle p_2)+2p_2qq\big]\Big)
\star\big(\varepsilon_3 q\big)\Big]\\
&=-\Lambda\Big[8\big((\varepsilon_1\cdot\varepsilon_2)(p_1\cdot\varepsilon_3)
+2(\varepsilon_1\cdot\varepsilon_2)(p_2\cdot\varepsilon_3)\\
&\qquad\qquad+(\varepsilon_1\cdot\varepsilon_3)(p_1\cdot\varepsilon_2)
-(\varepsilon_1\cdot p_2)(\varepsilon_2\cdot\varepsilon_3)\big)\,p_1qqq\\
&\qquad+12\big((p_1\cdot p_2)(\varepsilon_2\cdot\varepsilon_3)
-2(p_1\cdot\varepsilon_2)(p_1\cdot\varepsilon_3)
-2(p_1\cdot\varepsilon_2)(p_2\cdot\varepsilon_3)\big)\,\varepsilon_1qqq\Big].
\end{split}\end{align}
In the last step we have kept only the words of the form $v\,qqq$, since $\Omega$ annihilates every other rank-four word. We can now compute
\begin{align}\begin{split}
\langle\xi_1\star_\Lambda\xi_2\star_\Lambda\xi_3,\xi_4\rangle
&=-\frac{2}{3}\big[(\varepsilon_1\cdot\varepsilon_2)(p_1\cdot\varepsilon_3)
+2(\varepsilon_1\cdot\varepsilon_2)(p_2\cdot\varepsilon_3)\\
&\qquad\quad+(\varepsilon_1\cdot\varepsilon_3)(p_1\cdot\varepsilon_2)
-(\varepsilon_1\cdot p_2)(\varepsilon_2\cdot\varepsilon_3)\big](p_1\cdot\varepsilon_4)\\
&\quad-\big[(p_1\cdot p_2)(\varepsilon_2\cdot\varepsilon_3)
-2(p_1\cdot\varepsilon_2)(p_1\cdot\varepsilon_3)
-2(p_1\cdot\varepsilon_2)(p_2\cdot\varepsilon_3)\big](\varepsilon_1\cdot\varepsilon_4)\\
&=2\tilde {\mc N}_u(1234),
\end{split}\end{align}
in agreement with Eq.~(\ref{eq:final-result}).

\subsection{\texorpdfstring{$n$}{n}-Point Lagrangian}
\label{app:shuffle-lagrangian}

In this section we compute the four-gluon amplitude directly from the Feynman rules of the Lagrangian (\ref{eq:shuffle-lagrangian}), in the form before the field redefinition, so that the external gluons are linear combinations of the fields $H^{(1)}$ and $\tilde H^{(1)}$. We use the Feynman rules of Section~\ref{sec:cotangent}, and for notational convenience define a tensor
\begin{align}
    J^{\mu \nu}{}_\rho=2 p_1^\nu \delta_\rho^\mu-2 p_2^\mu \delta_\rho^\nu+\eta^{\mu \nu}\left(p_2-p_1\right)_\rho .
\end{align}
Five interaction vertices appear in four-point tree-level diagrams whose external states are $H^{(1)}$ and $\tilde H^{(1)}$ fields:
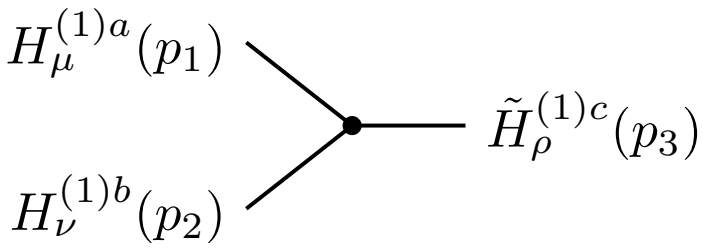
\begin{equation}
    \cubicvertex{H^{(1)a}_\mu(p_1)}{H^{(1)b}_\nu(p_2)}{\tilde H^{(1)c}_{\rho}(p_3)}{bline}{bline}{bline}
    =2\sqrt2\, g f^{abc}\,\frac13 J^{\mu \nu}{}_{\rho},\label{eq:shuffle-vtx0}
\end{equation}
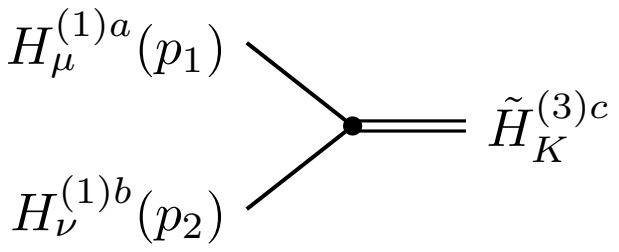
\begin{equation}
    \cubicvertex{H^{(1)a}_\mu(p_1)}{H^{(1)b}_\nu(p_2)}{\tilde H^{(3)c}_{K}}{bline}{bline}{hline}
    =2\sqrt2\, g f^{abc} J^{\mu \nu}{}_{K_1}\, q_{K_2} q_{K_3},\label{eq:shuffle-vtx1}
\end{equation}
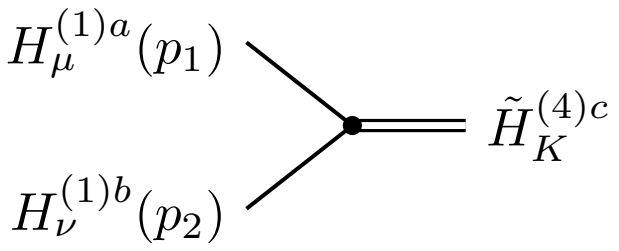
\begin{equation}
    \cubicvertex{H^{(1)a}_\mu(p_1)}{H^{(1)b}_\nu(p_2)}{\tilde H^{(4)c}_{K}}{bline}{bline}{hline}
    =2\sqrt2\, g f^{abc}\left[\begin{aligned}
    &3J^{\mu \nu}{}_{K_1}(p_1 + p_2)_{(K_2} q_{K_3} q_{K_4)}\\
    &-(p_1+p_2)_{K_1} J^{\mu \nu}{}_{K_2} q_{K_3} q_{K_4} \\
    &-\left(p_1 \cdot p_2\right)\big(4 \delta_{[K_1}^\mu \delta_{K_2]}^\nu q_{K_3}\\
    &\qquad+2\delta_{[K_1}^\mu \delta_{K_3]}^\nu q_{K_2} \big)q_{K_4}
    \end{aligned}\right],\label{eq:shuffle-vtx2}
\end{equation}
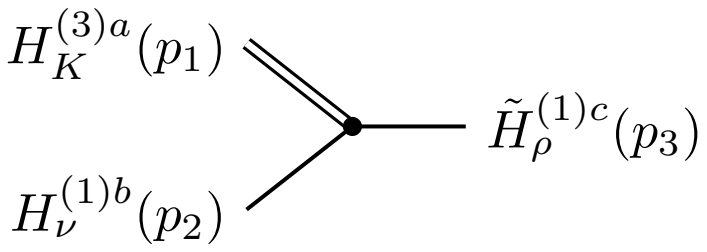
\begin{equation}
    \cubicvertex{H^{(3)a}_{K}(p_1)}{H^{(1)b}_\nu(p_2)}{\tilde H^{(1)c}_\rho(p_3)}{hline}{bline}{bline}
    =2\sqrt2\, g f^{a b c}\left[\begin{aligned}
    &\frac{1}{3} \delta_{K_1}^\rho\big(\delta_{K_2}^\nu q_{K_3}+q_{K_2}\delta_{K_3}^\nu\big)\\
    &+\frac{1}{36}\left(8 p_3^\nu \delta_{K_1}^\rho-2 p_2^\rho \delta_{K_1}^\nu-\eta^{\nu \rho} p_{2 K_1}\right)\\
    &\qquad\times q_{K_2} q_{K_3}
    \end{aligned}\right],\label{eq:shuffle-vtx3}
\end{equation}
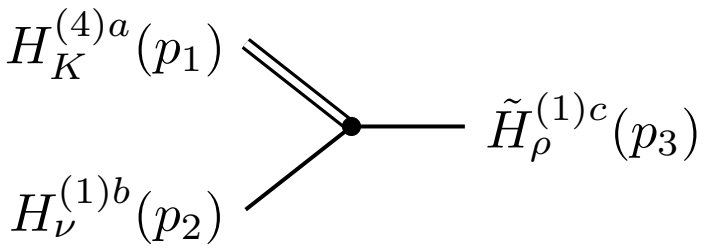
\begin{equation}
    \cubicvertex{H^{(4)a}_{K}(p_1)}{H^{(1)b}_\nu(p_2)}{\tilde H^{(1)c}_\rho(p_3)}{hline}{bline}{bline}
    =2\sqrt2\, g f^{a b c}\left[\begin{aligned}
    &\frac{1}{12} \delta_{K_1}^\rho\big(\delta_{K_2}^\nu q_{K_3} q_{K_4}+q_{K_2} \delta_{K_3}^\nu q_{K_4}\\
    &\qquad+q_{K_2} q_{K_3} \delta_{K_4}^\nu\big) \\
    &+\frac{1}{18}\left(p_3^\nu \delta_{K_1}^\rho-p_2^\rho \delta_{K_1}^\nu+\eta^{\nu \rho} p_{2 K_1}\right)\\
    &\qquad\times q_{K_2} q_{K_3} q_{K_4}
    \end{aligned}\right].\label{eq:shuffle-vtx4}
\end{equation}
In (\ref{eq:shuffle-vtx3}) and (\ref{eq:shuffle-vtx4}) we have dropped terms that vanish when the $H^{(1)}$ and $\tilde H^{(1)}$ legs carry on-shell transverse gluon states, which is always the case at four points. We now compute the amplitude with external states $H^{(1)}_1,H^{(1)}_2,H^{(1)}_3$ and $\tilde H^{(1)}_4$. Three diagrams contribute to the $s$-channel:
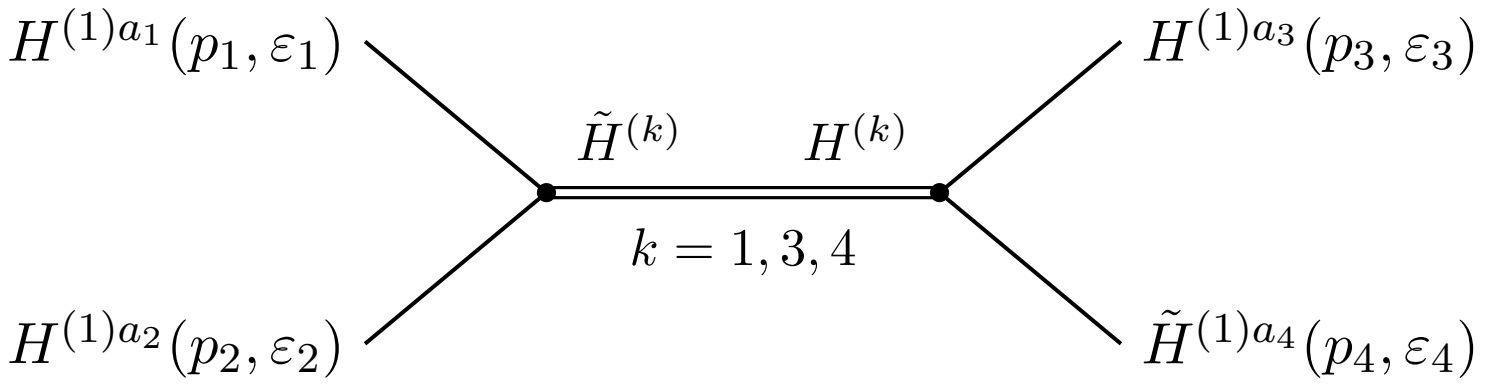
\begin{center}
\begin{tikzpicture}[x=1cm,y=1cm]
  \coordinate (L) at (0,0);
  \coordinate (R) at (2.6,0);
  \draw[bline] (-1.2,1.0) -- (L);
  \draw[bline] (-1.2,-1.0) -- (L);
  \draw[hline] (L) -- (R);
  \draw[bline] (R) -- (3.8,1.0);
  \draw[bline] (R) -- (3.8,-1.0);
  \fill (L) circle (1.8pt);
  \fill (R) circle (1.8pt);
  \node[left]  at (-1.2,1.0)  {$H^{(1)a_1}(p_1,\varepsilon_1)$};
  \node[left]  at (-1.2,-1.0) {$H^{(1)a_2}(p_2,\varepsilon_2)$};
  \node[right] at (3.8,1.0)   {$H^{(1)a_3}(p_3,\varepsilon_3)$};
  \node[right] at (3.8,-1.0)  {$\tilde H^{(1)a_4}(p_4,\varepsilon_4)$};
  \node[above] at (0.55,0.08) {\small $\tilde H^{(k)}$};
  \node[above] at (2.05,0.08) {\small $H^{(k)}$};
  \node[below] at (1.3,-0.1) {\small $k=1,3,4$};
\end{tikzpicture}
\end{center}
Writing $J_{12}^\rho= J^{\mu\nu\rho}\varepsilon_{1\mu}\varepsilon_{2\nu}$, the sum of these three diagrams is
\begin{align}\begin{split}
    iD_s=(2\sqrt2\, g)^2\,\frac{-i\,f^{a_1a_2b}f^{ba_3a_4}}{2p_1\cdot p_2 }\,\frac1{12}\Big(&-3(\varepsilon_3\cdot\varepsilon_4)(p_3\cdot J_{12})+2(p_3\cdot\varepsilon_4)(\varepsilon_3\cdot J_{12})\\
    &+3(p_{12}\cdot\varepsilon_3)(\varepsilon_4\cdot J_{12})-(p_{12}\cdot\varepsilon_4)(\varepsilon_3\cdot J_{12})\\
    &-3(p_1\cdot p_2)\big[(\varepsilon_1 \cdot \varepsilon_4)(\varepsilon_2 \cdot \varepsilon_3)-(\varepsilon_1 \cdot \varepsilon_3)(\varepsilon_2 \cdot \varepsilon_4)\big]\Big).
\end{split}\end{align}
The expression in parentheses times the factor of $\frac1{12}$ is exactly equal to $\frac12\tilde{\mc N}_u([[1,2],3]\,4)$, with $\tilde{\mc N}_u(1234)$ as in Eq.~(\ref{eq:final-result}). The $t$- and $u$-channel diagrams, and the diagrams in which a different external leg is $\tilde H^{(1)}$, can be obtained straightforwardly by relabeling the $s$-channel diagram. Since each external gluon is $A=(H^{(1)}+\tilde H^{(1)})/\sqrt2$ and $D_s$ is invariant under $1\leftrightarrow2$, the full amplitude can then be reconstructed as
\begin{align}
    \mc A_4=\frac18\sum_{\rm relabelings}D_s
    =g^2\sum_{i=1}^{4}\sum_{\Gamma\in\mc G_4}\frac{\mc C(\Gamma_i,i)\,\tilde{\mc N}_u(\Gamma_i,i)}{d_\Gamma},
\end{align}
which is the Yang-Mills amplitude in the form of Eq.~(\ref{eq:crossing-decomp}).

\subsection{\texorpdfstring{N$^k$MHV}{NkMHV} Algebra}
We now repeat the four-point computation in the N$^k$MHV algebra of Section~\ref{sec:nkmhv-algebra}. At four points the polarization power is at most two, so it suffices to take $k=1$. To keep the notation clean we suppress the plane-wave factors $e^{p\cdot y_0}$. Then we may compute
\begin{align}\label{eq:4pt-nkmhv-step3}\begin{split}
\xi_1\star_\Lambda\xi_2\star_\Lambda\xi_3
&=\Lambda\Big[\big(\Lambda^{-1}\xi_1\star\Lambda^{-1}\xi_2\big)\star\Lambda^{-1}\xi_3\Big]\\
&=\Lambda\Big[\big(\varepsilon_1\cdot\partial_{z_0}-(\varepsilon_1\cdot y_1)\,p_1\cdot\partial_{z_1}+(p_1\cdot y_2)\,\varepsilon_1\cdot\partial_{z_2}\big)\\
&\qquad\star\big(\varepsilon_2\cdot\partial_{z_0}-(\varepsilon_2\cdot y_1)\,p_2\cdot\partial_{z_1}\big)
\star\big(\varepsilon_3\cdot\partial_{z_0}\big)\Big]\\
&=\Lambda\Big[-2\Big((p_1\cdot\varepsilon_2)\,\varepsilon_1\cdot\partial_{z_0}
-(p_1\cdot\varepsilon_2)(\varepsilon_1\cdot y_1)\,p_1\cdot\partial_{z_1}
-\frac12(\varepsilon_1\cdot\varepsilon_2)\,p_1\cdot\partial_{z_1}\\
&\qquad+(\varepsilon_1\cdot p_2)(\varepsilon_2\cdot y_1)\,p_1\cdot\partial_{z_1}
+(p_1\cdot\varepsilon_2)(p_1\cdot y_2)\,\varepsilon_1\cdot\partial_{z_2}\\
&\qquad-(p_1\cdot p_2)(\varepsilon_2\cdot y_1)\,\varepsilon_1\cdot\partial_{z_2}\Big)
\star\big(\varepsilon_3\cdot\partial_{z_0}\big)\Big]\\
&=\Lambda\Big[\,4(p_1\cdot\varepsilon_2)\big((p_1+p_2)\cdot\varepsilon_3\big)\,\varepsilon_1\cdot\partial_{z_0}
-2(p_1\cdot p_2)(\varepsilon_2\cdot\varepsilon_3)\,\varepsilon_1\cdot\partial_{z_2}\\
&\qquad-2\big((\varepsilon_1\cdot\varepsilon_2)(p_1\cdot\varepsilon_3)
+(\varepsilon_1\cdot\varepsilon_2)(p_2\cdot\varepsilon_3)\\
&\qquad\qquad+(\varepsilon_1\cdot\varepsilon_3)(p_1\cdot\varepsilon_2)
-(\varepsilon_1\cdot p_2)(\varepsilon_2\cdot\varepsilon_3)\big)\,p_1\cdot\partial_{z_1}\Big].
\end{split}\end{align}
On the remaining terms, $\Lambda$ acts as $(1+\Omega)$. We compute
\begin{align}\begin{split}
\langle\xi_1\star_\Lambda\xi_2\star_\Lambda\xi_3,\xi_4\rangle
&=\big[4(p_1\cdot\varepsilon_2)(p_1\cdot\varepsilon_3)
+4(p_1\cdot\varepsilon_2)(p_2\cdot\varepsilon_3)
-(p_1\cdot p_2)(\varepsilon_2\cdot\varepsilon_3)\big](\varepsilon_1\cdot\varepsilon_4)\\
&=2\tilde {\mc N}_h(1234),
\end{split}\end{align}
in agreement with Eq.~(\ref{eq:Nh-4pt}).

For an example at a higher polarization power, we can compute the six-point numerator restricted to the polarization-power-three sector (equivalently, $k=2$). In this sector, any term containing a contraction $p_i\cdot\varepsilon_j$ can be dropped as soon as it appears, since it can never be completed to a product of three $\varepsilon_i\cdot\varepsilon_j$ contractions; this will immensely simplify the calculation. We find that
\begingroup\allowdisplaybreaks\begin{align}
\xi_1\star_\Lambda\cdots\star_\Lambda\xi_5
&=\Lambda\Big[\big(\big((\Lambda^{-1}\xi_1\star\Lambda^{-1}\xi_2)\star\Lambda^{-1}\xi_3\big)\star\Lambda^{-1}\xi_4\big)\star\Lambda^{-1}\xi_5\Big]\nonumber\\
&=\Lambda\Big[\big(\frac12(p_1\cdot y_2)^2+(p_1\cdot y_4)\big)\,\varepsilon_1\cdot\partial_{z_4}\nonumber\\
&\qquad\star\big(-(\varepsilon_2\cdot y_1)\,p_2\cdot\partial_{z_1}-\big(\frac12(\varepsilon_2\cdot y_1)(p_2\cdot y_2)+(\varepsilon_2\cdot y_3)\big)\,p_2\cdot\partial_{z_3}\big)\nonumber\\
&\qquad\star\big(\varepsilon_3\cdot\partial_{z_0}-(\varepsilon_3\cdot y_1)\,p_3\cdot\partial_{z_1}+(p_3\cdot y_2)\,\varepsilon_3\cdot\partial_{z_2}\big)\nonumber\\
&\qquad\star\big(\varepsilon_4\cdot\partial_{z_0}-(\varepsilon_4\cdot y_1)\,p_4\cdot\partial_{z_1}\big)
\star\big(\varepsilon_5\cdot\partial_{z_0}\big)\Big]\nonumber\\
&=\Lambda\Big[2(p_1\cdot p_2)\big((\varepsilon_2\cdot y_1)(p_1\cdot y_2)+\frac12(\varepsilon_2\cdot y_1)(p_2\cdot y_2)\nonumber\\
&\qquad\qquad+(\varepsilon_2\cdot y_3)\big)\,\varepsilon_1\cdot\partial_{z_4}\nonumber\\
&\qquad\star\big(\varepsilon_3\cdot\partial_{z_0}-(\varepsilon_3\cdot y_1)\,p_3\cdot\partial_{z_1}+(p_3\cdot y_2)\,\varepsilon_3\cdot\partial_{z_2}\big)\nonumber\\
&\qquad\star\big(\varepsilon_4\cdot\partial_{z_0}-(\varepsilon_4\cdot y_1)\,p_4\cdot\partial_{z_1}\big)
\star\big(\varepsilon_5\cdot\partial_{z_0}\big)\Big]\nonumber\\
&=\Lambda\Big[4(p_1\cdot p_2)\Big((\varepsilon_2\cdot y_1)(\varepsilon_3\cdot y_1)\big((p_1+\frac12p_2)\cdot p_3\big)\nonumber\\
&\qquad\qquad-(\varepsilon_2\cdot\varepsilon_3)\big((\frac12p_1+\frac14p_2+\frac34p_3)\cdot y_2\big)\Big)\,\varepsilon_1\cdot\partial_{z_4}\nonumber\\
&\qquad\star\big(\varepsilon_4\cdot\partial_{z_0}-(\varepsilon_4\cdot y_1)\,p_4\cdot\partial_{z_1}\big)
\star\big(\varepsilon_5\cdot\partial_{z_0}\big)\Big]\nonumber\\
&=\Lambda\Big[-2(p_1\cdot p_2)\Big(\big((\varepsilon_2\cdot y_1)(\varepsilon_3\cdot\varepsilon_4)+(\varepsilon_3\cdot y_1)(\varepsilon_2\cdot\varepsilon_4)\big)\big((2p_1+p_2)\cdot p_3\big)\nonumber\\
&\qquad\qquad+(\varepsilon_4\cdot y_1)(\varepsilon_2\cdot\varepsilon_3)\big((2p_1+p_2+3p_3)\cdot p_4\big)\Big)\,\varepsilon_1\cdot\partial_{z_4}\nonumber\\
&\qquad\star\big(\varepsilon_5\cdot\partial_{z_0}\big)\Big]\nonumber\\
&=\Lambda\Big[2(p_1\cdot p_2)\Big(\big((\varepsilon_2\cdot\varepsilon_4)(\varepsilon_3\cdot\varepsilon_5) + (\varepsilon_2\cdot\varepsilon_5)(\varepsilon_3\cdot\varepsilon_4)\big)\big((2p_1+p_2)\cdot p_3\big)\nonumber\\
&\qquad\qquad+(\varepsilon_2\cdot\varepsilon_3)(\varepsilon_4\cdot\varepsilon_5)\big((2p_1+p_2+3p_3)\cdot p_4\big)\Big)\,\varepsilon_1\cdot\partial_{z_4}\Big].\label{eq:6pt-nkmhv-step}
\end{align}\endgroup
In each step we have dropped all terms that do not survive to the final pairing with $\xi_6$. This gives the result
\begin{align}\begin{split}
\langle\xi_1\star_\Lambda\cdots\star_\Lambda\xi_5,\xi_6\rangle\big|_{(3)}
&=\frac23(p_1\cdot p_2)\Big[\big((\varepsilon_2\cdot\varepsilon_4)(\varepsilon_3\cdot\varepsilon_5)+(\varepsilon_2\cdot\varepsilon_5)(\varepsilon_3\cdot\varepsilon_4)\big)\big((2p_1+p_2)\cdot p_3\big)\\
&\qquad+(\varepsilon_2\cdot\varepsilon_3)(\varepsilon_4\cdot\varepsilon_5)\big((2p_1+p_2+3p_3)\cdot p_4\big)\Big](\varepsilon_1\cdot\varepsilon_6)\\
&=2\tilde{\mc N}_h(123456)\big|_{(3)}.
\end{split}\end{align}
where $\tilde{\mc N}_h(123456)\big|_{(3)}$ is the restriction of the six-point symmetric numerator to the polarization-power-three sector.

\subsection{\texorpdfstring{N$^k$MHV}{NkMHV} Lagrangian}
\label{app:nkmhv-lagrangian}

In this subsection we compute the four-gluon amplitude directly from the Feynman rules of the N$^k$MHV Lagrangian (\ref{eq:NkMHV-Lagrangian}) of Section~\ref{sec:nkmhv-lagrangian}. At four points it suffices to take $k=1$, and only the fields $H^{(0)}$, $H^{(1)}$, $H^{(2,1)}$ and their duals propagate. The relevant interaction vertices are
\begin{equation}
    \cubicvertex{H^{(0)a}_\mu(p_1)}{H^{(0)b}_\nu(p_2)}{\tilde H^{(0)c}_{\rho}(p_3)}{bline}{bline}{bline}
    =2\sqrt2\, gf^{abc}\big(p_1^\nu\delta^\mu_\rho-p_2^\mu\delta^\nu_\rho\big),\label{eq:nkmhv-vtx1}
\end{equation}
\begin{equation}
    \cubicvertex{H^{(0)a}_\mu(p_1)}{H^{(0)b}_\nu(p_2)}{\tilde H^{(1)c}_{\rho}}{bline}{bline}{hline}
    =2\sqrt2\, g f^{abc}\,\frac12\eta^{\mu\nu}(p_2-p_1)_\rho,\label{eq:nkmhv-vtx2}
\end{equation}
\begin{equation}
    \cubicvertex{H^{(0)a}_\mu(p_1)}{H^{(0)b}_\nu(p_2)}{\tilde H^{(2,1)c}_{K}}{bline}{bline}{hline}
    =2\sqrt2\, g f^{abc}\big(-2(p_1\cdot p_2)\,\delta^\mu_{[K_1}\delta^\nu_{K_2]}\big),\label{eq:nkmhv-vtx3}
\end{equation}
\begin{equation}
    \cubicvertex{H^{(1)a}_\kappa(p_1)}{H^{(0)b}_\nu(p_2)}{\tilde H^{(0)c}_\rho(p_3)}{hline}{bline}{bline}
    =2\sqrt2\, g f^{abc}\big(-\frac12 p_2^\kappa\eta^{\nu\rho}\big),\label{eq:nkmhv-vtx4}
\end{equation}
\begin{equation}
    \cubicvertex{H^{(2,1)a}_{K}(p_1)}{H^{(0)b}_\nu(p_2)}{\tilde H^{(0)c}_\rho(p_3)}{hline}{bline}{bline}
    =2\sqrt2\, g f^{abc}\,\frac14\delta^\rho_{K_1}\delta^\nu_{K_2}.\label{eq:nkmhv-vtx5}
\end{equation}
In (\ref{eq:nkmhv-vtx2})--(\ref{eq:nkmhv-vtx5}) we have dropped terms that vanish when the $H^{(0)}$ legs carry on-shell transverse gluon states, since only such states enter these vertices at four points.

We now compute the amplitude with external states $H^{(0)}_1,H^{(0)}_2,H^{(0)}_3$ and $\tilde H^{(0)}_4$. Three diagrams contribute to the $s$-channel:
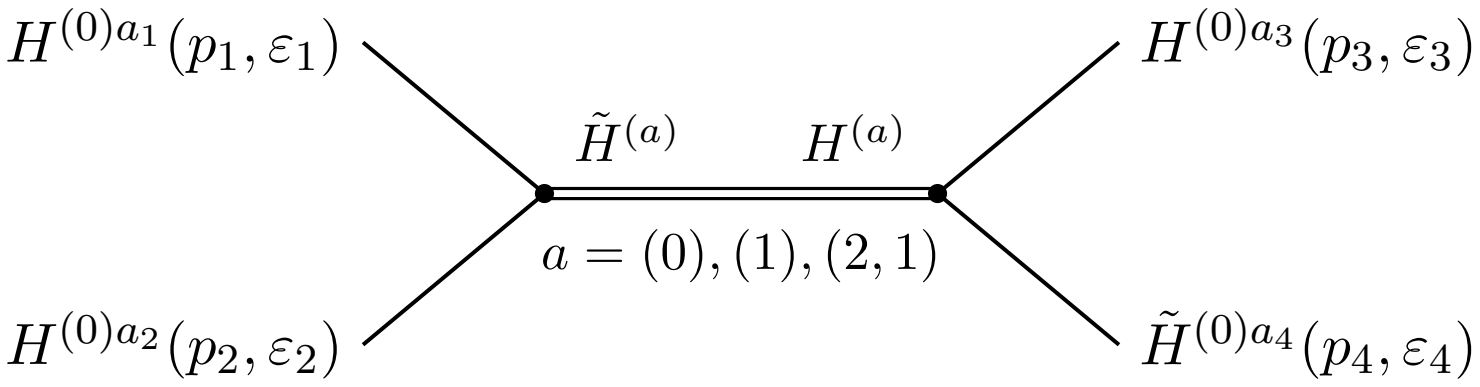
\begin{center}
\begin{tikzpicture}[x=1cm,y=1cm]
  \coordinate (L) at (0,0);
  \coordinate (R) at (2.6,0);
  \draw[bline] (-1.2,1.0) -- (L);
  \draw[bline] (-1.2,-1.0) -- (L);
  \draw[hline] (L) -- (R);
  \draw[bline] (R) -- (3.8,1.0);
  \draw[bline] (R) -- (3.8,-1.0);
  \fill (L) circle (1.8pt);
  \fill (R) circle (1.8pt);
  \node[left]  at (-1.2,1.0)  {$H^{(0)a_1}(p_1,\varepsilon_1)$};
  \node[left]  at (-1.2,-1.0) {$H^{(0)a_2}(p_2,\varepsilon_2)$};
  \node[right] at (3.8,1.0)   {$H^{(0)a_3}(p_3,\varepsilon_3)$};
  \node[right] at (3.8,-1.0)  {$\tilde H^{(0)a_4}(p_4,\varepsilon_4)$};
  \node[above] at (0.55,0.08) {\small $\tilde H^{(a)}$};
  \node[above] at (2.05,0.08) {\small $H^{(a)}$};
  \node[below] at (1.3,-0.1) {\small $a=(0),(1),(2,1)$};
\end{tikzpicture}
\end{center}
The sum of these three diagrams is
\begin{align}\begin{split}
    iD_s=(2\sqrt2\, g)^2\,\frac{-i\,f^{a_1a_2b}f^{ba_3a_4}}{2p_1\cdot p_2 }\Big(&(p_1\cdot\varepsilon_2)\Big[\big((p_1+p_2)\cdot\varepsilon_3\big)(\varepsilon_1\cdot\varepsilon_4)-(p_3\cdot\varepsilon_1)(\varepsilon_3\cdot\varepsilon_4)\Big]\\
    &-(p_2\cdot\varepsilon_1)\Big[\big((p_1+p_2)\cdot\varepsilon_3\big)(\varepsilon_2\cdot\varepsilon_4)-(p_3\cdot\varepsilon_2)(\varepsilon_3\cdot\varepsilon_4)\Big]\\
    &+\frac14\big(p_3\cdot(p_1-p_2)\big)(\varepsilon_1\cdot\varepsilon_2)(\varepsilon_3\cdot\varepsilon_4)\\
    &-\frac14(p_1\cdot p_2)\Big[(\varepsilon_1\cdot\varepsilon_4)(\varepsilon_2\cdot\varepsilon_3)-(\varepsilon_1\cdot\varepsilon_3)(\varepsilon_2\cdot\varepsilon_4)\Big]\Big),
\end{split}\end{align}
where the first two lines come from the exchange of $H^{(0)}$, the third from $H^{(1)}$, and the fourth from $H^{(2,1)}$. The expression in parentheses is exactly $\frac14\langle[[\xi_1,\xi_2]_\Lambda,\xi_3]_\Lambda,\xi_4\rangle=\frac12\tilde{\mc N}_h([[1,2],3]\,4)$, with $\tilde{\mc N}_h(1234)$ as in Eq.~(\ref{eq:Nh-4pt}). The $t$- and $u$-channel diagrams, and the diagrams in which a different external leg is $\tilde H^{(0)}$, can be obtained from relabelings of the $s$-channel diagram. Since each external gluon is $A=(H^{(0)}+\tilde H^{(0)})/\sqrt2$, the full amplitude can then be reconstructed as
\begin{align}
    \mc A_4=\frac18\sum_{\rm relabelings}D_s
    =g^2\sum_{i=1}^{4}\sum_{\Gamma\in\mc G_4}\frac{\mc C(\Gamma_i,i)\,\tilde{\mc N}_h(\Gamma_i,i)}{d_\Gamma},
\end{align}
which is the Yang-Mills amplitude in the form of Eq.~(\ref{eq:crossing-decomp}).

\section{Relation to Quasi-Shuffle Hopf Algebra}
\label{app:quasi-shuffle}

In this appendix we review the non-abelian quasi-shuffle algebra of \cite{Brandhuber:2021bsf,Brandhuber:2022enp,Chen:2022nei} and its construction of BCJ numerators. We outline a proof that a minor modification to this construction yields the same numerators as our shuffle algebra of Section~\ref{sec:lagrangian-construction}, and that the Lie algebra it generates is isomorphic, up to terms of degree $n$, to the one generated by the $A_i$ in the tree algebra of Section~\ref{sec:tree-algebra}.

The non-abelian quasi-shuffle algebra of \cite{Brandhuber:2021bsf,Brandhuber:2022enp,Chen:2022nei} can be defined as the free complex vector space $\mathfrak C$ on generators $T^a_\omega$, where $a=(a_1,\dots,a_m)$ is a finite sequence of positive integers and $\omega=(\tau_1,\dots,\tau_r)$ is an ordered partition of the entries of $a$ into nonempty subsets. We write $|\omega|=r$. The product is
\begin{align}
  T^a_\omega\star T^b_\rho=\sum_{\sigma}(-1)^{|\omega|+|\rho|-|\sigma|}\,T^{ab}_\sigma ,
  \label{eq:qs-product}
\end{align}
where $ab$ is the concatenated sequence and $\sigma$ runs over the ordered partitions of the entries of $ab$ whose restriction to the entries of $a$ is $\omega$ and whose restriction to the entries of $b$ is $\rho$. The product (\ref{eq:qs-product}) is associative, and iterating it gives
\begin{align}
  T^{a_1}_{(a_1)}\star\cdots\star T^{a_m}_{(a_m)}=\sum_{\omega}(-1)^{m-|\omega|}\,T^a_\omega ,
  \label{eq:qs-word}
\end{align}
where $\omega$ runs over all ordered partitions of the entries of $a$, each appearing once.

Let $a$ be a permutation of $1,\dots,n-1$. For a subset $\tau$ in $\omega$, let $\ell(\tau)$ be the entry of $\tau$ that appears last in $a$, let $\tau^-$ be $\tau$ with $\ell(\tau)$ removed, and let 
\begin{align}
    F_{\tau^-}=F_{\tau^-_1}\cdots F_{\tau^-_{|\tau|-1}}
\end{align}
where the elements of $\tau^{-}$ are written in the order of $a$, and $F_j^{\mu\nu}=p_j^\mu\varepsilon_j^\nu-\varepsilon_j^\mu p_j^\nu$ is the linearized field strength. Let $\Theta^a(\tau_i)$ be the set of entries of $\tau_1,\dots,\tau_{i-1}$ that appear in $a$ before every entry of $\tau_i$, and let $p_{\Theta^a(\tau_i)}$ be the sum of their momenta. We define
\begin{align}
  \expval{T^a_{(\tau_1),\dots,(\tau_r)}}=\prod_{i=1}^{r}
  \frac{p_{\Theta^a(\tau_i)}\cdot F_{\tau_i^-}\cdot\varepsilon_{\ell(\tau_i)}}
       {|\tau_i|+\dots+|\tau_r|},
  \label{eq:qs-eval}
\end{align}
with the convention that in the edge case $p_{\Theta^a(\tau_1)}=\varepsilon_n$, and that the right side is zero unless $a_1\in\tau_1$. This map has the same form as the evaluation map of \cite{Brandhuber:2021bsf,Brandhuber:2022enp,Chen:2022nei}, and differs from it only in the factor assigned to the first subset.

We claim that for every permutation $a$ of $1,\dots,n-1$,
\begin{align}
  \mathcal N_u(a_1\dots a_{n-1}\,n)=(-2)^{n-2}\,
  \expval{T^{a_1}_{(a_1)}\star\cdots\star T^{a_{n-1}}_{(a_{n-1})}} ,
  \label{eq:claim1}
\end{align}
so that, with the evaluation map (\ref{eq:qs-eval}), the two algebras produce the same numerators. 

To see this, without loss of generality we may take $a=(1,\dots,n-1)$. Fix $\omega=(\tau_1,\dots,\tau_r)$ with $1\in\tau_1$. We can decompose (\ref{eq:qs-eval}) into a basis of terms each equal to $K(T)$ for some increasing tree $T$. Let $R$ be a reference ordering that begins with $\ell(\tau_1)\ldots \ell(\tau_r)$, and assigns the remaining elements in any order. Let $\mathcal S(\omega)$ be the set of routed trees compatible with $R$ in which vertex $1$ connects to vertex $n$, the first entry of each $\tau_i$ with $i\geq 2$ is attached to a vertex of $\Theta^a(\tau_i)$, and the remaining vertices are each attached to the one preceding them in $\tau_i$. Then we may write
\begin{align}
  \expval{T^a_\omega}=\frac{(-1)^{|\omega|+1}}{2^{n-1}}
  \prod_{i=1}^{r}\frac{1}{|\tau_i|+\dots+|\tau_r|}\sum_{T\in \mc S(\omega)}K(T).
  \label{eq:eval-trees}
\end{align}
An example of the equivalence between the evaluation map and a sum over trees is drawn below:
\begin{align*}
\big\langle T^{123456}_{(125)(36)(4)}\big\rangle
&=\frac{1}{18}\,\big(\varepsilon_7\cdot F_1\cdot F_2\cdot\varepsilon_5\big)\big((p_1+p_2)\cdot F_3\cdot\varepsilon_6\big)\big((p_1+p_2+p_3)\cdot\varepsilon_4\big)\\[4pt]
&=\frac{1}{2^6\times 18}\,K\Bigg[\qsV{v1}{1.6,1.039}{2.6,1.039}{v1}{1.779,0.45}{right}+\qsV{v1}{1.6,1.039}{2.6,1.039}{v2}{2.779,0.45}{right}+\qsV{v1}{1.6,1.039}{2.6,1.039}{v3}{2.05,1.818}{right}\\[8pt]
&\hphantom{{}=\frac{1}{2^6\times 18}\,K\Bigg[}\llap{${}+{}$}\qsV{v2}{2.6,1.039}{3.6,1.039}{v1}{1.45,0.779}{right}+\qsV{v2}{2.6,1.039}{3.6,1.039}{v2}{2.779,0.45}{right}+\qsV{v2}{2.6,1.039}{3.6,1.039}{v3}{3.05,1.818}{right}\Bigg],
\end{align*}
where each tree stands for the sum over all ways to assign arrows to it in a manner compatible with $R=564123$.

Furthermore, via a similar argument to the one used to compute the weights $p_T(v)$ of Fig.~\ref{fig:tree-formula}, the fraction $C_T$ of reference orderings compatible with $T$ is exactly
\begin{align}
  C_T=\sum_{\omega\,:\,T\in \mc S(\omega)}\ \prod_{i=1}^{r}
  \frac{1}{|\tau_i|+\dots+|\tau_r|}.
  \label{eq:CT}
\end{align}
Combining (\ref{eq:qs-word}), (\ref{eq:eval-trees}) and (\ref{eq:CT}) gives
\begin{align}
  \expval{T^{1}_{(1)}\star\cdots\star T^{n-1}_{(n-1)}}
  =\frac{-1}{(-2)^{n-1}}\sum_{T}C_T\,K(T)
  =(-2)^{2-n}\,\mathcal N_u(1\dots n),
\end{align}
where the last step is Eq.~(\ref{eq:u-prenum}).

Furthermore, we also claim that for every $m\le n-1$, the degree-$m$ parts of the Lie subalgebra of $\mc V_s$ generated by the $A_i$, and of the Lie subalgebra of $\mathfrak C$ generated by the $T^i_{(i)}$, can be identified by the map $A_i\mapsto T^i_{(i)}$, and this identification preserves the bracket whenever the total degree is at most $n-1$. It suffices to show that, in each degree $m\le n-1$, both subalgebras are free on their generators. This follows automatically for $\mathfrak C$ from Eq.~(\ref{eq:qs-word}), where every element of the subalgebra is identified uniquely by the sequence $a$ of generators used to construct it. In $\mc V_s$, every element of the Lie subalgebra generated by the $A_i$ is a linear combination of elements of the form $A_{a_1}\star\ldots \star A_{a_m}$. This nested product evaluates to a sum containing the tree

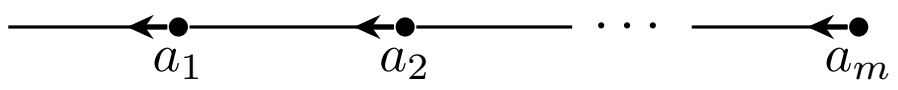
\begin{align*}
\begin{tikzpicture}[sttree, x=1.5cm, y=1.5cm, baseline={(0,-0.08)}, stlab/.append style={font=\small}]
  \stV{w1}{0,0}{a_1}\stV{w2}{1,0}{a_2}
  \node (dots) at (2,0) {$\cdots$};
  \stV{wm}{3,0}{a_m}
  \stH{h0}{w1}{-0.75,0}
  \stE{w1}{w2}\draw (w2) -- (dots); \draw (dots) -- (wm);
  \draw[-{Stealth[length=5pt, width=4.5pt]}, line width=1.0pt] (w1) -- ($(w1)!0.34cm!(h0)$);
  \draw[-{Stealth[length=5pt, width=4.5pt]}, line width=1.0pt] (w2) -- ($(w2)!0.34cm!(w1)$);
  \draw[-{Stealth[length=5pt, width=4.5pt]}, line width=1.0pt] (wm) -- ($(wm)!0.34cm!(dots)$);
\end{tikzpicture}
\end{align*}
with coefficient 1, which cannot appear for any sequence other than $a$. Therefore every element of this subalgebra is also identified uniquely by the sequence $a$ of generators used to construct it, so the subalgebra generated by $A_i$ is free. Therefore we may argue that Section \ref{sec:shuffle-lagrangian} also in some sense provides a Lagrangian formulation of the quasi-shuffle construction of \cite{Brandhuber:2021bsf,Brandhuber:2022enp,Chen:2022nei}, with the caveat that only the subalgebras generated by the gluon states are isomorphic, rather than the algebras themselves. 

Lastly, the algebra $(\mathfrak C,\star)$ can also be equipped with a coproduct and antipode, promoting it to a Hopf algebra \cite{Brandhuber:2022enp}. The same cannot immediately be done to $\mc V_s$ because its $\star$ product is not associative. However, $\mc V_s$ admits extensions to larger associative algebras, for example by considering forests instead of single trees. It therefore should be possible to extend $\mc V_s$ to a complete Hopf algebra to obtain a structure similar to the one found in \cite{Brandhuber:2022enp}. We leave exploration of this interesting possibility to future work.

\bibliographystyle{JHEP}

\bibliography{references}

@article{Dynkin:1947,
  author  = {Dynkin, E. B.},
  title   = {Calculation of the coefficients in the {Campbell--Hausdorff} formula},
  journal = {Doklady Akademii Nauk SSSR (N.S.)},
  volume  = {57},
  year    = {1947},
  pages   = {323--326},
  note    = {In Russian}
}

@article{Specht:1948,
  author  = {Specht, Wilhelm},
  title   = {Die linearen {Beziehungen} zwischen h{\"o}heren {Kommutatoren}},
  journal = {Mathematische Zeitschrift},
  volume  = {51},
  year    = {1948},
  pages   = {367--376}
}

@article{Wever:1949,
  author  = {Wever, Franz},
  title   = {Operatoren in {Lieschen} {Ringen}},
  journal = {Journal f{\"u}r die reine und angewandte Mathematik},
  volume  = {187},
  year    = {1949},
  pages   = {44--55}
}

@article{Coleman:1967ad,
    author = "Coleman, Sidney R. and Mandula, J.",
    editor = "Zichichi, A.",
    title = "{All Possible Symmetries of the S-Matrix}",
    doi = "10.1103/PhysRev.159.1251",
    journal = "Phys. Rev.",
    volume = "159",
    pages = "1251--1256",
    year = "1967"
}

@article{Haag:1974qh,
    author = "Haag, Rudolf and Lopuszanski, Jan T. and Sohnius, Martin",
    title = "{All Possible Generators of Supersymmetries of the S-Matrix}",
    reportNumber = "Print-74-1630 (KARLSRUHE)",
    doi = "10.1016/0550-3213(75)90279-5",
    journal = "Nucl. Phys. B",
    volume = "88",
    pages = "257",
    year = "1975"
}

@article{Weinberg:1980kq,
    author = "Weinberg, Steven and Witten, Edward",
    title = "{Limits on Massless Particles}",
    reportNumber = "HUTP-80/A056",
    doi = "10.1016/0370-2693(80)90212-9",
    journal = "Phys. Lett. B",
    volume = "96",
    pages = "59--62",
    year = "1980"
}

@book{Banyaga1997,
 author = {Banyaga, Augustin},
 title = {The structure of classical diffeomorphism groups},
 fseries = {Mathematics and its Applications (Dordrecht)},
 series = {Math. Appl., Dordr.},
 issn = {0921-3791},
 volume = {400},
 isbn = {0-7923-4475-8},
 year = {1997},
 publisher = {Dordrecht: Kluwer Academic Publishers},
 language = {English},
 zbMATH = {1002916},
 Zbl = {0874.58005}
}

@book{Hirsch1976,
 author = {Hirsch, Morris W.},
 title = {Differential topology},
 fseries = {Graduate Texts in Mathematics},
 series = {Grad. Texts Math.},
 issn = {0072-5285},
 volume = {33},
 year = {1976},
 publisher = {Springer-Verlag, New York},
 language = {English},
 doi = {10.1007/978-1-4684-9449-5},
 zbMATH = {3555096},
 Zbl = {0356.57001}
}

@article{Arnold1966,
  author  = {Arnold, Vladimir I.},
  title   = {Sur la g{\'e}om{\'e}trie diff{\'e}rentielle des groupes de {L}ie de dimension infinie et ses applications {\`a} l'hydrodynamique des fluides parfaits},
  journal = {Ann. Inst. Fourier},
  volume  = {16},
  number  = {1},
  pages   = {319--361},
  year    = {1966},
  doi     = {10.5802/aif.233}
}

@article{EbinMarsden1970,
 author = {Ebin, D. G. and Marsden, J.},
 title = {Groups of diffeomorphisms and the motion of an incompressible fluid},
 fjournal = {Annals of Mathematics. Second Series},
 journal = {Ann. Math. (2)},
 issn = {0003-486X},
 volume = {92},
 pages = {102--163},
 year = {1970},
 language = {English},
 doi = {10.2307/1970699},
 zbMATH = {3335835},
 Zbl = {0211.57401}
}

@article{Gerstenhaber1963,
   author = {Gerstenhaber, Murray},
 title = {The cohomology structure of an associative ring},
 fjournal = {Annals of Mathematics. Second Series},
 journal = {Ann. Math. (2)},
 issn = {0003-486X},
 volume = {78},
 pages = {267--288},
 year = {1963},
 language = {English},
 doi = {10.2307/1970343},
 zbMATH = {3212940},
 Zbl = {0131.27302}
}

@article{Burde2006,
 author = {Burde, Dietrich},
 title = {Left-symmetric algebras, or pre-{Lie} algebras in geometry and physics},
 fjournal = {Central European Journal of Mathematics},
 journal = {Cent. Eur. J. Math.},
 issn = {1895-1074},
 volume = {4},
 number = {3},
 pages = {323--357},
 year = {2006},
 language = {English},
 doi = {10.2478/s11533-006-0014-9},
 url = {doaj.org/article/0d51fa32d58a4c3b8a28be1e1eac5605},
 zbMATH = {5209438},
 Zbl = {1151.17301}
}

@article{Borsten:2023reb,
    author = "Borsten, Leron and Jurco, Branislav and Kim, Hyungrok and Macrelli, Tommaso and Saemann, Christian and Wolf, Martin",
    title = "{Tree-level color-kinematics duality from pure spinor actions}",
    eprint = "2303.13596",
    archivePrefix = "arXiv",
    primaryClass = "hep-th",
    reportNumber = "DMUS-MP-23/05, EMPT-23-04",
    doi = "10.1103/PhysRevD.108.126012",
    journal = "Phys. Rev. D",
    volume = "108",
    number = "12",
    pages = "126012",
    year = "2023"
}

@article{Helmholtz1887,
 author = {v. Helmholtz, H.},
 title = {Ueber die physikalische {Bedeutung} des {Princips} der kleinsten {Wirkung}.},
 fjournal = {Journal f{\"u}r die Reine und Angewandte Mathematik},
 journal = {J. Reine Angew. Math.},
 issn = {0075-4102},
 volume = {100},
 pages = {137--166, 213--222},
 year = {1887},
 language = {German},
 url = {https://eudml.org/doc/148654},
 zbMATH = {2699182},
 JFM = {18.0941.01}
}

@article{Rosly:1996vr,
    author = "Rosly, A. A. and Selivanov, K. G.",
    title = "{On amplitudes in selfdual sector of Yang-Mills theory}",
    eprint = "hep-th/9611101",
    archivePrefix = "arXiv",
    reportNumber = "ITEP-TH-96-50",
    doi = "10.1016/S0370-2693(97)00268-2",
    journal = "Phys. Lett. B",
    volume = "399",
    pages = "135--140",
    year = "1997"
}

@article{Mizera:2018jbh,
    author = "Mizera, Sebastian and Skrzypek, Barbara",
    title = "{Perturbiner Methods for Effective Field Theories and the Double Copy}",
    eprint = "1809.02096",
    archivePrefix = "arXiv",
    primaryClass = "hep-th",
    doi = "10.1007/JHEP10(2018)018",
    journal = "JHEP",
    volume = "10",
    pages = "018",
    year = "2018"
}

@article{Ree1958,
 author = {Ree, Rimhak},
 title = {Lie elements and an algebra associated with shuffles},
 fjournal = {Annals of Mathematics. Second Series},
 journal = {Ann. Math. (2)},
 issn = {0003-486X},
 volume = {68},
 pages = {210--220},
 year = {1958},
 language = {English},
 doi = {10.2307/1970243},
 zbMATH = {3136708},
 Zbl = {0083.25401}
}

@book{Reutenauer1993,
 author = {Reutenauer, Christophe},
 title = {Free {Lie} algebras},
 fseries = {London Mathematical Society Monographs. New Series},
 series = {Lond. Math. Soc. Monogr., New Ser.},
 volume = {7},
 isbn = {0-19-853679-8},
 year = {1993},
 publisher = {Oxford: Clarendon Press},
 language = {English},
 zbMATH = {417855},
 Zbl = {0798.17001}
}

@article{Hoffman2000,
 author = {Hoffman, Michael E.},
 title = {Quasi-shuffle products},
 fjournal = {Journal of Algebraic Combinatorics},
 journal = {J. Algebr. Comb.},
 issn = {0925-9899},
 volume = {11},
 number = {1},
 pages = {49--68},
 year = {2000},
 language = {English},
 doi = {10.1023/A:1008791603281},
 zbMATH = {1428365},
 Zbl = {0959.16021}
}

@article{Lee:2015upy,
    author = "Lee, Seungjin and Mafra, Carlos R. and Schlotterer, Oliver",
    title = "{Non-linear gauge transformations in $D=10$ SYM theory and the BCJ duality}",
    eprint = "1510.08843",
    archivePrefix = "arXiv",
    primaryClass = "hep-th",
    reportNumber = "DAMTP-2015-68",
    doi = "10.1007/JHEP03(2016)090",
    journal = "JHEP",
    volume = "03",
    pages = "090",
    year = "2016"
}

@article{Du:2017gnh,
    author = "Du, Yi-Jian and Feng, Bo and Teng, Fei",
    title = "{Expansion of All Multitrace Tree Level EYM Amplitudes}",
    eprint = "1708.04514",
    archivePrefix = "arXiv",
    primaryClass = "hep-th",
    doi = "10.1007/JHEP12(2017)038",
    journal = "JHEP",
    volume = "12",
    pages = "038",
    year = "2017"
}

@article{Chen:2023ekh,
    author = "Chen, Gang and Rodina, Laurentiu and Wen, Congkao",
    title = "{Kinematic Hopf algebra for amplitudes from higher-derivative operators}",
    eprint = "2310.11943",
    archivePrefix = "arXiv",
    primaryClass = "hep-th",
    reportNumber = "QMUL-PH-23-22",
    doi = "10.1007/JHEP02(2024)096",
    journal = "JHEP",
    volume = "02",
    pages = "096",
    year = "2024"
}

@article{Cheung:2017kzx,
    author = "Cheung, Clifford and Remmen, Grant N.",
    title = "{Hidden Simplicity of the Gravity Action}",
    eprint = "1705.00626",
    archivePrefix = "arXiv",
    primaryClass = "hep-th",
    reportNumber = "CALT-TH-2017-20",
    doi = "10.1007/JHEP09(2017)002",
    journal = "JHEP",
    volume = "09",
    pages = "002",
    year = "2017"
}

@article{Parkes:1992rz,
    author = "Parkes, Andrew",
    title = "{A Cubic action for selfdual Yang-Mills}",
    eprint = "hep-th/9203074",
    archivePrefix = "arXiv",
    reportNumber = "ETH-TH-92-14",
    doi = "10.1016/0370-2693(92)91773-3",
    journal = "Phys. Lett. B",
    volume = "286",
    pages = "265--270",
    year = "1992"
}

@article{Bardeen:1995gk,
    author = "Bardeen, William A.",
    editor = "Bando, M. and Inoue, K. and Kugo, T.",
    title = "{Self-dual Yang-Mills theory, integrability and multiparton amplitudes}",
    reportNumber = "FERMILAB-CONF-95-379-T",
    doi = "10.1143/PTPS.123.1",
    journal = "Prog. Theor. Phys. Suppl.",
    volume = "123",
    pages = "1--8",
    year = "1996"
}

@article{Bonezzi:2023pox,
    author = "Bonezzi, Roberto and Diaz-Jaramillo, Felipe and Nagy, Silvia",
    title = "{Gauge independent kinematic algebra of self-dual Yang-Mills theory}",
    eprint = "2306.08558",
    archivePrefix = "arXiv",
    primaryClass = "hep-th",
    reportNumber = "HU-EP-23/17-RTG",
    doi = "10.1103/PhysRevD.108.065007",
    journal = "Phys. Rev. D",
    volume = "108",
    number = "6",
    pages = "065007",
    year = "2023"
}

@article{Douglas:1941inverse,
 author = {Douglas, Jesse},
 title = {Solution of the inverse problem of the calculus of variations},
 fjournal = {Transactions of the American Mathematical Society},
 journal = {Trans. Am. Math. Soc.},
 issn = {0002-9947},
 volume = {50},
 pages = {71--128},
 year = {1941},
 language = {English},
 doi = {10.2307/1989912},
 zbMATH = {3040344},
 Zbl = {0025.18102}
}

@book{Costello:2011but,
 author = {Costello, Kevin},
 title = {Renormalization and effective field theory},
 fseries = {Mathematical Surveys and Monographs},
 series = {Math. Surv. Monogr.},
 issn = {0076-5376},
 volume = {170},
 isbn = {978-0-8218-5288-0},
 year = {2011},
 publisher = {Providence, RI: American Mathematical Society (AMS)},
 language = {English},
 zbMATH = {5866383},
 Zbl = {1221.81004}
}

@article{Teng:2017tbo,
    author = "Teng, Fei and Feng, Bo",
    title = "{Expanding Einstein-Yang-Mills by Yang-Mills in CHY frame}",
    eprint = "1703.01269",
    archivePrefix = "arXiv",
    primaryClass = "hep-th",
    doi = "10.1007/JHEP05(2017)075",
    journal = "JHEP",
    volume = "05",
    pages = "075",
    year = "2017"
}

@article{Fu:2017uzt,
    author = "Fu, Chih-Hao and Du, Yi-Jian and Huang, Rijun and Feng, Bo",
    title = "{Expansion of Einstein-Yang-Mills Amplitude}",
    eprint = "1702.08158",
    archivePrefix = "arXiv",
    primaryClass = "hep-th",
    doi = "10.1007/JHEP09(2017)021",
    journal = "JHEP",
    volume = "09",
    pages = "021",
    year = "2017"
}

@article{Chen:2024gkj,
    author = "Chen, Gang and Rodina, Laurentiu and Wen, Congkao",
    title = "{Kinematic Hopf algebra and Bern-Carrasco-Johansson numerators at finite {\ensuremath{\alpha}}'}",
    eprint = "2403.04614",
    archivePrefix = "arXiv",
    primaryClass = "hep-th",
    reportNumber = "QMUL-PH-24-04",
    doi = "10.1103/PhysRevD.110.L041902",
    journal = "Phys. Rev. D",
    volume = "110",
    number = "4",
    pages = "L041902",
    year = "2024"
}

@article{Bern:1998ug,
    author = "Bern, Z. and Dixon, Lance J. and Dunbar, D. C. and Perelstein, M. and Rozowsky, J. S.",
    title = "{On the relationship between Yang-Mills theory and gravity and its implication for ultraviolet divergences}",
    eprint = "hep-th/9802162",
    archivePrefix = "arXiv",
    reportNumber = "SLAC-PUB-7751, UCLA-98-TEP-03, SWAT-98-183",
    doi = "10.1016/S0550-3213(98)00420-9",
    journal = "Nucl. Phys. B",
    volume = "530",
    pages = "401--456",
    year = "1998"
}

@article{Bern:1999ji,
    author = "Bern, Z. and Grant, Aaron K.",
    title = "{Perturbative gravity from QCD amplitudes}",
    eprint = "hep-th/9904026",
    archivePrefix = "arXiv",
    reportNumber = "UCLA-99-TEP-10, HUTP-99-A017",
    doi = "10.1016/S0370-2693(99)00524-9",
    journal = "Phys. Lett. B",
    volume = "457",
    pages = "23--32",
    year = "1999"
}

@article{Siegel:1993xq,
    author = "Siegel, W.",
    title = "{Two vierbein formalism for string inspired axionic gravity}",
    eprint = "hep-th/9302036",
    archivePrefix = "arXiv",
    reportNumber = "ITP-SB-93-2",
    doi = "10.1103/PhysRevD.47.5453",
    journal = "Phys. Rev. D",
    volume = "47",
    pages = "5453--5459",
    year = "1993"
}

@article{Hohm:2011dz,
    author = "Hohm, Olaf",
    title = "{On factorizations in perturbative quantum gravity}",
    eprint = "1103.0032",
    archivePrefix = "arXiv",
    primaryClass = "hep-th",
    reportNumber = "MIT-CTP-4218",
    doi = "10.1007/JHEP04(2011)103",
    journal = "JHEP",
    volume = "04",
    pages = "103",
    year = "2011"
}

@article{Cheung:2016say,
    author = "Cheung, Clifford and Remmen, Grant N.",
    title = "{Twofold Symmetries of the Pure Gravity Action}",
    eprint = "1612.03927",
    archivePrefix = "arXiv",
    primaryClass = "hep-th",
    reportNumber = "CALT-TH-2016-037",
    doi = "10.1007/JHEP01(2017)104",
    journal = "JHEP",
    volume = "01",
    pages = "104",
    year = "2017"
}

@article{Stieberger:2009hq,
    author = "Stieberger, S.",
    title = "{Open {\&} Closed vs. Pure Open String Disk Amplitudes}",
    eprint = "0907.2211",
    archivePrefix = "arXiv",
    primaryClass = "hep-th",
    reportNumber = "MPP-2008-01",
    month = "7",
    year = "2009"
}

@article{Cachazo:2014xea,
    author = "Cachazo, Freddy and He, Song and Yuan, Ellis Ye",
    title = "{Scattering Equations and Matrices: From Einstein To Yang-Mills, DBI and NLSM}",
    eprint = "1412.3479",
    archivePrefix = "arXiv",
    primaryClass = "hep-th",
    doi = "10.1007/JHEP07(2015)149",
    journal = "JHEP",
    volume = "07",
    pages = "149",
    year = "2015"
}

@article{Kosower:2018adc,
    author = "Kosower, David A. and Maybee, Ben and O'Connell, Donal",
    title = "{Amplitudes, Observables, and Classical Scattering}",
    eprint = "1811.10950",
    archivePrefix = "arXiv",
    primaryClass = "hep-th",
    doi = "10.1007/JHEP02(2019)137",
    journal = "JHEP",
    volume = "02",
    pages = "137",
    year = "2019"
}

@article{Bern:2019prr,
    author = "Bern, Zvi and Carrasco, John Joseph and Chiodaroli, Marco and Johansson, Henrik and Roiban, Radu",
    title = "{The duality between color and kinematics and its applications}",
    eprint = "1909.01358",
    archivePrefix = "arXiv",
    primaryClass = "hep-th",
    reportNumber = "CERN-TH-2019-135, UCLA/TEP/2019/104, NUHEP-TH/19-11, UUITP-35/19,
  NORDITA 2019-079",
    doi = "10.1088/1751-8121/ad5fd0",
    journal = "J. Phys. A",
    volume = "57",
    number = "33",
    pages = "333002",
    year = "2024"
}

@inproceedings{Adamo:2022dcm,
    author = "Adamo, Tim and Carrasco, John Joseph M. and Carrillo-Gonz{\'a}lez, Mariana and Chiodaroli, Marco and Elvang, Henriette and Johansson, Henrik and O'Connell, Donal and Roiban, Radu and Schlotterer, Oliver",
    title = "{Snowmass White Paper: the Double Copy and its Applications}",
    booktitle = "{Snowmass 2021}",
    eprint = "2204.06547",
    archivePrefix = "arXiv",
    primaryClass = "hep-th",
    reportNumber = "LCTP-22-05, UUITP-21/22",
    month = "4",
    year = "2022"
}

@article{Reiterer:2019dys,
    author = "Reiterer, Michael",
    title = "{A homotopy BV algebra for Yang-Mills and color-kinematics}",
    eprint = "1912.03110",
    archivePrefix = "arXiv",
    primaryClass = "math-ph",
    month = "12",
    year = "2019"
}

@article{Ben-Shahar:2022ixa,
    author = "Ben-Shahar, Maor and Garozzo, Lucia and Johansson, Henrik",
    title = "{Lagrangians manifesting color-kinematics duality in the NMHV sector of Yang-Mills}",
    eprint = "2301.00233",
    archivePrefix = "arXiv",
    primaryClass = "hep-th",
    reportNumber = "UUITP-62/22, NORDITA 2022-155",
    doi = "10.1007/JHEP08(2023)222",
    journal = "JHEP",
    volume = "08",
    pages = "222",
    year = "2023"
}

@article{Chapoton:2000nd,
 author = {Chapoton, Fr{\'e}d{\'e}ric and Livernet, Muriel},
 title = {Pre-{Lie} algebras and the rooted trees operad},
 fjournal = {IMRN. International Mathematics Research Notices},
 journal = {Int. Math. Res. Not.},
 issn = {1073-7928},
 volume = {2001},
 number = {8},
 pages = {395--408},
 year = {2001},
 language = {English},
 doi = {10.1155/S1073792801000198},
 zbMATH = {1618753},
 Zbl = {1053.17001}
}

@article{Bern:2010yg,
    author = "Bern, Zvi and Dennen, Tristan and Huang, Yu-tin and Kiermaier, Michael",
    title = "{Gravity as the Square of Gauge Theory}",
    eprint = "1004.0693",
    archivePrefix = "arXiv",
    primaryClass = "hep-th",
    reportNumber = "UCLA-TEP-10-103, PUPT-2335",
    doi = "10.1103/PhysRevD.82.065003",
    journal = "Phys. Rev. D",
    volume = "82",
    pages = "065003",
    year = "2010"
}

@article{Tolotti:2013caa,
    author = "Tolotti, Mathias and Weinzierl, Stefan",
    title = "{Construction of an effective Yang-Mills Lagrangian with manifest BCJ duality}",
    eprint = "1306.2975",
    archivePrefix = "arXiv",
    primaryClass = "hep-th",
    doi = "10.1007/JHEP07(2013)111",
    journal = "JHEP",
    volume = "07",
    pages = "111",
    year = "2013"
}

@article{Edison:2020ehu,
    author = "Edison, Alex and Teng, Fei",
    title = "{Efficient Calculation of Crossing Symmetric BCJ Tree Numerators}",
    eprint = "2005.03638",
    archivePrefix = "arXiv",
    primaryClass = "hep-th",
    reportNumber = "UUITP-12/20",
    doi = "10.1007/JHEP12(2020)138",
    journal = "JHEP",
    volume = "12",
    pages = "138",
    year = "2020"
}

@article{Drinfeld:1986in,
    author = "Drinfeld, V. G.",
    title = "{Quantum groups}",
    doi = "10.1007/BF01247086",
    journal = "Zap. Nauchn. Semin.",
    volume = "155",
    pages = "18--49",
    year = "1986"
}

@article{Carrasco:2025ymt,
    author = "Carrasco, John Joseph M. and Zekioglu, Suna",
    title = "{The double copy effective action: a quantum (chromodynamics) approach to space-time}",
    eprint = "2511.01799",
    archivePrefix = "arXiv",
    primaryClass = "hep-ph",
    doi = "10.1007/JHEP03(2026)164",
    journal = "JHEP",
    volume = "03",
    pages = "164",
    year = "2026"
}

@article{Fu:2016plh,
    author = "Fu, Chih-Hao and Krasnov, Kirill",
    title = "{Colour-Kinematics duality and the Drinfeld double of the Lie algebra of diffeomorphisms}",
    eprint = "1603.02033",
    archivePrefix = "arXiv",
    primaryClass = "hep-th",
    doi = "10.1007/JHEP01(2017)075",
    journal = "JHEP",
    volume = "01",
    pages = "075",
    year = "2017"
}

@article{Ben-Shahar:2021doh,
    author = "Ben-Shahar, Maor and Guillen, Max",
    title = "{10D super-Yang-Mills scattering amplitudes from its pure spinor action}",
    eprint = "2108.11708",
    archivePrefix = "arXiv",
    primaryClass = "hep-th",
    reportNumber = "UUITP-37/21",
    doi = "10.1007/JHEP12(2021)014",
    journal = "JHEP",
    volume = "12",
    pages = "014",
    year = "2021"
}

@article{Bjerrum-Bohr:2010pnr,
    author = "Bjerrum-Bohr, N. E. J. and Damgaard, Poul H. and Sondergaard, Thomas and Vanhove, Pierre",
    title = "{The Momentum Kernel of Gauge and Gravity Theories}",
    eprint = "1010.3933",
    archivePrefix = "arXiv",
    primaryClass = "hep-th",
    reportNumber = "IPHT-T10-14, IHES-P-10-45",
    doi = "10.1007/JHEP01(2011)001",
    journal = "JHEP",
    volume = "01",
    pages = "001",
    year = "2011"
}

@article{Borsten:2021gyl,
    author = "Borsten, Leron and Kim, Hyungrok and Jur{\v{c}}o, Branislav and Macrelli, Tommaso and Saemann, Christian and Wolf, Martin",
    title = "{Tree-level color{\textendash}kinematics duality implies loop-level color{\textendash}kinematics duality up to counterterms}",
    eprint = "2108.03030",
    archivePrefix = "arXiv",
    primaryClass = "hep-th",
    reportNumber = "EMPG-21-12, DMUS-MP-21/12",
    doi = "10.1016/j.nuclphysb.2023.116144",
    journal = "Nucl. Phys. B",
    volume = "989",
    pages = "116144",
    year = "2023"
}

@article{Chiodaroli:2014xia,
    author = {Chiodaroli, Marco and G{\"u}naydin, Murat and Johansson, Henrik and Roiban, Radu},
    title = "{Scattering amplitudes in $ \mathcal{N}=2 $ Maxwell-Einstein and Yang-Mills/Einstein supergravity}",
    eprint = "1408.0764",
    archivePrefix = "arXiv",
    primaryClass = "hep-th",
    reportNumber = "AEI-2014-033, CERN-PH-TH-2014-141, IGC-14-8-1",
    doi = "10.1007/JHEP01(2015)081",
    journal = "JHEP",
    volume = "01",
    pages = "081",
    year = "2015"
}

@article{Du:2017kpo,
    author = "Du, Yi-Jian and Teng, Fei",
    title = "{BCJ numerators from reduced Pfaffian}",
    eprint = "1703.05717",
    archivePrefix = "arXiv",
    primaryClass = "hep-th",
    doi = "10.1007/JHEP04(2017)033",
    journal = "JHEP",
    volume = "04",
    pages = "033",
    year = "2017"
}

@article{Bern:2019nnu,
    author = "Bern, Zvi and Cheung, Clifford and Roiban, Radu and Shen, Chia-Hsien and Solon, Mikhail P. and Zeng, Mao",
    title = "{Scattering Amplitudes and the Conservative Hamiltonian for Binary Systems at Third Post-Minkowskian Order}",
    eprint = "1901.04424",
    archivePrefix = "arXiv",
    primaryClass = "hep-th",
    reportNumber = "CALT-TH 2019-002, UCLA/TEP/2019/101",
    doi = "10.1103/PhysRevLett.122.201603",
    journal = "Phys. Rev. Lett.",
    volume = "122",
    number = "20",
    pages = "201603",
    year = "2019"
}

@article{Fu:2018hpu,
    author = "Fu, Chih-Hao and Vanhove, Pierre and Wang, Yihong",
    title = "{A Vertex Operator Algebra Construction of the Colour-Kinematics Dual numerator}",
    eprint = "1806.09584",
    archivePrefix = "arXiv",
    primaryClass = "hep-th",
    doi = "10.1007/JHEP09(2018)141",
    journal = "JHEP",
    volume = "09",
    pages = "141",
    year = "2018"
}

@article{Mizera:2019blq,
    author = "Mizera, Sebastian",
    title = "{Kinematic Jacobi Identity is a Residue Theorem: Geometry of Color-Kinematics Duality for Gauge and Gravity Amplitudes}",
    eprint = "1912.03397",
    archivePrefix = "arXiv",
    primaryClass = "hep-th",
    doi = "10.1103/PhysRevLett.124.141601",
    journal = "Phys. Rev. Lett.",
    volume = "124",
    number = "14",
    pages = "141601",
    year = "2020"
}

@article{Chen:2019ywi,
    author = "Chen, Gang and Johansson, Henrik and Teng, Fei and Wang, Tianheng",
    title = "{On the kinematic algebra for BCJ numerators beyond the MHV sector}",
    eprint = "1906.10683",
    archivePrefix = "arXiv",
    primaryClass = "hep-th",
    reportNumber = "UUITP-22/19, NORDITA 2019-064, HU-EP-19/17, QMUL-PH-19-14",
    doi = "10.1007/JHEP11(2019)055",
    journal = "JHEP",
    volume = "11",
    pages = "055",
    year = "2019"
}

@article{Anastasiou:2018rdx,
    author = "Anastasiou, A. and Borsten, L. and Duff, M. J. and Nagy, S. and Zoccali, M.",
    title = "{Gravity as Gauge Theory Squared: A Ghost Story}",
    eprint = "1807.02486",
    archivePrefix = "arXiv",
    primaryClass = "hep-th",
    reportNumber = "DIAS-STP-18-10, Imperial-TP-2018-MJD-01, IMPERIAL-TP-2018-MJD-01",
    doi = "10.1103/PhysRevLett.121.211601",
    journal = "Phys. Rev. Lett.",
    volume = "121",
    number = "21",
    pages = "211601",
    year = "2018"
}

@article{Borsten:2020xbt,
    author = "Borsten, L. and Nagy, S.",
    title = "{The pure BRST Einstein-Hilbert Lagrangian from the double-copy to cubic order}",
    eprint = "2004.14945",
    archivePrefix = "arXiv",
    primaryClass = "hep-th",
    doi = "10.1007/JHEP07(2020)093",
    journal = "JHEP",
    volume = "07",
    pages = "093",
    year = "2020"
}

@article{Cheung:2016prv,
    author = "Cheung, Clifford and Shen, Chia-Hsien",
    title = "{Symmetry for Flavor-Kinematics Duality from an Action}",
    eprint = "1612.00868",
    archivePrefix = "arXiv",
    primaryClass = "hep-th",
    reportNumber = "CALT-TH-2016-035",
    doi = "10.1103/PhysRevLett.118.121601",
    journal = "Phys. Rev. Lett.",
    volume = "118",
    number = "12",
    pages = "121601",
    year = "2017"
}

@article{Diaz-Jaramillo:2021wtl,
    author = "Diaz-Jaramillo, Felipe and Hohm, Olaf and Plefka, Jan",
    title = "{Double field theory as the double copy of Yang-Mills theory}",
    eprint = "2109.01153",
    archivePrefix = "arXiv",
    primaryClass = "hep-th",
    reportNumber = "HU-EP-21/27-RTG",
    doi = "10.1103/PhysRevD.105.045012",
    journal = "Phys. Rev. D",
    volume = "105",
    number = "4",
    pages = "045012",
    year = "2022"
}

@article{Monteiro:2014cda,
    author = "Monteiro, Ricardo and O'Connell, Donal and White, Chris D.",
    title = "{Black holes and the double copy}",
    eprint = "1410.0239",
    archivePrefix = "arXiv",
    primaryClass = "hep-th",
    reportNumber = "EDINBURGH-2014-18",
    doi = "10.1007/JHEP12(2014)056",
    journal = "JHEP",
    volume = "12",
    pages = "056",
    year = "2014"
}

@article{Bern:2010ue,
    author = "Bern, Zvi and Carrasco, John Joseph M. and Johansson, Henrik",
    title = "{Perturbative Quantum Gravity as a Double Copy of Gauge Theory}",
    eprint = "1004.0476",
    archivePrefix = "arXiv",
    primaryClass = "hep-th",
    reportNumber = "UCLA-10-TEP-102, SACLAY-IPHT-T10-044",
    doi = "10.1103/PhysRevLett.105.061602",
    journal = "Phys. Rev. Lett.",
    volume = "105",
    pages = "061602",
    year = "2010"
}

@article{Bjerrum-Bohr:2009ulz,
    author = "Bjerrum-Bohr, N. E. J. and Damgaard, Poul H. and Vanhove, Pierre",
    title = "{Minimal Basis for Gauge Theory Amplitudes}",
    eprint = "0907.1425",
    archivePrefix = "arXiv",
    primaryClass = "hep-th",
    reportNumber = "IHES-P-09-33, IPHT-T-09-092",
    doi = "10.1103/PhysRevLett.103.161602",
    journal = "Phys. Rev. Lett.",
    volume = "103",
    pages = "161602",
    year = "2009"
}

@article{Bonezzi:2022bse,
    author = "Bonezzi, Roberto and Chiaffrino, Christoph and Diaz-Jaramillo, Felipe and Hohm, Olaf",
    title = "{Gauge invariant double copy of Yang-Mills theory: The quartic theory}",
    eprint = "2212.04513",
    archivePrefix = "arXiv",
    primaryClass = "hep-th",
    reportNumber = "HU-EP-22/41-RTG",
    doi = "10.1103/PhysRevD.107.126015",
    journal = "Phys. Rev. D",
    volume = "107",
    number = "12",
    pages = "126015",
    year = "2023"
}

@article{Mafra:2011kj,
    author = "Mafra, Carlos R. and Schlotterer, Oliver and Stieberger, Stephan",
    title = "{Explicit BCJ Numerators from Pure Spinors}",
    eprint = "1104.5224",
    archivePrefix = "arXiv",
    primaryClass = "hep-th",
    doi = "10.1007/JHEP07(2011)092",
    journal = "JHEP",
    volume = "07",
    pages = "092",
    year = "2011"
}

@article{Goldberger:2016iau,
    author = "Goldberger, Walter D. and Ridgway, Alexander K.",
    title = "{Radiation and the classical double copy for color charges}",
    eprint = "1611.03493",
    archivePrefix = "arXiv",
    primaryClass = "hep-th",
    doi = "10.1103/PhysRevD.95.125010",
    journal = "Phys. Rev. D",
    volume = "95",
    number = "12",
    pages = "125010",
    year = "2017"
}

@article{Frost:2020eoa,
    author = "Frost, Hadleigh and Mafra, Carlos R. and Mason, Lionel",
    title = "{A Lie Bracket for the Momentum Kernel}",
    eprint = "2012.00519",
    archivePrefix = "arXiv",
    primaryClass = "hep-th",
    doi = "10.1007/s00220-023-04748-z",
    journal = "Commun. Math. Phys.",
    volume = "402",
    number = "2",
    pages = "1307--1343",
    year = "2023"
}

@article{Bern:2008qj,
    author = "Bern, Z. and Carrasco, J. J. M. and Johansson, Henrik",
    title = "{New Relations for Gauge-Theory Amplitudes}",
    eprint = "0805.3993",
    archivePrefix = "arXiv",
    primaryClass = "hep-ph",
    reportNumber = "UCLA-07-TEP-15",
    doi = "10.1103/PhysRevD.78.085011",
    journal = "Phys. Rev. D",
    volume = "78",
    pages = "085011",
    year = "2008"
}

@article{Vaman:2010ez,
    author = "Vaman, Diana and Yao, York-Peng",
    title = "{Constraints and Generalized Gauge Transformations on Tree-Level Gluon and Graviton Amplitudes}",
    eprint = "1007.3475",
    archivePrefix = "arXiv",
    primaryClass = "hep-th",
    doi = "10.1007/JHEP11(2010)028",
    journal = "JHEP",
    volume = "11",
    pages = "028",
    year = "2010"
}

@article{Chen:2021chy,
    author = "Chen, Gang and Johansson, Henrik and Teng, Fei and Wang, Tianheng",
    title = "{Next-to-MHV Yang-Mills kinematic algebra}",
    eprint = "2104.12726",
    archivePrefix = "arXiv",
    primaryClass = "hep-th",
    reportNumber = "UUITP-21/21, NORDITA 2021-031, HU-EP-21/10, QMUL-PH-21-22",
    doi = "10.1007/JHEP10(2021)042",
    journal = "JHEP",
    volume = "10",
    pages = "042",
    year = "2021"
}

@article{DelDuca:1999rs,
    author = "Del Duca, Vittorio and Dixon, Lance J. and Maltoni, Fabio",
    title = "{New color decompositions for gauge amplitudes at tree and loop level}",
    eprint = "hep-ph/9910563",
    archivePrefix = "arXiv",
    reportNumber = "SLAC-PUB-8294, DFTT-53-99",
    doi = "10.1016/S0550-3213(99)00809-3",
    journal = "Nucl. Phys. B",
    volume = "571",
    pages = "51--70",
    year = "2000"
}

@article{Brandhuber:2021bsf,
    author = "Brandhuber, Andreas and Chen, Gang and Johansson, Henrik and Travaglini, Gabriele and Wen, Congkao",
    title = "{Kinematic Hopf Algebra for Bern-Carrasco-Johansson Numerators in Heavy-Mass Effective Field Theory and Yang-Mills Theory}",
    eprint = "2111.15649",
    archivePrefix = "arXiv",
    primaryClass = "hep-th",
    reportNumber = "NORDITA 2021-091, QMUL-PH-21-45, SAGEX-21-34, UUITP-60/21",
    doi = "10.1103/PhysRevLett.128.121601",
    journal = "Phys. Rev. Lett.",
    volume = "128",
    number = "12",
    pages = "121601",
    year = "2022"
}

@article{Feng:2010my,
    author = "Feng, Bo and Huang, Rijun and Jia, Yin",
    title = "{Gauge Amplitude Identities by On-shell Recursion Relation in S-matrix Program}",
    eprint = "1004.3417",
    archivePrefix = "arXiv",
    primaryClass = "hep-th",
    doi = "10.1016/j.physletb.2010.11.011",
    journal = "Phys. Lett. B",
    volume = "695",
    pages = "350--353",
    year = "2011"
}

@article{Bern:2022wqg,
    author = "Bern, Zvi and Carrasco, John Joseph and Chiodaroli, Marco and Johansson, Henrik and Roiban, Radu",
    title = "{The SAGEX review on scattering amplitudes Chapter 2: An invitation to color-kinematics duality and the double copy}",
    eprint = "2203.13013",
    archivePrefix = "arXiv",
    primaryClass = "hep-th",
    reportNumber = "SAGEX-22-03, UUITP-18/22",
    doi = "10.1088/1751-8121/ac93cf",
    journal = "J. Phys. A",
    volume = "55",
    number = "44",
    pages = "443003",
    year = "2022"
}

@article{Beneke:2021ilf,
    author = "Beneke, M. and Hager, P. and Sanfilippo, A. F.",
    title = "{Double copy for Lagrangians at trilinear order}",
    eprint = "2106.09054",
    archivePrefix = "arXiv",
    primaryClass = "hep-th",
    reportNumber = "TUM-HEP-1347/21",
    doi = "10.1007/JHEP02(2022)083",
    journal = "JHEP",
    volume = "02",
    pages = "083",
    year = "2022"
}

@article{Bern:2012uf,
    author = "Bern, Z. and Carrasco, J. J. M. and Dixon, L. J. and Johansson, H. and Roiban, R.",
    title = "{Simplifying Multiloop Integrands and Ultraviolet Divergences of Gauge Theory and Gravity Amplitudes}",
    eprint = "1201.5366",
    archivePrefix = "arXiv",
    primaryClass = "hep-th",
    reportNumber = "SLAC-PUB-14529",
    doi = "10.1103/PhysRevD.85.105014",
    journal = "Phys. Rev. D",
    volume = "85",
    pages = "105014",
    year = "2012"
}

@article{Lam:2021vly,
    author = "Lam, C. S.",
    title = "{Color-kinematics relation from the Feynman diagram perspective}",
    eprint = "2110.13260",
    archivePrefix = "arXiv",
    primaryClass = "hep-th",
    doi = "10.1103/PhysRevD.105.065002",
    journal = "Phys. Rev. D",
    volume = "105",
    number = "6",
    pages = "065002",
    year = "2022"
}

@article{Bjerrum-Bohr:2012kaa,
    author = "Bjerrum-Bohr, N. E. J. and Damgaard, Poul H. and Monteiro, Ricardo and O'Connell, Donal",
    title = "{Algebras for Amplitudes}",
    eprint = "1203.0944",
    archivePrefix = "arXiv",
    primaryClass = "hep-th",
    reportNumber = "IHES-P-12-03",
    doi = "10.1007/JHEP06(2012)061",
    journal = "JHEP",
    volume = "06",
    pages = "061",
    year = "2012"
}

@article{Cao:2022vou,
    author = "Cao, Qu and Dong, Jin and He, Song and Zhang, Yao-Qi",
    title = "{Covariant color-kinematics duality, Hopf algebras, and permutohedra}",
    eprint = "2211.05404",
    archivePrefix = "arXiv",
    primaryClass = "hep-th",
    doi = "10.1103/PhysRevD.107.026022",
    journal = "Phys. Rev. D",
    volume = "107",
    number = "2",
    pages = "026022",
    year = "2023"
}

@article{Bonezzi:2026qxf,
    author = "Bonezzi, Roberto and Chiaffrino, Christoph and Hohm, Olaf and Kallimani, Maria Foteini",
    title = "{Color-kinematics duality from an algebra of superforms}",
    eprint = "2601.02478",
    archivePrefix = "arXiv",
    primaryClass = "hep-th",
    reportNumber = "HU-EP-26/01-RTG",
    doi = "10.1103/n331-l7jd",
    journal = "Phys. Rev. D",
    volume = "114",
    number = "2",
    pages = "L021902",
    year = "2026"
}

@article{Bonezzi:2022yuh,
    author = "Bonezzi, Roberto and Diaz-Jaramillo, Felipe and Hohm, Olaf",
    title = "{The gauge structure of double field theory follows from Yang-Mills theory}",
    eprint = "2203.07397",
    archivePrefix = "arXiv",
    primaryClass = "hep-th",
    reportNumber = "HU-EP-22/07-RTG",
    doi = "10.1103/PhysRevD.106.026004",
    journal = "Phys. Rev. D",
    volume = "106",
    number = "2",
    pages = "026004",
    year = "2022"
}

@article{Monteiro:2011pc,
    author = "Monteiro, Ricardo and O'Connell, Donal",
    title = "{The Kinematic Algebra From the Self-Dual Sector}",
    eprint = "1105.2565",
    archivePrefix = "arXiv",
    primaryClass = "hep-th",
    doi = "10.1007/JHEP07(2011)007",
    journal = "JHEP",
    volume = "07",
    pages = "007",
    year = "2011"
}

@article{Boels:2013bi,
    author = "Boels, Rutger H. and Isermann, Reinke Sven and Monteiro, Ricardo and O'Connell, Donal",
    title = "{Colour-Kinematics Duality for One-Loop Rational Amplitudes}",
    eprint = "1301.4165",
    archivePrefix = "arXiv",
    primaryClass = "hep-th",
    doi = "10.1007/JHEP04(2013)107",
    journal = "JHEP",
    volume = "04",
    pages = "107",
    year = "2013"
}

@article{Bern:2018jmv,
    author = "Bern, Zvi and Carrasco, John Joseph and Chen, Wei-Ming and Edison, Alex and Johansson, Henrik and Parra-Martinez, Julio and Roiban, Radu and Zeng, Mao",
    title = "{Ultraviolet Properties of $\mathcal N = 8$ Supergravity at Five Loops}",
    eprint = "1804.09311",
    archivePrefix = "arXiv",
    primaryClass = "hep-th",
    doi = "10.1103/PhysRevD.98.086021",
    journal = "Phys. Rev. D",
    volume = "98",
    number = "8",
    pages = "086021",
    year = "2018"
}

@article{Mafra:2015vca,
    author = "Mafra, Carlos R. and Schlotterer, Oliver",
    title = "{Berends-Giele recursions and the BCJ duality in superspace and components}",
    eprint = "1510.08846",
    archivePrefix = "arXiv",
    primaryClass = "hep-th",
    reportNumber = "DAMTP-2015-69",
    doi = "10.1007/JHEP03(2016)097",
    journal = "JHEP",
    volume = "03",
    pages = "097",
    year = "2016"
}

@article{Chen:2022nei,
    author = "Chen, Gang and Lin, Guanda and Wen, Congkao",
    title = "{Kinematic Hopf algebra for amplitudes and form factors}",
    eprint = "2208.05519",
    archivePrefix = "arXiv",
    primaryClass = "hep-th",
    reportNumber = "QMUL-PH-22-22",
    doi = "10.1103/PhysRevD.107.L081701",
    journal = "Phys. Rev. D",
    volume = "107",
    number = "8",
    pages = "L081701",
    year = "2023"
}

@article{Bridges:2019siz,
    author = "Bridges, Elliot and Mafra, Carlos R.",
    title = "{Algorithmic construction of SYM multiparticle superfields in the BCJ gauge}",
    eprint = "1906.12252",
    archivePrefix = "arXiv",
    primaryClass = "hep-th",
    doi = "10.1007/JHEP10(2019)022",
    journal = "JHEP",
    volume = "10",
    pages = "022",
    year = "2019"
}

@article{Kawai:1985xq,
    author = "Kawai, H. and Lewellen, D. C. and Tye, S. H. H.",
    title = "{A Relation Between Tree Amplitudes of Closed and Open Strings}",
    reportNumber = "CLNS-85/667",
    doi = "10.1016/0550-3213(86)90362-7",
    journal = "Nucl. Phys. B",
    volume = "269",
    pages = "1--23",
    year = "1986"
}

@article{Cangemi:1996rx,
    author = "Cangemi, Daniel",
    title = "{Self-dual Yang-Mills theory and one-loop maximally helicity violating multi-gluon amplitudes}",
    eprint = "hep-th/9605208",
    archivePrefix = "arXiv",
    reportNumber = "UCLA-96-TEP-16",
    doi = "10.1016/S0550-3213(96)00586-X",
    journal = "Nucl. Phys. B",
    volume = "484",
    pages = "521--537",
    year = "1997"
}

@article{Bjerrum-Bohr:2016axv,
    author = "Bjerrum-Bohr, N. E. J. and Bourjaily, Jacob L. and Damgaard, Poul H. and Feng, Bo",
    title = "{Manifesting Color-Kinematics Duality in the Scattering Equation Formalism}",
    eprint = "1608.00006",
    archivePrefix = "arXiv",
    primaryClass = "hep-th",
    doi = "10.1007/JHEP09(2016)094",
    journal = "JHEP",
    volume = "09",
    pages = "094",
    year = "2016"
}

@article{Bern:2013yya,
    author = "Bern, Zvi and Davies, Scott and Dennen, Tristan and Huang, Yu-tin and Nohle, Josh",
    title = "{Color-Kinematics Duality for Pure Yang-Mills and Gravity at One and Two Loops}",
    eprint = "1303.6605",
    archivePrefix = "arXiv",
    primaryClass = "hep-th",
    reportNumber = "MCTP-13-06, UCLA-13-TEP-102",
    doi = "10.1103/PhysRevD.92.045041",
    journal = "Phys. Rev. D",
    volume = "92",
    number = "4",
    pages = "045041",
    year = "2015"
}

@article{Garozzo:2018uzj,
    author = "Garozzo, Lucia M. and Queimada, Leonel and Schlotterer, Oliver",
    title = "{Berends-Giele currents in Bern-Carrasco-Johansson gauge for $F^3$- and $F^4$-deformed Yang-Mills amplitudes}",
    eprint = "1809.08103",
    archivePrefix = "arXiv",
    primaryClass = "hep-th",
    reportNumber = "UUITP-40/18",
    doi = "10.1007/JHEP02(2019)078",
    journal = "JHEP",
    volume = "02",
    pages = "078",
    year = "2019"
}

@article{Monteiro:2022lwm,
    author = "Monteiro, Ricardo",
    title = "{Celestial chiral algebras, colour-kinematics duality and integrability}",
    eprint = "2208.11179",
    archivePrefix = "arXiv",
    primaryClass = "hep-th",
    reportNumber = "QMUL-PH-22-26",
    doi = "10.1007/JHEP01(2023)092",
    journal = "JHEP",
    volume = "01",
    pages = "092",
    year = "2023"
}

@article{Ferrero:2020vww,
    author = "Ferrero, Pietro and Francia, Dario",
    title = "{On the Lagrangian formulation of the double copy to cubic order}",
    eprint = "2012.00713",
    archivePrefix = "arXiv",
    primaryClass = "hep-th",
    doi = "10.1007/JHEP02(2021)213",
    journal = "JHEP",
    volume = "02",
    pages = "213",
    year = "2021"
}

@article{Luna:2015paa,
    author = "Luna, Andr{\'e}s and Monteiro, Ricardo and O'Connell, Donal and White, Chris D.",
    title = "{The classical double copy for Taub{\textendash}NUT spacetime}",
    eprint = "1507.01869",
    archivePrefix = "arXiv",
    primaryClass = "hep-th",
    doi = "10.1016/j.physletb.2015.09.021",
    journal = "Phys. Lett. B",
    volume = "750",
    pages = "272--277",
    year = "2015"
}

@article{Brandhuber:2022enp,
    author = "Brandhuber, Andreas and Brown, Graham R. and Chen, Gang and Gowdy, Joshua and Travaglini, Gabriele and Wen, Congkao",
    title = "{Amplitudes, Hopf algebras and the colour-kinematics duality}",
    eprint = "2208.05886",
    archivePrefix = "arXiv",
    primaryClass = "hep-th",
    reportNumber = "QMUL-PH-22-18, SAGEX-22-27",
    doi = "10.1007/JHEP12(2022)101",
    journal = "JHEP",
    volume = "12",
    pages = "101",
    year = "2022"
}

@article{Godazgar:2022gfw,
    author = "Godazgar, Mahdi and Pope, C. N. and Saha, A. and Zhang, Haoyu",
    title = "{BRST symmetry and the convolutional double copy}",
    eprint = "2208.06903",
    archivePrefix = "arXiv",
    primaryClass = "hep-th",
    doi = "10.1007/JHEP11(2022)038",
    journal = "JHEP",
    volume = "11",
    pages = "038",
    year = "2022"
}

@article{Cheung:2021zvb,
    author = "Cheung, Clifford and Mangan, James",
    title = "{Covariant color-kinematics duality}",
    eprint = "2108.02276",
    archivePrefix = "arXiv",
    primaryClass = "hep-th",
    reportNumber = "CALT-TH-2021-029",
    doi = "10.1007/JHEP11(2021)069",
    journal = "JHEP",
    volume = "11",
    pages = "069",
    year = "2021"
}

@article{Ben-Shahar:2021zww,
    author = "Ben-Shahar, Maor and Johansson, Henrik",
    title = "{Off-shell color-kinematics duality for Chern-Simons}",
    eprint = "2112.11452",
    archivePrefix = "arXiv",
    primaryClass = "hep-th",
    reportNumber = "UUITP-63/21, NORDITA 2021-152",
    doi = "10.1007/JHEP08(2022)035",
    journal = "JHEP",
    volume = "08",
    pages = "035",
    year = "2022"
}

@article{Campiglia:2021srh,
    author = "Campiglia, Miguel and Nagy, Silvia",
    title = "{A double copy for asymptotic symmetries in the self-dual sector}",
    eprint = "2102.01680",
    archivePrefix = "arXiv",
    primaryClass = "hep-th",
    doi = "10.1007/JHEP03(2021)262",
    journal = "JHEP",
    volume = "03",
    pages = "262",
    year = "2021"
}

@article{Mizera:2017cqs,
    author = "Mizera, Sebastian",
    title = "{Combinatorics and Topology of Kawai-Lewellen-Tye Relations}",
    eprint = "1706.08527",
    archivePrefix = "arXiv",
    primaryClass = "hep-th",
    doi = "10.1007/JHEP08(2017)097",
    journal = "JHEP",
    volume = "08",
    pages = "097",
    year = "2017"
}

@article{Chalmers:1996rq,
    author = "Chalmers, G. and Siegel, W.",
    title = "{The self-dual sector of QCD amplitudes}",
    eprint = "hep-th/9606061",
    archivePrefix = "arXiv",
    reportNumber = "ITP-SB-96-29",
    doi = "10.1103/PhysRevD.54.7628",
    journal = "Phys. Rev. D",
    volume = "54",
    pages = "7628--7633",
    year = "1996"
}

\end{document}